\documentclass[aps,prx,twocolumn,superscriptaddress,export,10pt]{revtex4-2} 
\usepackage[colorlinks=true,linkcolor=blue,citecolor=blue,urlcolor=blue]{hyperref}

\usepackage[utf8]{inputenc}
\usepackage[T1]{fontenc}
\usepackage[german, english]{babel}
\usepackage[dvipsnames,table]{xcolor}
\hypersetup{colorlinks=true}
\usepackage{bm}        
\usepackage{bbold}
\usepackage{amsthm}
\usepackage{mathtools}
\usepackage{enumerate}
\usepackage{tikz}
\usetikzlibrary{quantikz2}
\usepackage{physics}
\usepackage{microtype}
\usepackage[inline]{enumitem}
\usepackage{braket}
\usepackage{MnSymbol}
\usepackage{xspace}
\usepackage[export]{adjustbox}
\usepackage{siunitx}
\usepackage{booktabs,xcolor,tikz}
\usepackage[ruled,vlined]{algorithm2e}

\newcommand{\overbar}[1]{\mkern 1.5mu\overline{\mkern-1.5mu#1\mkern-1.5mu}\mkern 1.5mu}
\newcommand{\id}{I}
\newcommand{\CZ}{{\sf{CZ}}\xspace}

\newcommand{\CNOT}{{\sf{CNOT}}\xspace}
\newcommand{\CX}{{\sf{CX}}\xspace}

\newcommand{\CY}{{\sf{CY}}\xspace}

\newcommand{\XEB}{{\text{XEB}}}
\renewcommand{\vec}[1]{\boldsymbol{#1}}

\newcommand{\weight}{w}

\usepackage{mathtools}
\DeclarePairedDelimiter{\AbsBars}{\lvert}{\rvert}
\DeclarePairedDelimiter{\NormBars}{\lVert}{\rVert}

\NewDocumentCommand{\Abs}{s}{\IfBooleanTF{#1}{\AbsBars}{\AbsBars*}}
\NewDocumentCommand{\Norm}{s}{\IfBooleanTF{#1}{\NormBars}{\NormBars*}}

\makeatletter
\newcommand{\panellabel}[2]{\begingroup
  \def\@currentlabel{\thefigure(#2)}\label{#1}\def\@currentlabel{(#2)}\label{#1:sub}\endgroup
}
\makeatother

\theoremstyle{remark}

\definecolor{mcfeink}{HTML}{232F3C}
\definecolor{mcfeunitary}{HTML}{EBF4FA}
\definecolor{mcfeprojector}{HTML}{FCF2DF}
\definecolor{mcfechannel}{HTML}{EEEBF7}

\tikzset{
  mcfe wire/.style={draw=mcfeink,line width=.75pt,line cap=round},
  mcfe box/.style={
    draw=mcfeink,text=mcfeink,line width=.75pt,rounded corners=1.3pt,
    minimum width=7.8mm,minimum height=6.4mm,inner sep=0pt,outer sep=0pt,
    fill=mcfeunitary,font=\normalsize
  },
  mcfe projector/.style={mcfe box,fill=mcfeprojector,minimum width=8.5mm},
  mcfe math/.style={text=mcfeink,inner sep=0pt},
}

\newcommand{\MCFEFourWireNetwork}{%
  \coordinate (p1) at (-.78, 0);
  \coordinate (p2) at (-.78,-.86);
  \coordinate (p3) at (-.78,-1.72);
  \coordinate (p4) at (-.78,-2.58);

  \node[mcfe box] (u1) at (0, 0) {$L^{*}$};
  \node[mcfe box] (u2) at (0,-.86) {$L$};
  \node[mcfe box] (u3) at (0,-1.72) {$L^{*}$};
  \node[mcfe box] (u4) at (0,-2.58) {$L$};
  \node[mcfe projector] (py) at (1.03,-.86) {$\Pi_y$};
  \node[mcfe projector] (px) at (1.03,-2.58) {$\Pi_x$};

  \foreach \i in {1,2,3,4}{
    \draw[mcfe wire] (p\i) -- (u\i.west);
  }
  
  \draw[mcfe wire] (u2.east) -- (py.west);
  \draw[mcfe wire] (u4.east) -- (px.west);
  \draw[mcfe wire] (u1.east) -- (1.54,0)
    .. controls (2.20,0) and (2.20,-.86) .. (1.54,-.86) -- (py.east);
  \draw[mcfe wire] (u3.east) -- (1.54,-1.72)
    .. controls (2.20,-1.72) and (2.20,-2.58) .. (1.54,-2.58) -- (px.east);
}

\newcommand{\MCFENestedBellPairs}[4]{%
  \draw[mcfe wire] (#1,0) -- (#2,0)
    arc[start angle=90,end angle=#4,radius=1.29cm] -- (#3,-2.58);
  \draw[mcfe wire] (#1,-.86) -- (#2,-.86)
    arc[start angle=90,end angle=#4,radius=.43cm] -- (#3,-1.72);
}

\begin{document}

\title{Experimental advantages from tunable space-time tradeoffs in quantum circuits}

\date{\today}

\author{David T. Stephen}
\affiliation{Quantinuum, 303 S Technology Ct, Broomfield, CO 80021, USA}
\author{Oliver Hart}
\affiliation{Quantinuum, Terrington House, 13--15 Hills Road, Cambridge CB2 1NL, UK}
\author{Daniel Mills}
\affiliation{Quantinuum, Terrington House, 13--15 Hills Road, Cambridge CB2 1NL, UK}
\author{Alexey V. Gorshkov}
\affiliation{
Joint Center for Quantum Information and Computer Science, NIST/University of Maryland, College Park, MD 20742, USA}
\affiliation{
Joint Quantum Institute, NIST/University of Maryland, College Park, MD 20742, USA}
\author{Dominik Hangleiter}
\affiliation{
Institute for Theoretical Physics, ETH Zürich, 8093 Zürich, Switzerland}

\affiliation{
    Simons Institute for the Theory of Computing, University of California at Berkeley, Berkeley, CA 94720, USA}

\author{Michael J. Gullans}

\affiliation{
Joint Center for Quantum Information and Computer Science, NIST/University of Maryland, College Park, MD 20742, USA}
\affiliation{National Institute of Standards and Technology, Gaithersburg, MD 20899, USA}
\author{Andrew C. Potter}
\affiliation{Quantinuum, 303 S Technology Ct, Broomfield, CO 80021, USA}
\author{Michael Foss-Feig}
\affiliation{Quantinuum, 303 S Technology Ct, Broomfield, CO 80021, USA}

\begin{abstract}

Adaptive quantum circuits use ancilla qubits, mid-circuit measurements, and classical feedforward to reshape quantum logic. However, the additional qubits and operations required to implement adaptive circuits can outweigh their benefits at experimentally relevant scales.
Building on the principles of measurement-based quantum computation, we introduce Quantum Universal Adaptive Circuits (QUACs), a unifying framework for compiling arbitrary unitary circuits into logically equivalent adaptive circuits with a specified number of ancilla qubits.
By adjusting the number of ancilla qubits, QUACs enable tunable space-depth tradeoffs, and we use a mapping to matrix product states to prove that entangling gate depth scales inversely with ancilla count.
We apply QUACs to a suite of real-world algorithms, observing a universal scaling law for space-depth tradeoffs and identifying simple circuit parameters that predict the performance of QUACs.
We then demonstrate the experimental advantages of QUACs on a 98-qubit trapped-ion quantum processor.
On benchmark circuits representing digitized time evolution on 64 qubits, we observe that QUACs can simultaneously halve the circuit runtime and error per time-evolution step using only 8 ancilla qubits. By combining QUACs with hybrid quantum-classical circuit compression techniques, we also sample from deep 500-qubit circuits with up to 100 T gates with high fidelity [estimated $\overline{\text{XEB}} = 0.36(7)$]. 
Finally, we use QUACs to rederive and extend existing low-depth adaptive circuit constructions, prove new bounds on the space and depth requirements of measurement-based quantum computation, and identify opportunities for more flexible compilation in fault-tolerant architectures.
\end{abstract}

\maketitle

\section{Introduction}

The success of any quantum algorithm depends on how well it is compiled for a given physical architecture and accompanying approach to error correction and fault tolerance. In general, compilation produces the best results when it directly accounts for architecture specific resources such as gate fidelity, coherence time, clock rate, and qubit number, all of which limit accessible circuit structures. Progress towards broadly useful quantum computation will therefore benefit from general tools for making trade-offs between different resources, and reshaping circuits to best fit an architecture at hand. These trade-offs have been thoroughly discussed and demonstrated at the level of quantum error correction. For example, surface codes are space-inefficient but have fast and simple logical gates \cite{bravyi1998quantum,dennis2002topological,Raussendorf2007,Fowler2012,Litinski2019gameofsurfacecodes}, whereas high-rate codes pack more logical qubits into a given number of physical qubits but typically require slower, more complicated constructions for logical gates \cite{breuckmann2021quantum,bravyi2024high,Cohen2022,williamson2026low,Breuckmann2024foldtransversal}. In general, matching a code to a
physical architecture can help amplify its strengths and mitigate its weaknesses \cite{Litinski2019gameofsurfacecodes,cain2026shorsalgorithmpossible10000,berthusen2026experimentalvalidationcompactfaulttolerant,beverland2022assessingrequirementsscalepractical,yoder2025tourgrossmodularquantum,tripier2026faulttolerantquantumcomputingtrapped,xu2023constantoverheadfaulttolerantquantumcomputation,brown2026realtimedecodingquantumkirigami,Paetznick2023}.

The same opportunities for co-design and resource trade-offs exist at the level of the logical algorithm itself, above the error correction layer. 
Adaptive quantum circuits are a powerful tool in this context. They are defined by augmenting logical unitary circuits with ancillary qubits, mid-circuit measurements, and real-time classical feedforward of measurement outcomes into future operations. These operations can reshape quantum algorithms in a number of beneficial ways. For example, long range gates or deep circuits can be replaced by measurements and classical communication, generating long-range entanglement in constant depth and generally reducing run-time \cite{Buhrman2024statepreparation,Baumer2024Dynamic,Raussendorf2003measurementbased,Tantivasadakarn2024,Tantivasadakarn2023shortest,Smith2024,Piroli2021}. Costly circuits used to ``uncompute'' many-qubit parities can be replaced with low-cost measurement-based uncomputation gadgets, reducing the number of entangling gates and non-Clifford gates \cite{Gidney2018halvingcostof,Kaldenbach2025mapping}. Even qubit number can be reduced using a hybrid approach that combines adaptive circuits with efficient classical simulations \cite{BravyiSmithSmolin2016,Raussendorf2003measurementbased,Kaldenbach2025mapping}. While adaptive circuits have been successfully implemented across several platforms including trapped ions \cite{fossfeig2023experimental,Iqbal2024Toric,Iqbal2024nonabelian}, neutral atoms \cite{bluvstein2024logical}, and superconducting qubits \cite{Corcoles2021,Baumer2024Dynamic,smith2026resiliencelightconeerrordetected,chen2025nishimori}, their performance is often inferior to conventional unitary circuits \cite{moses2023race,Baumer2024Dynamic,song2025constant}. Even though adaptive circuits can asymptotically improve resource requirements, the additional qubits, gates, and measurements they introduce limit accessible problem sizes and can actually increase error at experimentally relevant scales. 
{
This raises the question: how can we make the most of available ancilla qubits to design practical adaptive circuits that actually confer experimental advantage?
}

Here, we introduce Quantum Universal Adaptive Circuits (QUACs), a framework for recompiling a unitary circuit into a logically equivalent adaptive circuit with a specified ancilla budget. QUACs, which can be viewed as flexible and optimized instances of measurement-based quantum computation, consist of a series of circuits that each (re)initialize and adaptively measure a specified number of ancilla qubits.
Increasing the ancilla budget rapidly reduces the total circuit depth, enabling tunable space-time tradeoffs.
We bound the achievable depth reductions analytically using a mapping from QUACs to matrix product states (MPS) \cite{PerezGarcia2007}.
We then numerically apply QUAC compilation to a suite of benchmark algorithms in Sec.~\ref{sec:batching}, observing significant depth reductions in all cases with minimal overhead in gate count. We identify a pair of simple circuit parameters that largely predict how the relative gate count and depth of QUACs scale with the number of ancilla.

In some cases, QUACs also automatically reduce the number of entangling gates by taking advantage of measurement-based uncomputation. We study this in Sec.~\ref{sec:random_pauli} using a toy model of digitized Hamiltonian simulation, where QUACs approximately halve entangling gate-count compared to optimized unitary circuits, alongside the same tunable space-time tradeoffs. We augment an ensemble of 64-qubit random time-evolution circuits with just 8 extra ancilla qubits and implement the resulting QUACs on the Helios 98-qubit trapped-ion quantum processor \cite{ransford2025helios98qubittrappedionquantum}. We find that the QUACs run approximately twice as fast as their unitary counterparts, and with approximately halved error per time step, conclusively demonstrating the advantage of adaptive circuits.

The QUAC framework naturally integrates hybrid quantum-classical circuit compression ideas \cite{Raussendorf2003measurementbased,Kaldenbach2025mapping,Vijayan2024,BravyiSmithSmolin2016}, 
in which an $n$-qubit end-to-end circuit containing $m$ non-Clifford gates can be sampled from by preparing and measuring an $m$-qubit quantum state.
When $m\ll n$, this can result in significant circuit compression and resource savings. In Sec.~\ref{sec:endtoend}, we combine this with qubit re-use techniques to sample from a 500 qubit circuit with nearly $\num{250000}$ entangling gates and up to 100 $T$-gates on the same 98-qubit trapped-ion processor. Using a new efficient estimation procedure, we estimate that our generated samples have a cross-entropy benchmark score of $\overline{\text{XEB}} = 0.36(7)$. We discuss how these circuits present a new axis of verifiable quantum advantage in which magic is gradually introduced into a large and highly entangling Clifford circuit.

We finish by discussing various conceptual aspects of QUACs. First, we show how recent adaptive constructions of low-depth Clifford circuits and topological state preparation naturally emerge from the QUACs framework. Next, we show how all MBQC schemes with gflow \cite{Browne2007gflow} can be naturally expressed as QUACs, thereby tightening upper bounds on the space and depth requirements for MBQC. Finally, we comment on the interplay between QUACs and fault-tolerant computation, highlighting how QUACs minimize $T$-depth, as in time-optimal computation \cite{fowler2013timeoptimalquantumcomputation,Litinski2019gameofsurfacecodes}, and provide opportunities for more flexible Clifford synthesis.

The rest of the paper is organized as follows. In Sec.~\ref{sec:construction}, we describe how to construct and optimize QUACs.
In Sec.~\ref{sec:applications}, we give three applications of QUACs, focusing on their ability to reduce circuit depth (Sec.~\ref{sec:batching}), gate count (Sec.~\ref{sec:random_pauli}), and qubit number (Sec.~\ref{sec:endtoend}). Finally, in Sec.~\ref{sec:discussion}, we discuss various conceptual properties of QUACs including their relationship to MBQC, low-depth Clifford circuits, and fault tolerance.

\section{Theory and construction of QUACs} \label{sec:construction}

\begin{figure*}[t]
    \centering
    \includegraphics[width=\linewidth]{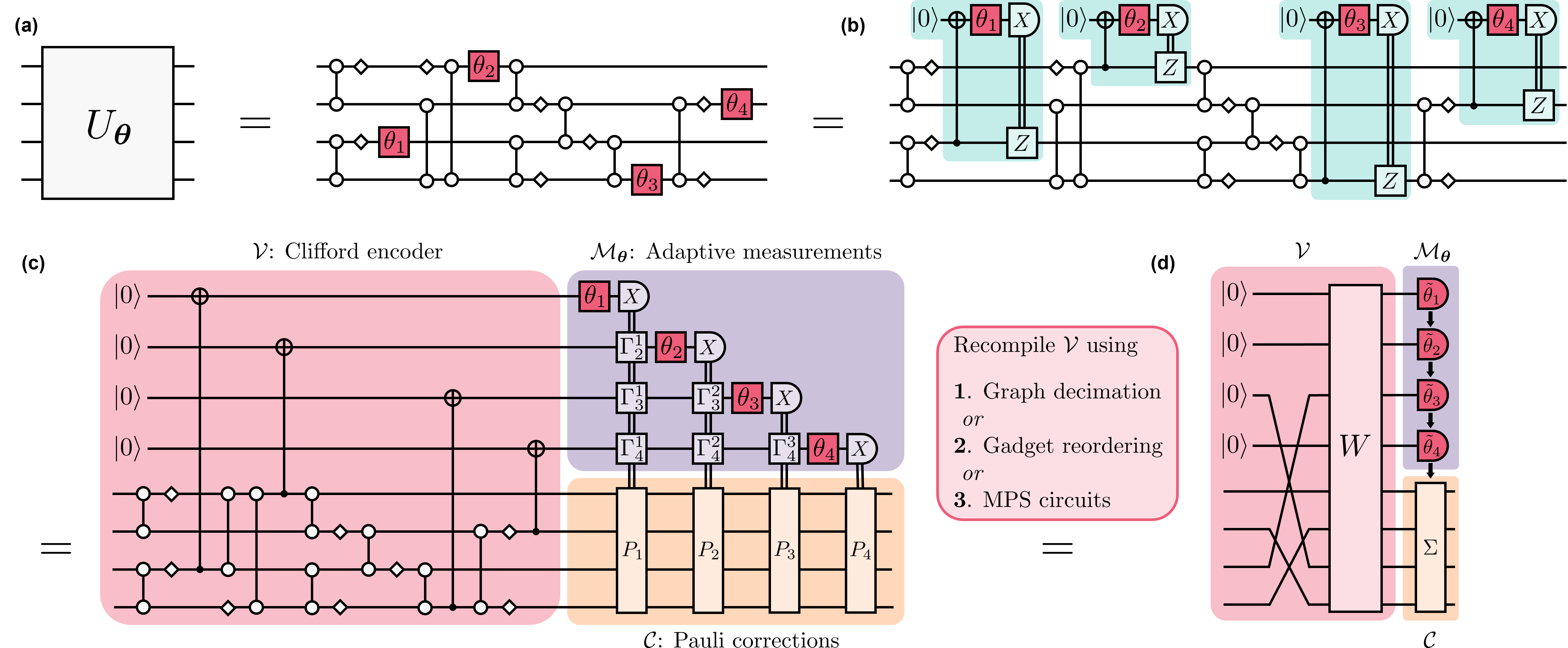}
    \caption{\textbf{Transforming a Clifford~$+$~$R(\theta)$ circuit into QUAC form.} (a) An example circuit $U_{\bm{\theta}}$ consisting of unspecified Clifford gates alongside the gates labeled $\theta_i$ which represent the rotations $R(\theta_i)=e^{i\theta_i Z}$. (b) By replacing each non-Clifford gate with a measurement gadget from Eq.~\eqref{eq:gadget}, and (c) moving all measurements to the end of the circuit, we can divide $U_{\bm{\theta}}$ into a Clifford isometry $\mathcal{V}$ followed by the map $\mathcal{M}_{\bm{\theta}}$ consisting of adaptive measurements of the ancilla qubits and the map $\mathcal{C}$ that applies Pauli corrections to the data qubits, where $P_j$ is obtained by propagating the $Z$ correction from gadget $j$ through all subsequent Clifford gates in $U_{\bm{\theta}}$. (d) We then resynthesize $\mathcal{V}$ into a permutation and a short-depth circuit $W$ using several different methods. The map $\mathcal{M}_{\bm{\theta}}$ can be equivalently expressed as an adaptive measurement sequence, where adaptive angles are as defined in Eq.~\eqref{eq:adaptive_angles} and contiguous blocks of ancilla corresponding to mutually commuting Paulis can be measured in parallel batches. Arrows denote the flow of classical information between measurements. Finally, the Pauli corrections in $\mathcal{C}$ condense into one accumulated Pauli $\Sigma=\prod_{i=1}^m P_i^{s_i}$ determined by the ancilla measurement outcomes.}
    \label{fig:main}
    \makeatletter      
    \def\@currentlabel{\thefigure{(a)}}\label{fig:main:original}  \def\@currentlabel{\thefigure{(b)}}\label{fig:main:insert-gadget}
    \def\@currentlabel{\thefigure{(c)}}\label{fig:main:separated}
    \def\@currentlabel{\thefigure{(d)}}\label{fig:main:compiled}
    \makeatother
\end{figure*}

In this section we describe our QUACs compilation scheme, which consists of two distinct steps. First, we convert a unitary circuit into an adaptive circuit involving three parts: encoding data qubits into a joint state with ancilla qubits, measuring the ancilla qubits adaptively, and applying Pauli corrections. Second, we optimize the encoding step using three distinct methods: 
(1) We represent the encoder in terms of a graph state and derive an optimized circuit with the graph decimation method \cite{doherty2026faststabilizerstatepreparation}. (2) We represent the encoder in terms of Pauli gadgets and optimize by greedily parallelizing gates. (3) We represent the encoder in terms of matrix product states (MPS), and use established properties of MPS to derive tight asymptotic bounds on circuit depth.

\subsection{Transforming a circuit into a QUAC} 

We first describe how to transform any circuit into a three-part structure consisting of a Clifford encoder, adaptive measurements, and Pauli corrections. We consider an arbitrary circuit $U_{\bm{\theta}}$ consisting of Clifford gates and $m$ rotations $R(\theta_j) = e^{i\theta_j Z}$ (which are non-Clifford whenever $\theta_j$ is not a multiple of $\pi/4$) where we define $\bm{\theta} = (\theta_1,\dots,\theta_m)$. 
We refer to the $n$ qubits acted on by $U_{\bm{\theta}}$ as the data qubits.
See Fig.~\ref{fig:main:original} for a running example.
We first replace every non-Clifford $R(\theta)$ in $U_{\bm{\theta}}$ with the following gadget:
\begin{equation} \label{eq:gadget}
    \includegraphics[scale = 0.45, valign=c]{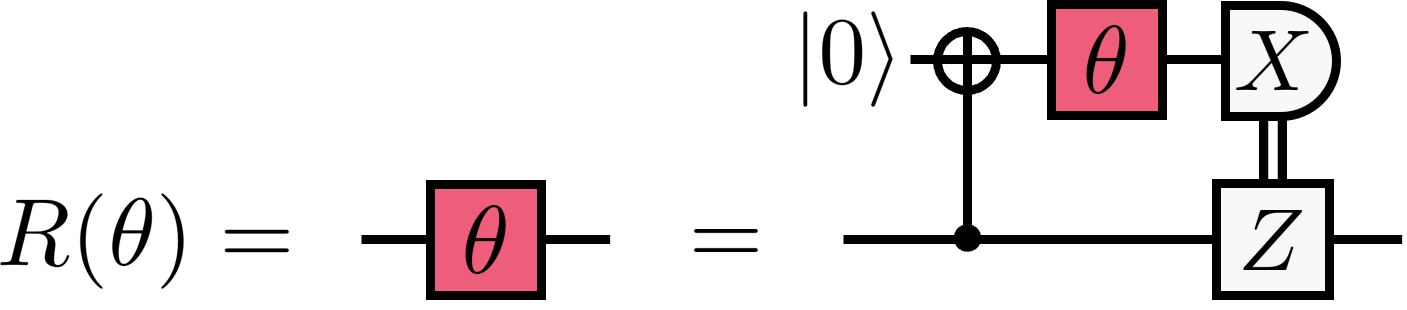}
\end{equation}
The gadget uses a \CNOT to entangle the data qubit with an ancilla, measures the ancilla in the $XY$-plane, \textit{i.e.}, the basis $\ket{\theta,s} = R(-\theta) Z^s \ket{+}$ for $s=0,1$, and finally applies a $Z$ correction on the data qubit if outcome $s=1$ is obtained
\footnote{Since the state is symmetric after the $R(\theta)$ gate under exchange of the data and ancilla qubits, the $X$-basis measurement and $Z$ correction can be freely exchanged. This version of the gadget can help ameliorate the effects of leakage by swapping out data qubits with freshly initialized ancilla qubits.}.
This first step is shown in Fig.~\ref{fig:main:insert-gadget}. We can label the non-Clifford rotations and their corresponding ancillae by an index $i=1,\dots, m$ where $m$ is the number of non-Clifford gates and the ordering follows the chronological order of the gates in $U_{\bm{\theta}}$.
Next, we push all measurements and corrections to the end of the circuit. As we push the $Z$ correction corresponding to the $i$-th rotation past the Clifford gates of $U_{\bm{\theta}}$, it propagates to a signed Pauli $P_i$ determined by the Clifford structure of $U_{\bm{\theta}}$. Pushing the same correction past the $\CNOT$ coupling to ancilla $j$ results in a correction $\Gamma^{i}_j$ acting on ancilla $j$ where $\Gamma^i_j = X^{o^i_j}$ and
\begin{equation} \label{eq:causal_order}
    o^i_j = \begin{cases}
        0 & \text{if} \quad P_iP_j = P_jP_i \\
        1 & \text{if} \quad P_iP_j = -P_jP_i
    \end{cases}.
\end{equation}
As a result of these manipulations, the circuit $U_{\bm{\theta}}$ has now been transformed into the following form [see Fig.~\ref{fig:main:separated}]:
\begin{equation} \label{eq:quac}
    U_{\bm{\theta}} = \mathcal{C}\mathcal{M}_{\bm{\theta}}\mathcal{V},
\end{equation}
where $\mathcal{V}$ is the Clifford isometry defined by taking $U_{\bm{\theta}}$ and replacing $R(\theta_j)$ with a $\CNOT$ gate targeting ancilla $j$, initialized in $\ket{0}$. We call $\mathcal{V}$ the \textit{direct QUAC encoder}, as it encodes an arbitrary state of the data qubits into the joint system of ancilla and data qubits. The map $\mathcal{M}_{\bm{\theta}}$ is defined by sequentially applying $R(\theta_i)$, measuring the ancilla and applying the corrections $\Gamma^i_j$ as shown in Fig.~\ref{fig:main:separated}. Finally, $\mathcal{C}$ applies Pauli corrections to the data qubits depending on the measurement outcomes of the ancilla qubits. 
Only the measurement step depends explicitly on $\bm{\theta}$:
the encoder $\mathcal{V}$ and the rule mapping measurement
outcomes to Pauli corrections in $\mathcal{C}$ are independent
of $\bm{\theta}$.

{
The form of $\mathcal{V}$ in Fig.~\ref{fig:main:separated} should be viewed as the definition of the QUAC encoder, not its final gate decomposition. Indeed, the savings in the QUAC formalism come entirely from taking advantage of the additional ``workspace'' afforded by the ancilla qubits to resynthesize $\mathcal{V}$ into a new circuit with reduced circuit depth. We describe several methods to do this resynthesis. The goal of each of these methods is to find a unitary circuit $W$ and permutation $\Pi$ such that
\begin{equation} \label{eq:v_opt}
    \mathcal{V}\ket{\psi} = W\Pi(\ket{0}^{\otimes m}\otimes \ket{\psi})
\end{equation}
for arbitrary states $\ket{\psi}$ of the data qubits,
where $W$ minimizes the circuit metrics of interest, especially two-qubit gate count and depth. Inspired by the trapped-ion architecture that we will use to demonstrate QUACs, we assume all-to-all connectivity of two-qubit gates, in which case $\Pi$ can be freely implemented by relabelling qubits.
This resynthesis can greatly reduce circuit depth. Fig.~\ref{fig:decimation_ex} shows two examples of artificial but illustrative circuits with QUAC encoders whose linear scaling of depth with $m$ is reduced to either a logarithmic or constant scaling with $m$ after resynthesis. While the particular example circuits in Fig.~\ref{fig:decimation_ex} can be trivially reduced to one or three rotations, we will find that they represent the two generic cases for asymptotic depth scaling. In Sec.~\ref{sec:encoder}, we describe two heuristic resynthesis methods that give good two-qubit gate count and depth in practice.

The measurement and correction parts of the circuit can also be conceptually simplified. Since $X\ket{s^{\theta}}\propto \ket{s^{-\theta}}$, we can account for the corrections $\Gamma^i_j$ in $\mathcal{M}_{\bm{\theta}}$ by instead flipping the angles of each measurement based on past measurement outcomes.
More precisely, we measure the ancillae in order from $j=1$ to $m$ in the measurement bases $\ket{\tilde{\theta}_j,s}$, where
\begin{equation} \label{eq:adaptive_angles}
    \tilde{\theta}_j = (-1)^{\sum_{k<j} o^k_j s_k}\theta_j,
\end{equation}
where $o^k_j$ is defined in Eq.~\eqref{eq:causal_order} and $s_k\in\{0,1\}$ is the measurement outcome obtained by measuring ancilla $k$. Therefore, $\mathcal{M}_{\bm{\theta}}$ can be implemented using adaptive single-qubit measurements. To simplify $\mathcal{C}$, we can apply a single correction Pauli,
\begin{equation} \label{eq:sigma}
    \Sigma = \prod_{i=1}^m P_i^{s_i},
\end{equation}
to the data qubits after measuring all ancilla.

After all of these simplifications, we are left with the final QUAC realization of $U_{\bm{\theta}}$, pictured in Fig.~\ref{fig:main:compiled}, consisting of the optimized encoder $\mathcal{V}$, adaptive measurements $\mathcal{M}_{\bm{\theta}}$, and a final Pauli correction $\mathcal{C}$.
We make a few observations about QUACs. 
\begin{enumerate*}[label=(\roman*)]
    \item All entangling gates are contained in $\mathcal{V}$ since $\mathcal{M}_{\bm{\theta}}$ and $\mathcal{C}$ contain only single-qubit gates and measurements. Thus, when we aim to optimize the entangling gate count and depth, we can focus on $\mathcal{V}$ alone.
    \item The measurement basis of ancilla $i$ depends on the parity of the measurement outcomes of all ancillae $j<i$ such that $P_i$ and $P_j$ anticommute. As a consequence, if a contiguous subsequence of non-Clifford gates is such that the Paulis $P_i,P_{i+1},\dots, P_{i+l}$ are all mutually commuting, the corresponding ancillae can be measured in parallel. Going further, if we allow reordering of commuting Paulis, then the minimum measurement depth is given by the length of the longest chain $i_1<i_2<\cdots<i_d$ such that $P_{i_j}$ and $P_{i_{j+1}}$ anticommute for all $j=1,\dots,d-1$ \cite{Raussendorf2002computationalmodel,Litinski2019gameofsurfacecodes,zhang2019optimizingtgatescliffordt}.
    We discuss further opportunities to reduce measurement depth, and consequences of this for fault tolerance, in Sec.~\ref{sec:ft}. 
    \item QUACs can be viewed as a particular approach to constructing algorithm-specific resource states for MBQC \cite{Raussendorf2001,Raussendorf2003measurementbased,raussendorf2006fault,Vijayan2024}. In particular, they are closely related to the circuits constructed in Refs.~\cite{Kaldenbach2025mapping,kaldenbach2025efficientpreparationresourcestates}. A key conceptual feature that distinguishes QUACs from previous approaches to MBQC is our departure from the graph state representation of resource states which enables more flexible circuit construction. We discuss the consequences of this generalization further in Sec.~\ref{sec:mbqc}.
\end{enumerate*}

\begin{figure}[t]
    \centering
    \includegraphics[width=\linewidth]{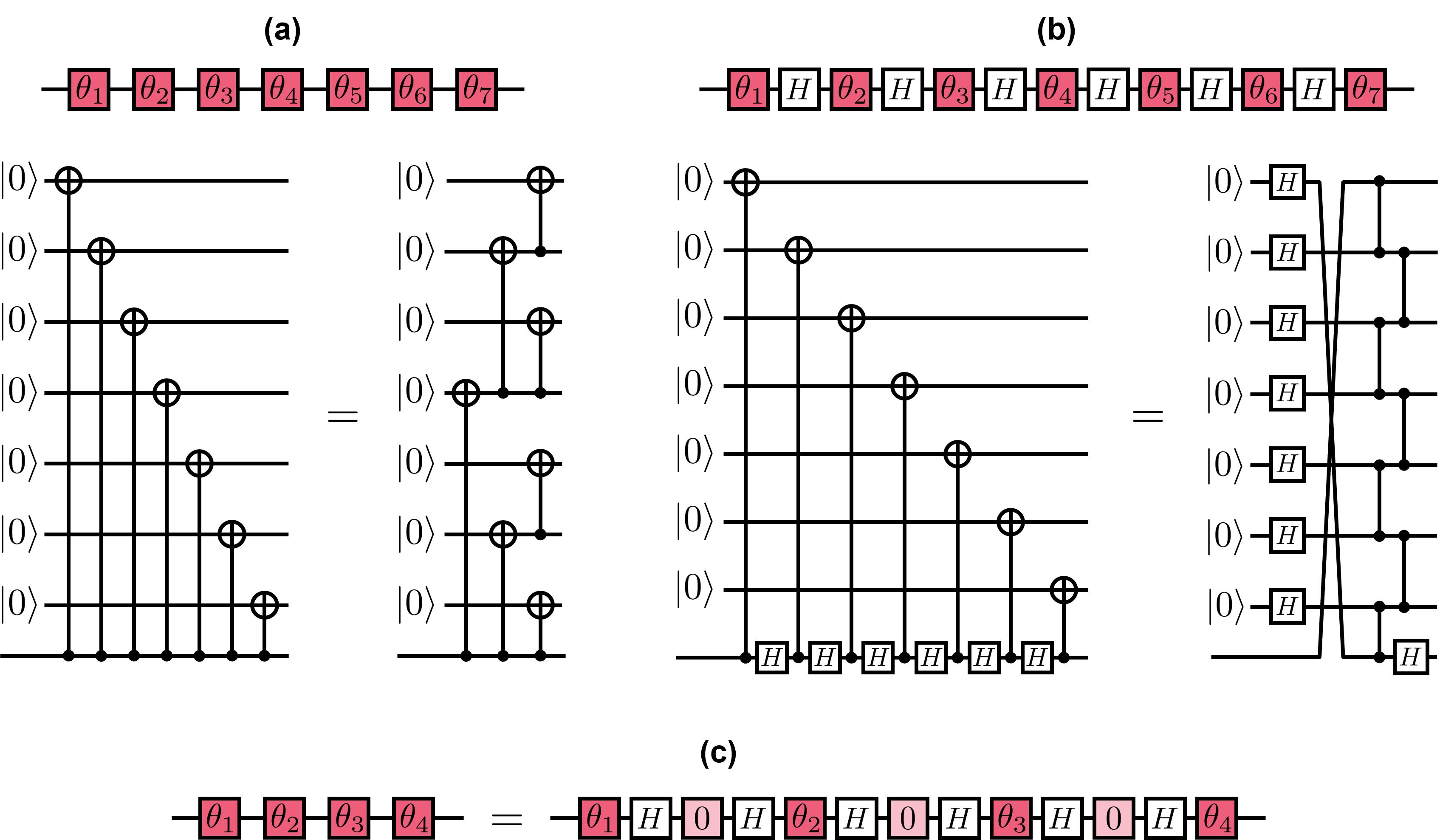}
    \caption{\textbf{Reducing depth of QUAC encoders.} (a) A series of repeated $R(\theta)$ gates has a corresponding QUAC encoder equivalent to a GHZ encoder which can be implemented in logarithmic depth. (b) Alternating $Z$-rotations with Hadamards corresponds to a 1D cluster state encoder, which can be implemented in constant depth. (c) The first gate pattern (with halved length) can be obtained by setting half of the angles in the second pattern to zero.
    }
    \label{fig:decimation_ex}
    \makeatletter      
    \def\@currentlabel{\thefigure{(a)}}\label{fig:decimation_ex:ghz}
    \def\@currentlabel{\thefigure{(b)}}\label{fig:decimation_ex:cluster}    \def\@currentlabel{\thefigure{(c)}}\label{fig:decimation_ex:ghz_to_cluster}
    \makeatother
\end{figure}

}

\subsection{Resynthesizing the QUAC encoder} \label{sec:encoder}

The crucial step in QUAC compilation is the resynthesis of the encoder $\mathcal{V}$ into a lower-depth circuit. Here, we describe two heuristic numerical methods, followed by an analytic method based on matrix product states that establishes asymptotic bounds on achievable depth. Aside from the methods we describe, other recent approaches to optimizing Clifford isometries could also be used for this step \cite{Duncan2020graphtheoretic,GoubaultdeBrugiere2025graphstatebased,peham2026synthesis}.

\subsubsection{Graph decimation} \label{sec:graph_decimation_main}

Our primary approach to resynthesis is a generalization of the graph decimation approach of Ref.~\cite{doherty2026faststabilizerstatepreparation}. Originally designed for stabilizer state preparation, graph decimation exploits the fact that any stabilizer state can be expressed as a graph state up to single-qubit Clifford gates \cite{Vandennest2004}. A graph state is specified by a graph whose vertices correspond to qubits initialized in $\ket{+}$ and whose edges correspond to $\CZ$ gates applied between the corresponding qubits.
Graph decimation proceeds by finding a sequence of two-qubit Clifford gates that progressively reduce the number of edges in the graph. For example, applying a \CZ gate between adjacent vertices removes the corresponding edge, while applying a \CX gate between two nonadjacent vertices toggles all edges between the control vertex and the neighbors of the target vertex. Thus, a single two-qubit gate can remove many edges simultaneously. Once all edges have been removed, reversing the disentangling circuit gives a preparation circuit for the original stabilizer state. The heuristic search used to find the disentangling circuit can be tuned to prioritize various circuit metrics such as depth, gate count, or connectivity. Here, we employ a greedy search that favors gates that remove the most edges, with a large penalty for gates that increase circuit depth.

To extend graph decimation to Clifford isometries, we represent the Choi state of $\mathcal{V}$ as a graph state on $n$ input qubits and $n+m$ output qubits, up to single-qubit Clifford gates. We restrict the disentangling gates to act either between two input qubits or between two output qubits, with the goal of reducing the graph to $n$ disjoint edges, each connecting an input qubit to a distinct output qubit. In Appendix~\ref{app:decimation}, we describe this procedure in more detail and show how to extract a circuit of the form of Eq.~\eqref{eq:v_opt} from the resulting disentangling circuit.

Graph decimation simultaneously exploits several degrees of freedom present in Eq.~\eqref{eq:v_opt}. 
First, it synthesizes a new circuit from scratch, allowing it to find global circuit optimizations beyond those accessible by gate reordering or local optimization moves.
Second, by working directly with the Choi state of the isometry $\mathcal{V}$, graph decimation leaves the action of $W\Pi$ on states outside the subspace where all ancillae are initialized in $\ket{0}$ unconstrained, providing additional freedom for optimization.
Finally, graph decimation naturally synthesizes the isometry up to a permutation of qubits, with the disentangling circuit and final matching between input and output qubits determining $W$ and $\Pi$, respectively. Altogether, these properties make graph decimation highly suited to the task at hand. Notably, it can recover both the log-depth and constant-depth circuits shown in Fig.~\ref{fig:decimation_ex}.

\subsubsection{Reordering Pauli gadgets} \label{sec:pauli_exp}

\begin{figure}
    \centering
    \includegraphics[width=\linewidth]{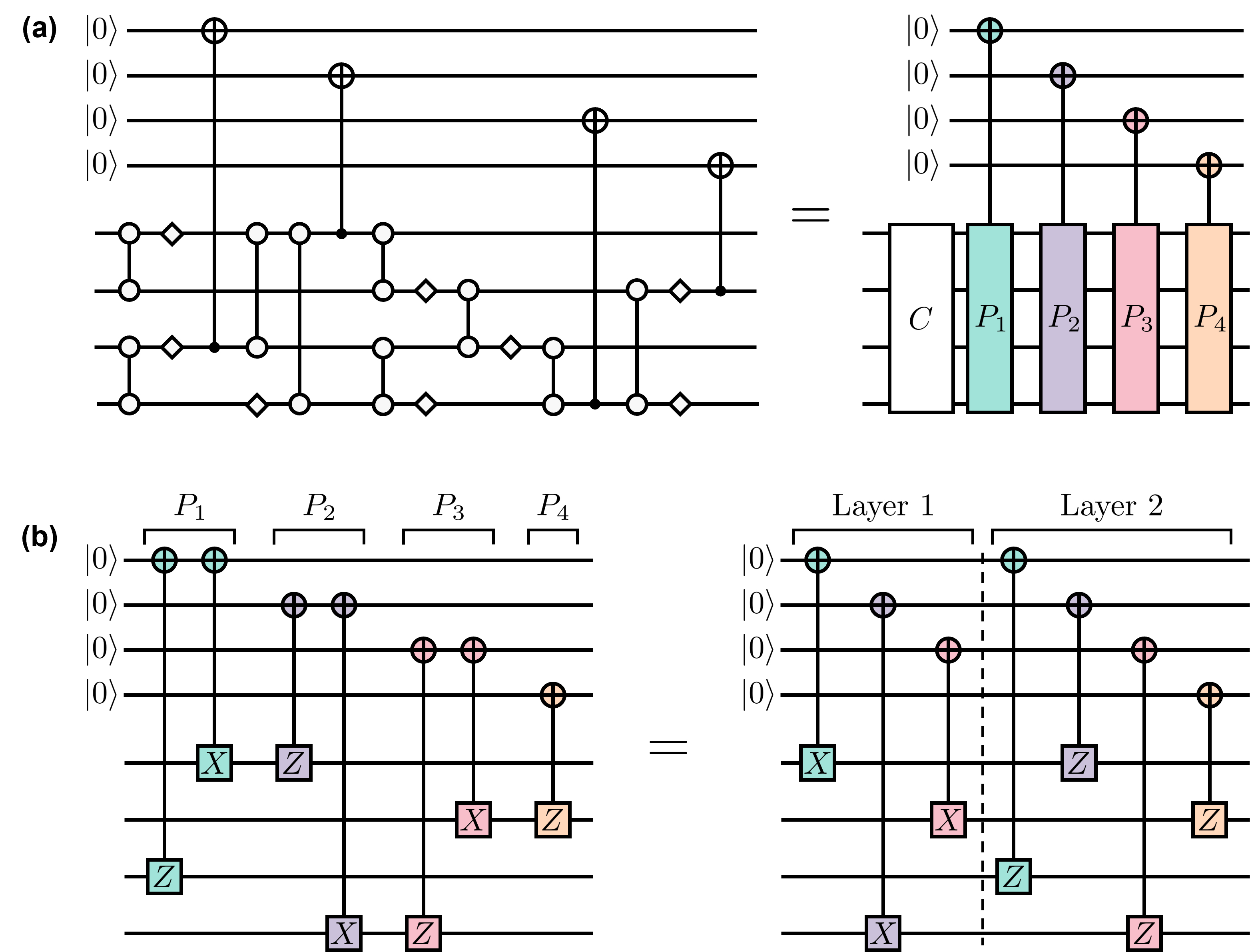}
    \caption{\textbf{Resynthesis by Pauli gadget reordering.} (a) By pulling all Cliffords to the start, a QUAC encoder can be rewritten in terms of a residual Clifford $C$ and a series of Pauli gadgets $G_i$. (b) An example list of Pauli gadgets that could arise by specifying the Clifford gates in (a). By reordering commuting gates, all entangling gates can be performed in two circuit layers.}
    \label{fig:gadget_reordering}
    \makeatletter      
    \def\@currentlabel{\thefigure{(a)}}\label{fig:gadget_reordering:encoder}
    \def\@currentlabel{\thefigure{(b)}}\label{fig:gadget_reordering:reorder}   
    \makeatother
\end{figure}

{
Our second approach to resynthesizing $\mathcal{V}$ is illustrated in Fig.~\ref{fig:gadget_reordering}. Recall the Paulis $P_i$ that determine the adaptive measurements and Pauli corrections via Eqs.~\eqref{eq:causal_order} and~\eqref{eq:sigma}. The same Paulis also give us a gate decomposition of $\mathcal{V}$.
To see this, consider the direct encoder on the left of Fig.~\ref{fig:gadget_reordering:encoder} where each ancilla $i$ is coupled to a data qubit $q$ by a \CNOT gate. Equivalently, viewing the ancilla as the control in the $X$ basis, this gate applies $I$ to the data qubits if the ancilla is in $\ket{+}$ and $Z_q$ if it is in $\ket{-}$.
We now push all Clifford gates acting solely on the data qubits to the start of the circuit. In doing so, we conjugate $Z_q$ by precisely the Clifford gates through which we propagated the $i$-th correction. Thus, the $i$-th \CNOT is transformed into an $X$-controlled Pauli
\begin{equation}\label{eq:pauli_encoder_gate}
    G_i = \ketbra{+}_i \otimes I
        + \ketbra{-}_i \otimes P_i,
\end{equation}
where $\{P_i\}$ are the same Paulis as in Fig.~\ref{fig:main:separated}. Then, $\mathcal{V}$ can be rewritten as
\begin{equation}\label{eq:pauli_exp_encoder}
\mathcal{V}\ket{\psi}=G_m\cdots G_1
\big(\ket{0}^{\otimes m}\otimes C\ket{\psi}\big),
\end{equation}
where $C$ is the product of the Clifford gates acting solely on the data qubits, in their original order. This is shown in Fig.~\ref{fig:gadget_reordering:encoder}.

We can optimize the depth of the encoder using a simple \textit{direct reordering} approach.
Let $w(P_i)$ denote the weight of each Pauli, defined as the number of non-identity factors in the tensor product, such that $G_i$ can be decomposed into $w(P_i)$ two-qubit gates. Since all two-qubit gates in this decomposition commute, we are free to choose the order in which each ancilla interacts with the data qubits, provided we preserve the order of interactions on each data qubit.
For example, the Paulis in Fig.~\ref{fig:gadget_reordering:reorder} are
\begin{equation}
      P_1=Z_3X_1,\quad P_2=Z_1X_4,\quad P_3=Z_4X_2,\quad P_4=Z_2.  
\end{equation}
Each consecutive pair of Paulis anticommutes. Nevertheless, on every data qubit that participates in two interactions, the $X$ coupling precedes the $Z$ coupling so we can perform all three $X$ couplings in a single layer and all four $Z$ couplings in another, reducing the depth from seven to two. 

More generally, write $w=\max_i w(P_i)$ and let $k$ be the maximum number of Paulis acting nontrivially on any one data qubit. Divide the two-qubit gates into $k$ rounds, where the $j$-th round contains the $j$-th gate acting on each data qubit. Since no two gates in a given round share a data qubit and at most $w$ gates share any given ancilla, each round can be performed in at most $w$ layers. Thus, the product $G_m\cdots G_1$ can be reordered into at most $kw$ layers \footnote{A stronger upper bound of $O(k+w)$ follows from the packet scheduling theorem of Leighton, Maggs, and Rao~\cite{leighton1994packet}.}. If we let $g(C)$ and $d(C)$ denote the two-qubit gate count and depth needed to implement $C$, then $\mathcal{V}$ can be implemented using $g(C) + \sum_i w(P_i)$ two-qubit gates and at most $d(C) + kw$ layers.

This approach to resynthesizing $\mathcal{V}$ is particularly useful for circuits that are naturally expressed as products of Pauli exponentials $R_P(\theta)=e^{i\theta P}$, such as those arising in Trotterized Hamiltonian simulation. Indeed, pushing all Clifford gates to the start of the original circuit gives
\begin{equation}\label{eq:pauli_exp_circ}
    U_{\bm{\theta}}=R_{P_m}(\theta_m)\cdots R_{P_1}(\theta_1)C.
\end{equation}
When the circuit is already given as a product of Pauli exponentials, we have $C=I$ and we can read off the $P_i$ directly. In this case, whenever $k$ and $w$ are independent of system size, we obtain a constant-depth encoder.

In addition to the depth savings achievable by direct reordering, the decomposition in Eq.~\eqref{eq:pauli_exp_encoder} can also lead to savings in gate count compared to the original unitary circuit. To see this, consider the standard decomposition of a single nontrivial Pauli exponential~\cite{cowtan2020generic}
\begin{equation}\label{eq:pauli_gadget_unitary}
    \includegraphics[scale=0.45,valign=c]{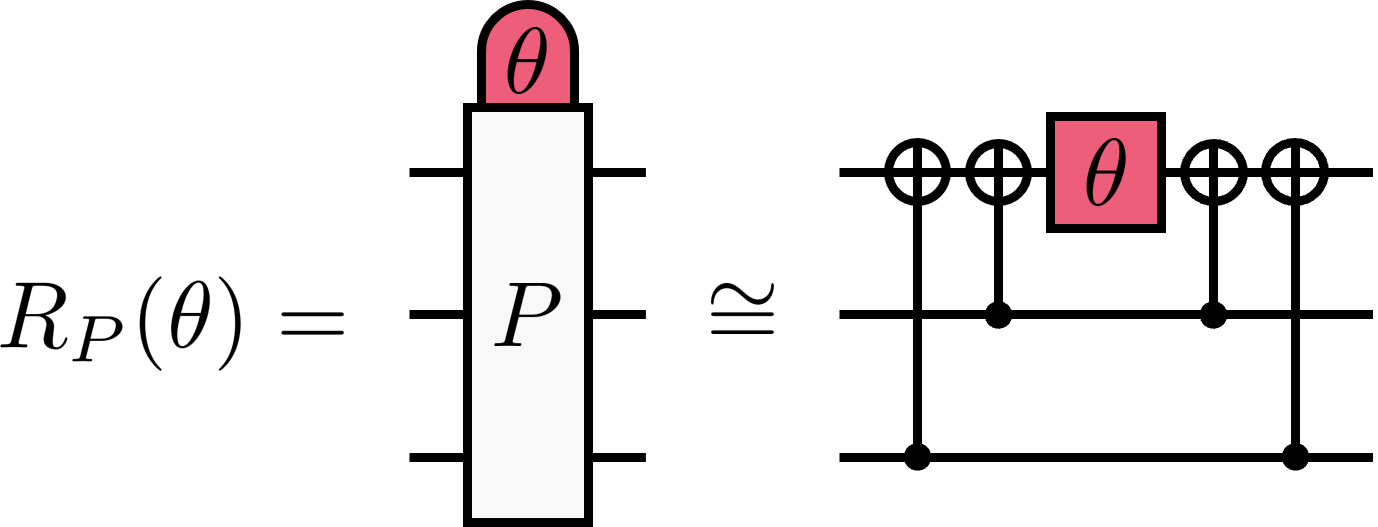}
\end{equation}
where `$\cong$' means equivalent up to single-qubit Clifford gates. 
The two \CNOT staircases compute and uncompute a parity on a data qubit using $2w(P)-2$ two-qubit gates. If we insert the gadget from Eq.~\eqref{eq:gadget} into the right-hand side of Eq.~\eqref{eq:pauli_gadget_unitary} and perform a straightforward simplification, we recover the standard \textit{Pauli gadget} \cite{chan2024measurement,Kaldenbach2025mapping}
\begin{equation} \label{eq:pauli_gadget_quac}
    \includegraphics[scale = 0.45, valign=c]{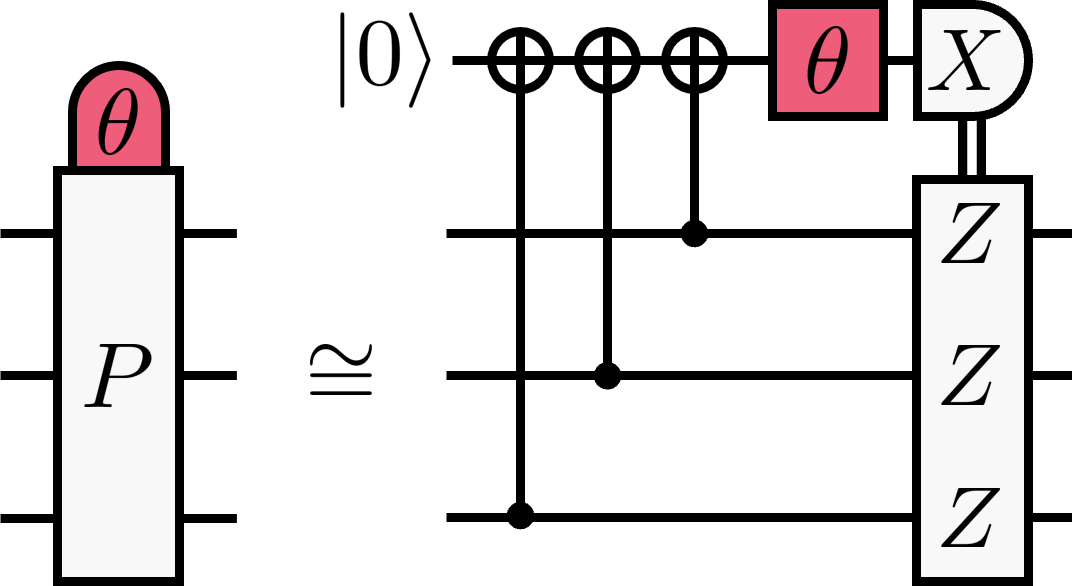}
\end{equation}
which only uses $w(P)$ two-qubit gates.
The controlled Pauli $G_i$ in Eq.~\eqref{eq:pauli_encoder_gate} is precisely the entangling part of this gadget. The gadget provides a simple example of \textit{measurement-based uncomputation}. Measuring the ancilla and applying the correction removes the need for the reverse \CNOT staircase, approximately halving the two-qubit gate count for large $w(P)$ compared to Eq.~\eqref{eq:pauli_gadget_unitary}.

Direct reordering is a simple and transparent approach to resynthesis that is especially effective when successive Pauli exponentials have little opportunity to reuse previously computed parities, as discussed further in Sec.~\ref{sec:random_pauli}. However, it is limited by the fact that it only uses gates between data and ancilla qubits (ignoring $C$). For example, it cannot derive the low-depth circuits of Fig.~\ref{fig:decimation_ex}, which require gates between ancilla qubits. Nevertheless, we will find the approach to be very powerful in the context of digitized Hamiltonian time evolution (Sec.~\ref{sec:random_pauli}) and in using QUACs to find low-depth Clifford circuits (Sec.~\ref{sec:clifford}).
}

\subsubsection{Matrix product state representation} \label{sec:mps}

\begin{figure}
    \centering
    \includegraphics[width=\linewidth]{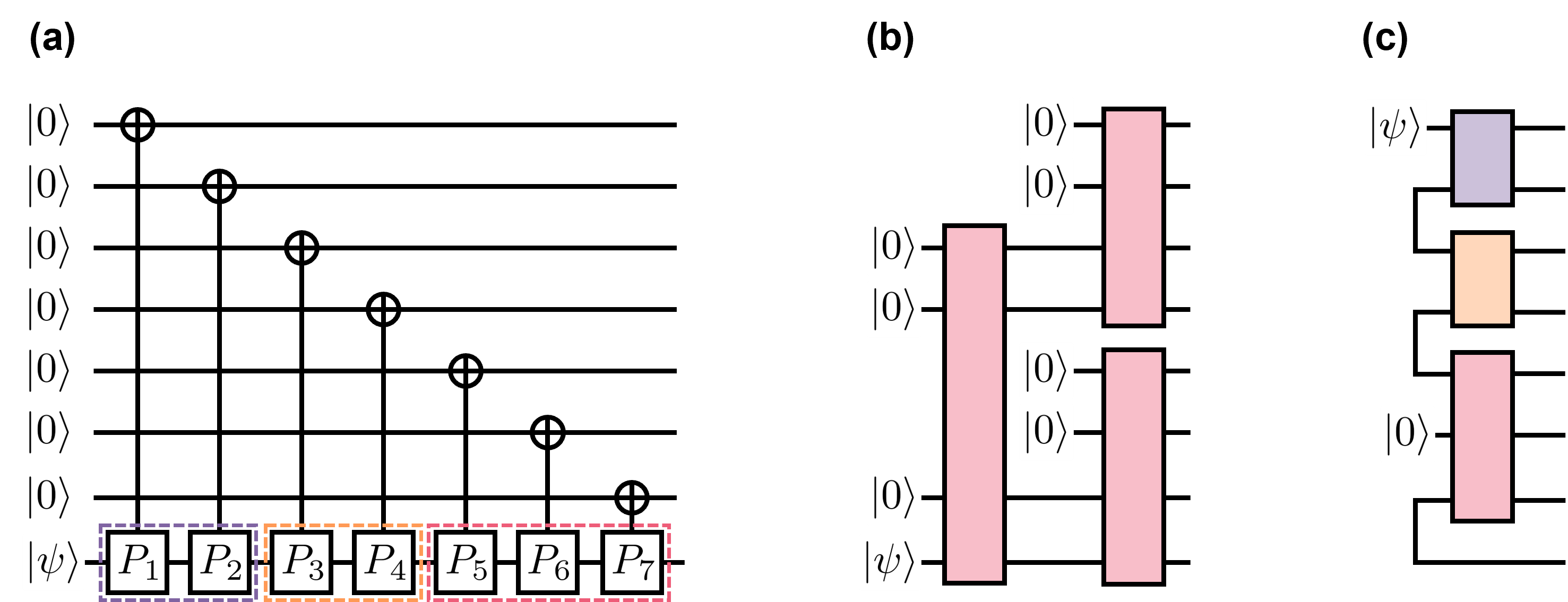}
    \caption{\textbf{Matrix product state representation.} (a) The encoder corresponding to an $n$-qubit (sub)circuit with $m$ non-Clifford gates can be written as a matrix product state with bond dimension $2^n$ and $m$ physical legs of dimension $2$, shown here with $n=1$ and $m=7$. We assume that $\{P_1,P_2\}$, $\{P_3,P_4\}$, and $\{P_5,P_6,P_7\}$ form full-rank blocks. (b) By interacting groups of $4n$ qubits in a recursive manner, we can always implement the encoder in $O(\log m)$ layers. (c) Encoders consisting of full-rank blocks can be implemented in constant depth by joining blocks with Bell states and applying one Clifford gate per block.}
    \label{fig:mps}
    \makeatletter      
    \def\@currentlabel{\thefigure{(a)}}\label{fig:mps:1qex}
    \def\@currentlabel{\thefigure{(b)}}\label{fig:mps:log}    
    \def\@currentlabel{\thefigure{(c)}}\label{fig:mps:constant}
    \makeatother
\end{figure}

We can obtain analytic upper bounds on the depth needed to implement an arbitrary QUAC encoder using a mapping to matrix product states (MPS)~\cite{PerezGarcia2007}. Observe that Eq.~\eqref{eq:pauli_exp_encoder} is equivalent to the sequential generation picture of MPS \cite{Schon2005sequential}, in which a single ``bond'' register, in this case the $n$ data qubits, sequentially interacts with a number of ancilla qubits. To see the MPS structure directly, we can expand $\ket{0} = (\ket{+}+\ket{-})/\sqrt2$ in Eq.~\eqref{eq:pauli_exp_encoder} to find,
\begin{equation}\label{eq:mps}
    \mathcal{V}\ket{\psi} =
    2^{-m/2}\!\!\sum_{a_1, \ldots, a_m\in\{+,-\}}
    \ket{a_1,\ldots,a_m} \otimes A_m^{a_m}\cdots A_1^{a_1} C\ket{\psi}
\end{equation}
where $A_j^+=I$, $A_j^-=P_j$. This gives an MPS of bond dimension $2^n$, as shown in Fig.~\ref{fig:mps:1qex}.

The important property of the MPS representation is a bound on the rank of the reduced density matrix of any contiguous block of qubits, where we treat the $n$ output data qubits as a single site.
{
In what follows, we will aim to construct circuits that disentangle all ancilla into the $\ket{0}$ state. To ensure that these circuits work for arbitrary input states $\ket{\psi}$, it is sufficient to show that they work for the maximally mixed input state $\id/2^n$. Indeed, $\id/2^n$ is an equal mixture of the states in any orthonormal basis, and we can always choose a basis containing $\ket{\psi}$. If a circuit leaves a qubit in the pure state $\ket{0}$ for this mixture, it must do so for every state in the mixture, including $\ket{\psi}$. Let $\rho = \mathcal{V} \mathcal{V}^\dagger/2^n$ denote the encoded maximally mixed state and let $\rho_B = \mathrm{tr}_{\overbar{B}} (\rho)$ denote the reduced density matrix of a block $B$ of $\ell$ consecutive sites. Since $B$ can be separated from the rest of the system by cutting at most two virtual bonds, each of dimension $2^n$, we have \cite{PerezGarcia2007}
\begin{equation}\label{eq:mps_rank}
    \operatorname{rank}(\rho_B) \leq 2^{2n}.
\end{equation}
Since $\mathcal{V}$ is a Clifford isometry, $\rho_B$ is a stabilizer state. A Clifford acting on $B$ can therefore compress the block to $r=\log_2\operatorname{rank}(\rho_B)\leq 2n$ qubits, leaving the remaining $\ell-r$ qubits in the state $\ket{0}$~\cite{fattal2004entanglementstabilizerformalism}.
}

By recursively applying this compression in parallel to blocks of size $4n$, we can reduce the number of remaining qubits by approximately a factor of two at each step until at most $4n$ qubits remain, after which a final Clifford can disentangle the remaining ancillae and recover the original input state \cite{Verstraete2005RG,Malz2024MPS}.
Reversing this disentangling circuit gives an implementation of the QUAC encoder whose depth scales logarithmically in $m$, as shown in Fig.~\ref{fig:mps:log}. This $\log m$ scaling can be seen for the GHZ example in Fig.~\ref{fig:decimation_ex:ghz}. Indeed, the GHZ encoder cannot be implemented in sublogarithmic depth \cite{aharonov2018quantumcircuitdepthlower}, so the logarithmic scaling is tight in the worst case.

In certain cases we can implement the QUAC encoder in \textit{constant} depth without additional ancillae. This is possible whenever we can divide the ancilla qubits into blocks of bounded length that saturate Eq.~\eqref{eq:mps_rank}. This saturation occurs precisely when the binary symplectic labels of the Paulis corresponding to a block have rank $2n$ over $\mathbb{F}_2$, \textit{i.e.}, their products cover all $n$-qubit Paulis up to a phase. Such blocks are called \textit{injective} in the MPS literature \cite{PerezGarcia2007}.
Since the entanglement spectrum of stabilizer states is flat \cite{fattal2004entanglementstabilizerformalism}, saturation of the rank bound implies that the two virtual legs of each block are maximally entangled with its physical legs. Consequently, by applying a Clifford to each block of $\ell$ qubits, we can disentangle $\ell-2n$ qubits into the state $\ket{0}$, leaving behind~$n$ Bell pairs connecting each neighboring pair of blocks. By reversing this procedure, we can implement the encoder by first preparing all Bell pairs in parallel and then applying a Clifford to each block in parallel, as shown in Fig.~\ref{fig:mps:constant}. For fixed $n$ and bounded block length, this gives an implementation in depth $O(1)$. This explains the finite-depth cluster state encoder in Fig.~\ref{fig:decimation_ex:cluster}, where the blocks form full-rank pairs of $X$ and $Z$ after pulling through the $H$ gates.

Finally, the rank-saturation condition can be used to implement any QUAC encoder in constant depth with extra ancilla. The key observation is that we can insert ``dummy rotations'' with $\theta=0$ into the original circuit to increase the rank of a block without changing the implemented unitary. Specifically, if Paulis in a block have rank $r$, we can always add $2n-r$ dummy rotations of the form $R(0)$ or $HR(0)H$ to the end of a block to make it full-rank, since the corresponding single-qubit $Z$ and $X$ operators generate the full Pauli group. By dividing the encoder into blocks of bounded length and completing each block in this way, we obtain a constant-depth encoder for fixed $n$ with at most $2n-1$ additional ancillas per block. 
Since all dummy rotations have $\theta=0$, the corresponding ancillae can be measured simultaneously in the $X$ basis, recovering the original encoder in constant depth, up to Pauli corrections. By choosing blocks of size $2n$ and merging any shorter final block with the preceding one, we obtain at most $m/(2n)$ blocks, each requiring at most $2n-1$ dummy rotations. Thus, at most $m$ additional ancillae are required to achieve constant depth.
This construction is illustrated in Fig.~\ref{fig:decimation_ex:ghz_to_cluster}, where inserting a dummy $HR(0)H$ rotation between successive $Z$ rotations transforms the GHZ encoder into the cluster state encoder, reducing its depth from logarithmic to constant. 

While the MPS-based preparation circuits are useful to understand asymptotic scaling, we find that they lead to suboptimal constants in both depth and gate count, so we instead use our heuristic approaches based on graph decimation or reordered Pauli gadgets in the following section. 

\section{Applications of QUACs} \label{sec:applications}

We now investigate three concrete applications of QUACs. In Sec.~\ref{sec:batching}, we demonstrate tunable space-time tradeoffs by synthesizing QUACs with varying numbers of ancilla qubits. We study how the resulting depth and gate count change with ancilla count across a suite of algorithms, uncovering universal behavior with circuit-to-circuit differences largely determined by a pair of simple circuit parameters. In Sec.~\ref{sec:random_pauli}, we study a family of circuits inspired by digitized Hamiltonian time evolution, focusing on the ability of QUACs to reduce gate count. We implement the resulting QUACs on a 98-qubit trapped-ion quantum computer, finding that both the runtime and the effective error per time step are halved compared to optimized unitary circuits. Finally, in Sec.~\ref{sec:endtoend}, we show how a hybrid quantum-classical procedure can be used in conjunction with QUACs to reduce qubit number, allowing us to sample from a deep 500-qubit circuit with up to 100 non-Clifford gates on the same 98-qubit quantum computer. We verify the fidelity of the sampling procedure with an efficient XEB estimation routine.

\subsection{Space-time tradeoffs} \label{sec:batching}

\begin{figure}[t]
    \centering
    \includegraphics[width=\linewidth]{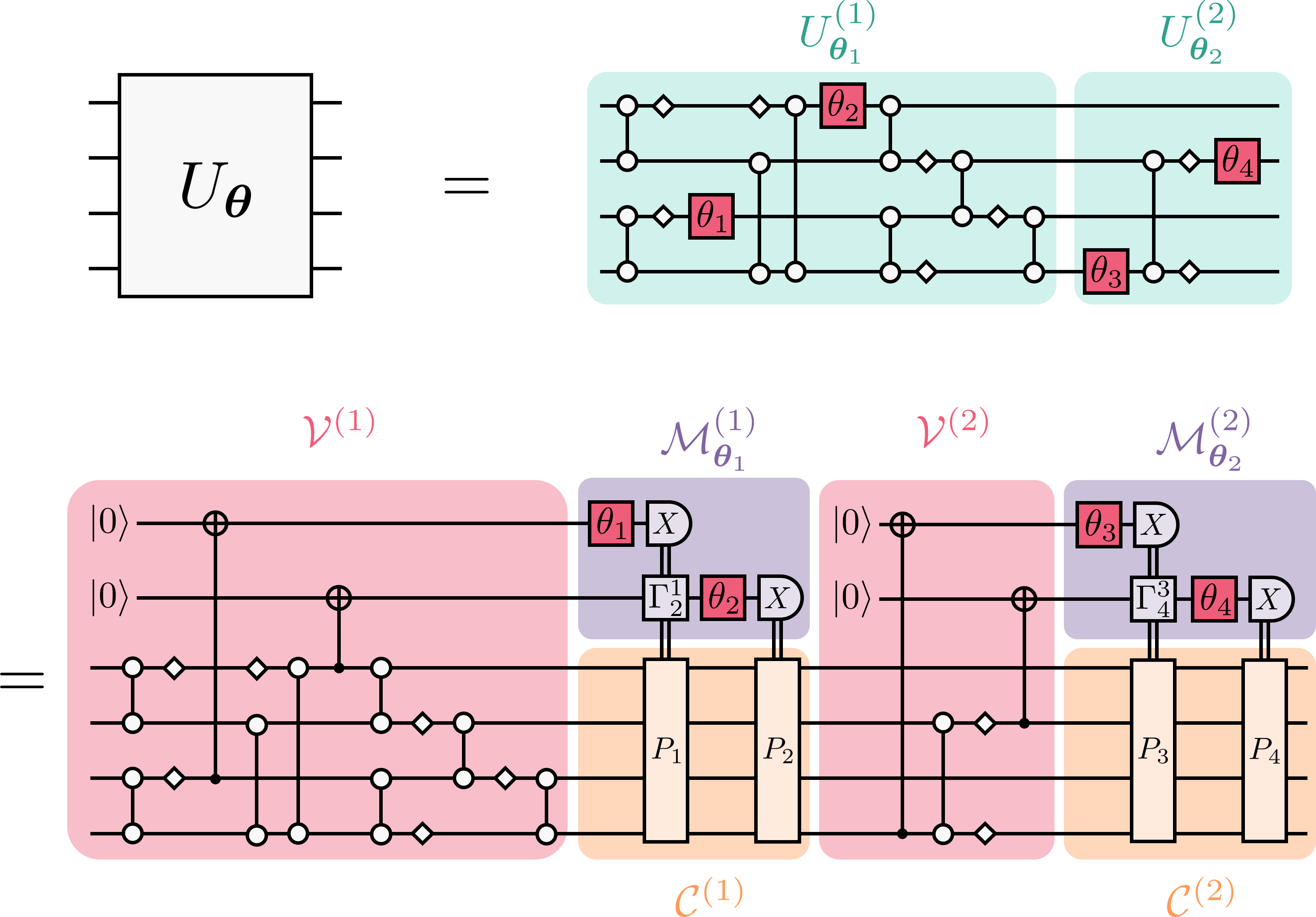}
    \caption{\textbf{Space-time tradeoffs in QUACs.} By dividing circuits into subcircuits and turning each into a QUAC, we get an adaptive circuit that uses a number of ancilla equal to the maximum number of non-Clifford rotations across the subcircuits (here equal to 2).}
    \label{fig:batching}
\end{figure}

So far, our compilation scheme introduces a number of ancilla qubits equal to the number of non-Clifford gates in $U_{\bm{\theta}}$, which typically scales like the circuit volume of $U_{\bm{\theta}}$. This represents a maximal space-time tradeoff, where we introduce a large number of ancilla qubits to reduce circuit depth as much as possible, 
as illustrated by the encoder-depth reductions in
Fig.~\ref{fig:decimation_ex:ghz},\ref{fig:decimation_ex:cluster}. Now, we show how the number of ancillae can be reduced to as few as one, allowing us to smoothly tune the space-time tradeoff.

The approach is very simple. Rather than compiling all $m$ non-Clifford gates in $U_{\bm{\theta}}$ all at once, we split $U_{\bm{\theta}}$ into $r$ subcircuits $U_i$ each containing $m_i$  non-Clifford gates with $\sum_{i=1}^r m_i = m$ such that $U_{\bm{\theta}}=\prod_{i=1}^r U^{(i)}_{\bm{\theta}_i}$ where $\bm{\theta} = (\bm{\theta}_1,\dots,\bm{\theta}_r)$. For each subcircuit $U^{(i)}_{\bm{\theta}_i}$ we perform the compilation procedure described in Sec.~\ref{sec:construction} to produce a decomposition $U^{(i)}_{\bm{\theta}_i} = \mathcal{C}^{(i)} \mathcal{M}^{(i)}_{\bm{\theta}_i}\mathcal{V}^{(i)}$, which requires preparing and measuring $m_i$ ancillae. Each encoder $\mathcal{V}^{(i)}$ is individually optimized using the graph decimation approach. Since the $i$-th QUAC implements $U^{(i)}_{\bm{\theta}_i}$ exactly---meaning it works on arbitrary input states and produces the complete quantum output state---we can simply chain each QUAC together to produce an adaptive circuit for $U_{\bm{\theta}}$, see Fig.~\ref{fig:batching}. By re-initializing the ancillae after each subcircuit, the entire circuit can be run using only $\max_i (m_i)$ ancillae.

This approach enables a tunable space-time tradeoff where $m_i$, the number of ancilla per subcircuit, represents space, and the resulting circuit depth represents time. From now on, suppose $m_i = a$ for all $i$, where $a$ is our maximum capacity for ancilla (the last circuit in the batch may in general have $m_i<a$, but here we assume that $a$ divides $m$). Then, $a$ represents the number of non-Clifford rotations per subcircuit. To understand how the depth $D(a)$ scales with the number of ancilla qubits $a$, write
\begin{equation} \label{eq:depth_decomp}
    D(a) = \sum_{i=1}^{r} D_i(a),
\end{equation}
where $r=m/a$ is the total number of subcircuits and $D_i(a)$ is the optimized depth needed to implement $\mathcal{V}_i$. Let $d(a)$ be the average depth needed to implement the QUAC encoder across all subcircuits. Then Eq.~\eqref{eq:depth_decomp} gives
\begin{equation} \label{eq:batch_depth}
    D(a)=\frac{m}{a}d(a).
\end{equation}
Thus, increasing the ancilla budget $a$ has two competing effects. First, we lower the number of subcircuits, leading to the $1/a$ suppression in depth. Second, we increase the number of non-Clifford rotations in each subcircuit, which can increase depth depending on how $d(a)$ scales with $a$. In Sec.~\ref{sec:mps}, we saw two analytical regimes, one with $d(a)= O(\log a)$ (achievable for all QUACs without extra ancilla), and another with $d(a) = O(1)$ (achievable for QUACs corresponding to injective MPS, or all QUACs with additional ancilla). These respectively give depths $D(a) = O(a^{-1} \log a)$ and $D(a) = O(a^{-1})$. In general, we expect our heuristic graph decimation compiler to land somewhere in this range, such that $d(a)$ is a weakly increasing function of $a$ and therefore $D(a)$ decreases slightly slower than $1/a$. 

\subsubsection{Algorithmic benchmark circuits} \label{sec:algos}

\begin{figure*}[t]
\centering

\begin{minipage}[c]{\textwidth}
    \begingroup
    \centering
    \small
\def\quacTableMarkerA#1{%
\tikz[baseline=-0.5ex,x=1.4ex,y=1.4ex]{\definecolor{quacTableColor}{HTML}{#1}%
\path[use as bounding box] (-0.75,-0.75) rectangle (0.75,0.75);
\path[fill=quacTableColor,draw=none,opacity=1,line cap=round,line join=round] (-0.5,0) -- (0.5,-0.5) -- (0.5,0.5) -- cycle;}}
\def\quacTableMarkerB#1{%
\tikz[baseline=-0.5ex,x=1.4ex,y=1.4ex]{\definecolor{quacTableColor}{HTML}{#1}%
\path[use as bounding box] (-0.75,-0.75) rectangle (0.75,0.75);
\path[fill=quacTableColor,draw=none,opacity=1,line cap=round,line join=round] (-0.25,-0.5) -- (0,-0.25) -- (0.25,-0.5) -- (0.5,-0.25) -- (0.25,0) -- (0.5,0.25) -- (0.25,0.5) -- (0,0.25) -- (-0.25,0.5) -- (-0.5,0.25) -- (-0.25,0) -- (-0.5,-0.25) -- cycle;}}
\def\quacTableMarkerC#1{%
\tikz[baseline=-0.5ex,x=1.4ex,y=1.4ex]{\definecolor{quacTableColor}{HTML}{#1}%
\path[use as bounding box] (-0.75,-0.75) rectangle (0.75,0.75);
\path[fill=quacTableColor,draw=none,opacity=1,line cap=round,line join=round] (0,-0.707107) -- (0.707107,0) -- (0,0.707107) -- (-0.707107,0) -- cycle;}}
\def\quacTableMarkerD#1{%
\tikz[baseline=-0.5ex,x=1.4ex,y=1.4ex]{\definecolor{quacTableColor}{HTML}{#1}%
\path[use as bounding box] (-0.75,-0.75) rectangle (0.75,0.75);
\path[draw=quacTableColor,fill=none,line width=0.6pt,opacity=1,line cap=round,line join=round] (0,0) -- (0,0.5) (0,0) -- (-0.4,-0.25) (0,0) -- (0.4,-0.25);}}
\def\quacTableMarkerE#1{%
\tikz[baseline=-0.5ex,x=1.4ex,y=1.4ex]{\definecolor{quacTableColor}{HTML}{#1}%
\path[use as bounding box] (-0.75,-0.75) rectangle (0.75,0.75);
\path[fill=quacTableColor,draw=none,opacity=1,line cap=round,line join=round] (0,-0.5) -- (0.5,0.5) -- (-0.5,0.5) -- cycle;}}
\def\quacTableMarkerF#1{%
\tikz[baseline=-0.5ex,x=1.4ex,y=1.4ex]{\definecolor{quacTableColor}{HTML}{#1}%
\path[use as bounding box] (-0.75,-0.75) rectangle (0.75,0.75);
\path[fill=quacTableColor,draw=none,opacity=1,line cap=round,line join=round] (0,0.5) -- (-0.5,-0.5) -- (0.5,-0.5) -- cycle;}}
\def\quacTableMarkerG#1{%
\tikz[baseline=-0.5ex,x=1.4ex,y=1.4ex]{\definecolor{quacTableColor}{HTML}{#1}%
\path[use as bounding box] (-0.75,-0.75) rectangle (0.75,0.75);
\path[fill=quacTableColor,draw=none,opacity=1,line cap=round,line join=round] (-0.5,-0.5) -- (0.5,-0.5) -- (0.5,0.5) -- (-0.5,0.5) -- cycle;}}
\def\quacTableMarkerH#1{%
\tikz[baseline=-0.5ex,x=1.4ex,y=1.4ex]{\definecolor{quacTableColor}{HTML}{#1}%
\path[use as bounding box] (-0.75,-0.75) rectangle (0.75,0.75);
\path[fill=quacTableColor,draw=none,opacity=1,line cap=round,line join=round] (0,-0.5) .. controls (0.132602,-0.5) and (0.25979,-0.447317) .. (0.353553,-0.353553) .. controls (0.447317,-0.25979) and (0.5,-0.132602) .. (0.5,0) .. controls (0.5,0.132602) and (0.447317,0.25979) .. (0.353553,0.353553) .. controls (0.25979,0.447317) and (0.132602,0.5) .. (0,0.5) .. controls (-0.132602,0.5) and (-0.25979,0.447317) .. (-0.353553,0.353553) .. controls (-0.447317,0.25979) and (-0.5,0.132602) .. (-0.5,0) .. controls (-0.5,-0.132602) and (-0.447317,-0.25979) .. (-0.353553,-0.353553) .. controls (-0.25979,-0.447317) and (-0.132602,-0.5) .. (0,-0.5) -- cycle;}}
\def\quacTableMarkerI#1{%
\tikz[baseline=-0.5ex,x=1.4ex,y=1.4ex]{\definecolor{quacTableColor}{HTML}{#1}%
\path[use as bounding box] (-0.75,-0.75) rectangle (0.75,0.75);
\path[draw=quacTableColor,fill=none,line width=0.6pt,opacity=1,line cap=round,line join=round] (0,0) -- (0,-0.5) (0,0) -- (0.4,0.25) (0,0) -- (-0.4,0.25);}}
\def\quacTableMarkerJ#1{%
\tikz[baseline=-0.5ex,x=1.4ex,y=1.4ex]{\definecolor{quacTableColor}{HTML}{#1}%
\path[use as bounding box] (-0.75,-0.75) rectangle (0.75,0.75);
\path[fill=quacTableColor,draw=none,opacity=1,line cap=round,line join=round] (0.5,0) -- (-0.5,0.5) -- (-0.5,-0.5) -- cycle;}}
\def\quacTableMarkerK#1{%
\tikz[baseline=-0.5ex,x=1.4ex,y=1.4ex]{\definecolor{quacTableColor}{HTML}{#1}%
\path[use as bounding box] (-0.75,-0.75) rectangle (0.75,0.75);
\path[draw=quacTableColor,fill=none,line width=0.6pt,opacity=1,line cap=round,line join=round] (0,0) -- (-0.5,0) (0,0) -- (0.25,-0.4) (0,0) -- (0.25,0.4);}}
\def\quacTableMarkerL#1{%
\tikz[baseline=-0.5ex,x=1.4ex,y=1.4ex]{\definecolor{quacTableColor}{HTML}{#1}%
\path[use as bounding box] (-0.75,-0.75) rectangle (0.75,0.75);
\path[draw=quacTableColor,fill=none,line width=0.6pt,opacity=1,line cap=round,line join=round] (0,-0.5) -- (0,0.5);}}
\def\quacTableMarkerM#1{%
\tikz[baseline=-0.5ex,x=1.4ex,y=1.4ex]{\definecolor{quacTableColor}{HTML}{#1}%
\path[use as bounding box] (-0.75,-0.75) rectangle (0.75,0.75);
\path[fill=quacTableColor,draw=none,opacity=1,line cap=round,line join=round] (0,0.5) -- (-0.112257,0.154508) -- (-0.475528,0.154508) -- (-0.181636,-0.059017) -- (-0.293893,-0.404508) -- (0,-0.190983) -- (0.293893,-0.404508) -- (0.181636,-0.059017) -- (0.475528,0.154508) -- (0.112257,0.154508) -- cycle;}}
\def\quacTableMarkerN#1{%
\tikz[baseline=-0.5ex,x=1.4ex,y=1.4ex]{\definecolor{quacTableColor}{HTML}{#1}%
\path[use as bounding box] (-0.75,-0.75) rectangle (0.75,0.75);
\path[draw=quacTableColor,fill=none,line width=0.6pt,opacity=1,line cap=round,line join=round] (0,0) -- (0.5,0) (0,0) -- (-0.25,0.4) (0,0) -- (-0.25,-0.4);}}
\def\quacTableMarkerO#1{%
\tikz[baseline=-0.5ex,x=1.4ex,y=1.4ex]{\definecolor{quacTableColor}{HTML}{#1}%
\path[use as bounding box] (-0.75,-0.75) rectangle (0.75,0.75);
\path[fill=quacTableColor,draw=none,opacity=1,line cap=round,line join=round] (0,0.5) -- (-0.433013,0.25) -- (-0.433013,-0.25) -- (0,-0.5) -- (0.433013,-0.25) -- (0.433013,0.25) -- cycle;}}
\def\quacTableMarkerP#1{%
\tikz[baseline=-0.5ex,x=1.4ex,y=1.4ex]{\definecolor{quacTableColor}{HTML}{#1}%
\path[use as bounding box] (-0.75,-0.75) rectangle (0.75,0.75);
\path[fill=quacTableColor,draw=none,opacity=1,line cap=round,line join=round] (-0.25,0.433013) -- (-0.5,0) -- (-0.25,-0.433013) -- (0.25,-0.433013) -- (0.5,0) -- (0.25,0.433013) -- cycle;}}
\def\quacTableMarkerQ#1{%
\tikz[baseline=-0.5ex,x=1.4ex,y=1.4ex]{\definecolor{quacTableColor}{HTML}{#1}%
\path[use as bounding box] (-0.75,-0.75) rectangle (0.75,0.75);
\path[fill=quacTableColor,draw=none,opacity=1,line cap=round,line join=round] (0,-0.707107) -- (0.424264,0) -- (0,0.707107) -- (-0.424264,0) -- cycle;}}
\def\quacTableMarkerR#1{%
\tikz[baseline=-0.5ex,x=1.4ex,y=1.4ex]{\definecolor{quacTableColor}{HTML}{#1}%
\path[use as bounding box] (-0.75,-0.75) rectangle (0.75,0.75);
\path[draw=quacTableColor,fill=none,line width=0.6pt,opacity=1,line cap=round,line join=round] (-0.5,0) -- (0.5,0) (0,-0.5) -- (0,0.5);}}
\def\quacTableMarkerS#1{%
\tikz[baseline=-0.5ex,x=1.4ex,y=1.4ex]{\definecolor{quacTableColor}{HTML}{#1}%
\path[use as bounding box] (-0.75,-0.75) rectangle (0.75,0.75);
\path[fill=quacTableColor,draw=none,opacity=1,line cap=round,line join=round] (-0.191342,0.46194) -- (-0.46194,0.191342) -- (-0.46194,-0.191342) -- (-0.191342,-0.46194) -- (0.191342,-0.46194) -- (0.46194,-0.191342) -- (0.46194,0.191342) -- (0.191342,0.46194) -- cycle;}}
\def\quacTableMarkerT#1{%
\tikz[baseline=-0.5ex,x=1.4ex,y=1.4ex]{\definecolor{quacTableColor}{HTML}{#1}%
\path[use as bounding box] (-0.75,-0.75) rectangle (0.75,0.75);
\path[draw=quacTableColor,fill=none,line width=0.6pt,opacity=1,line cap=round,line join=round] (-0.5,-0.5) -- (0.5,0.5) (-0.5,0.5) -- (0.5,-0.5);}}
\def\quacTableMarkerU#1{%
\tikz[baseline=-0.5ex,x=1.4ex,y=1.4ex]{\definecolor{quacTableColor}{HTML}{#1}%
\path[use as bounding box] (-0.75,-0.75) rectangle (0.75,0.75);
\path[fill=quacTableColor,draw=none,opacity=1,line cap=round,line join=round] (0,0.5) -- (-0.475528,0.154508) -- (-0.293893,-0.404508) -- (0.293893,-0.404508) -- (0.475528,0.154508) -- cycle;}}
\def\quacTableMarkerV#1{%
\tikz[baseline=-0.5ex,x=1.4ex,y=1.4ex]{\definecolor{quacTableColor}{HTML}{#1}%
\path[use as bounding box] (-0.75,-0.75) rectangle (0.75,0.75);
\path[fill=quacTableColor,draw=none,opacity=1,line cap=round,line join=round] (-0.166667,-0.5) -- (0.166667,-0.5) -- (0.166667,-0.166667) -- (0.5,-0.166667) -- (0.5,0.166667) -- (0.166667,0.166667) -- (0.166667,0.5) -- (-0.166667,0.5) -- (-0.166667,0.166667) -- (-0.5,0.166667) -- (-0.5,-0.166667) -- (-0.166667,-0.166667) -- cycle;}}
\begin{tabular}{lrrrrrr@{\hspace{2em}}lrrrrrr}
\toprule
Circuit & $n$ & $m$ & $g$ & $d$ & $\gamma$ & $\lambda$ & Circuit & $n$ & $m$ & $g$ & $d$ & $\gamma$ & $\lambda$ \\
\midrule
\quacTableMarkerA{69D3BE}\enspace 2D Fermi-Hubbard dynamics & 40 & 576 & 1664 & 116 & 1.35 & \textbf{19.31} & \quacTableMarkerL{8664A0}\enspace Unary iteration & 8 & 55 & 66 & 49 & 1.83 & 2.47 \\
\quacTableMarkerB{749FB1}\enspace Fermionic FFT & 32 & 194 & 411 & 122 & 1.47 & 4.96 & \quacTableMarkerM{996299}\enspace Factor 21 via QPE & 15 & 71 & 74 & 23 & 1.96 & 6.30 \\
\quacTableMarkerC{7889AB}\enspace 50-bit Cuccaro Adder & 101 & 395 & 689 & 307 & 1.57 & 3.53 & \quacTableMarkerN{A06296}\enspace 1D TFIM dynamics & 26 & 1275 & 1250 & 100 & 2.02 & \textbf{25.25} \\
\quacTableMarkerD{7889AB}\enspace QROM & 19 & 996 & 1729 & 1081 & 1.58 & 2.52 & \quacTableMarkerO{AD6191}\enspace  $k$-Nearest-neighbors & 129 & 576 & 512 & 323 & 2.12 & 3.37 \\
\quacTableMarkerE{7A81A9}\enspace 25-bit Cuccaro Adder & 51 & 195 & 319 & 149 & 1.61 & 3.45 & \quacTableMarkerP{AD6191}\enspace  $k$-Nearest-neighbors & 25 & 108 & 96 & 63 & 2.12 & 3.24 \\
\quacTableMarkerF{7B7EA9}\enspace 10-bit Cuccaro Adder & 21 & 75 & 120 & 60 & 1.62 & 3.25 & \quacTableMarkerQ{AD6191}\enspace  $k$-Nearest-neighbors & 67 & 297 & 264 & 168 & 2.12 & 3.34 \\
\quacTableMarkerG{7C78A7}\enspace NH dynamics (Bravyi-Kitaev) & 10 & 360 & 539 & 308 & 1.67 & 2.92 & \quacTableMarkerR{B8608D}\enspace QFT & 63 & 4725 & 3906 & 246 & 2.21 & \textbf{35.09} \\
\quacTableMarkerH{7C75A6}\enspace LiH dynamics (parity) & 12 & 640 & 941 & 562 & 1.68 & 2.81 & \quacTableMarkerS{CC5F86}\enspace 10-bit QFT Adder & 20 & 405 & 290 & 90 & 2.40 & 7.72 \\
\quacTableMarkerI{7F68A3}\enspace Bucket-brigade QRAM & 20 & 96 & 126 & 59 & 1.76 & 3.76 & \quacTableMarkerT{D35F83}\enspace 25-bit QFT Adder & 50 & 2700 & 1850 & 240 & 2.46 & \textbf{18.96} \\
\quacTableMarkerJ{8064A2}\enspace Gidney Comparator & 21 & 70 & 89 & 57 & 1.79 & 2.79 & \quacTableMarkerU{F36F6F}\enspace HHL linear solver & 7 & 410 & 196 & 179 &\textbf{ 3.09} & 3.39 \\
\quacTableMarkerK{8564A0}\enspace Grover search for SAT & 11 & 126 & 153 & 103 & 1.82 & 2.71 & \quacTableMarkerV{FF9A56}\enspace Deep Neural Network & 16 & 453 & 147 & 50 & \textbf{4.08} & \textbf{12.00} \\
\bottomrule
\end{tabular}
\vspace{0.4cm}
\endgroup
\end{minipage}
\begin{minipage}[c]{\textwidth}
    \centering
    \includegraphics[width=\linewidth]{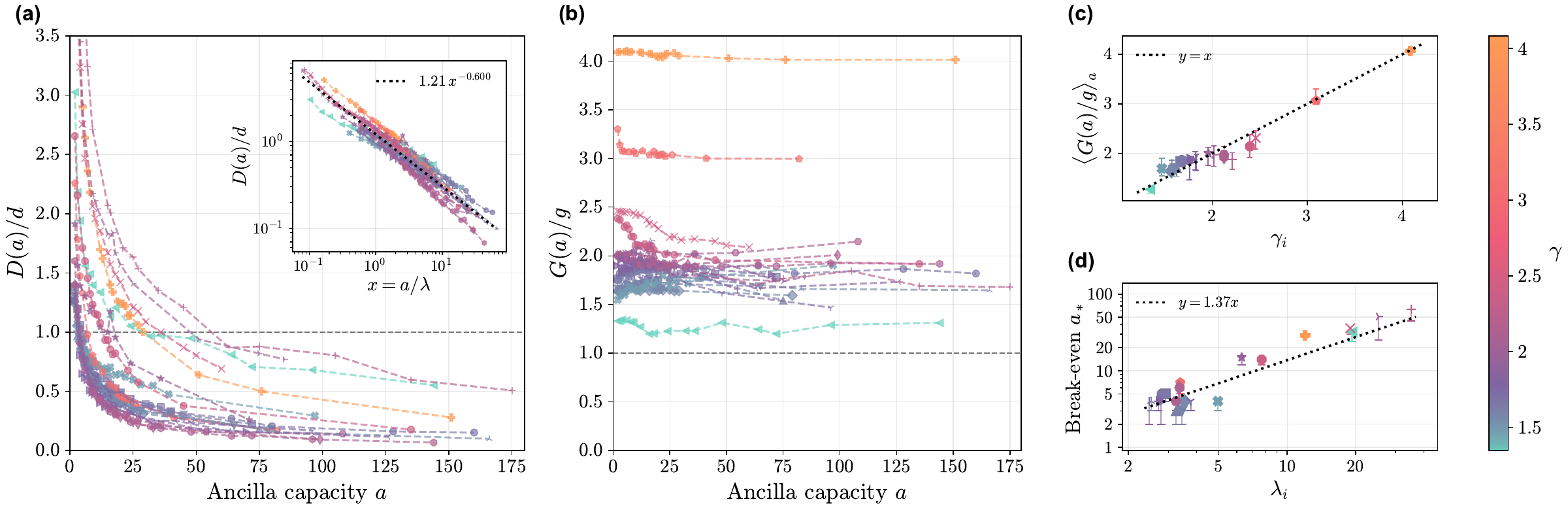}
\end{minipage}\hfill
\caption{\textbf{QUACs performance across algorithms.} Table: Circuit statistics after pytket optimization. Values corresponding to visually obvious outliers are bolded. (a) The relative depth $D_i(a)/d_i$ as a function of $a$. The inset shows the collapse of the lines when normalizing the horizontal axis by the circuit-dependent factor $\lambda_i = (g_i+m_i)/d_i$. (b) Relative two-qubit gate count $G_i(a)/g_i$ as a function of $a$. Observe that each line is relatively flat across all values of $a$. (c) Averaged value of $G_i(a)/g_i$ across all $a$ versus the circuit-dependent factor $\gamma_i = (g_i+m_i)/g_i$. Error bars in the points denote the maximum and minimum value of $G_i(a)/g_i$ across all values of $a$. (d) The break-even value of $a$, defined as the first sampled value at which $D_i(a_*) \leq d_i$. The lower bar denotes the largest sampled capacity for which $D_i >d_i$, so the true break-even point lies somewhere within the indicated range.
}
\label{fig:algo_suite}
    \makeatletter      
    \def\@currentlabel{\thefigure{(a)}}\label{fig:algo_suite:depth}
    \def\@currentlabel{\thefigure{(b)}}\label{fig:algo_suite:gates}
    \def\@currentlabel{\thefigure{(c)}}\label{fig:algo_suite:gamma}
    \def\@currentlabel{\thefigure{(d)}}\label{fig:algo_suite:lambda}
    \makeatother
\end{figure*}

We now apply QUACs to a suite of benchmark circuits spanning several applications and a range of circuit parameters. For each circuit, we use \texttt{pytket} \cite{pytket} to express the circuit in the Clifford~$+$~$R(\theta)$ basis, and then to optimize the two-qubit gate count, depth, and $R(\theta)$ count. We then generate QUACs with several values of $a$, the total ancilla capacity, using the construction described in Sec.~\ref{sec:graph_decimation_main}. If $a$ does not divide the total number of non-Cliffords then the final subcircuit will contain $<a$ ancilla, potentially increasing its depth. Therefore, we chose values of $a$ such that the final subcircuit had at least $a/2$ non-Clifford rotations to minimize the effect. After compiling a QUAC for each subcircuit, we perform a final pass where we globally reschedule the two-qubit gates, allowing gates from different subcircuits to be performed in parallel whenever permitted by qubit availability and adaptive measurement dependencies.

Our goal is to determine how the two-qubit gate count and depth of the resulting QUACs depend on $a$, and how the performance varies from circuit to circuit. For each circuit $i$, let $n_i$, $g_i$, $d_i$, and $m_i$ denote the qubit number, two-qubit gate count, two-qubit gate depth, and non-Clifford rotation count of the pytket optimized circuit, and let $G_i(a)$ and $D_i(a)$ denote the two-qubit gate count and depth of the corresponding QUAC with $a$ ancilla qubits. We are chiefly interested in the relative quantities $G_i(a)/g_i$ and $D_i(a)/d_i$ that characterize the resources needed for QUACs relative to the original unitary circuits.

Across all benchmark circuits, increasing the ancilla capacity $a$ generally reduces the relative depth [Fig.~\ref{fig:algo_suite:depth}] while inducing little variation in relative gate count (except at small $a$) [Fig.~\ref{fig:algo_suite:gates}]. We can understand the circuit-to-circuit differences by studying the direct QUAC encoder for each circuit, obtained by replacing every non-Clifford rotation with a \CNOT as in Fig.~\ref{fig:main:separated}. The original circuit contains $g_i$ two-qubit gates and $m_i$ non-Clifford gates, so the direct encoder has $g_i+m_i$ two-qubit gates, resulting in a gate count overhead of $\gamma_i=(g_i+m_i)/g_i$. As Fig.~\ref{fig:algo_suite:gamma} shows, $G_i(a)/g_i$ averaged over $a$ is roughly equal to $\gamma_i$. Thus, even though the gate decomposition of the pytket circuit is largely abstracted away during compilation, the heuristic compiler recovers roughly the same gate count as the direct encoder, but redistributes those gates over fewer layers. Since $\gamma_i=1+m_i/g_i$, this overhead is smaller for circuits with lower non-Clifford density, $m/g$, i.e., fewer non-Clifford rotations per two-qubit gate. For every circuit in this benchmark suite, the QUAC uses more two-qubit gates than the original pytket circuit; however, we will give examples below where QUAC compilation also reduces the gate count.

The gate count of the direct encoder also gives a natural scale for comparing depths. To match the original depth $d_i$, the QUAC must execute approximately $\lambda_i=(g_i+m_i)/d_i$ two-qubit gates per layer. Writing $\lambda_i=\gamma_i(g_i/d_i)$ shows that the parallelism required for the QUAC to have depth $d_i$ depends on both the gate count overhead $\gamma_i$ and the parallelism $g_i/d_i$ of the original circuit. To isolate the effect of the latter, consider running $k$ copies of the circuit in parallel. The gate count overhead stays the same, while $g_i/d_i$, and hence $\lambda_i$, increases by a factor of $k$. With $ka$ ancillas, the $k$ QUACs can run side by side at the same relative depth as one copy with $a$ ancillas. This suggests that an increase in $\lambda_i$ can be balanced by an equivalent increase of $a$, motivating us to plot the relative depth curves against $a/\lambda_i$.
The inset of Fig.~\ref{fig:algo_suite:depth} shows that this rescaling gives a good collapse across the benchmark circuits. 
In particular, the break-even capacity, \textit{i.e.}\ the first value $a_*$ for which $D_i(a_*) \leq d_i$, is directly correlated with $\lambda_i$, see Fig.~\ref{fig:algo_suite:lambda}.
The functional form of the collapsed depth curves has some variation between circuits, as expected from the MPS argument which gives a $\log(a)/a$ decay for some circuits and $1/a$ for others.
A least-squares fit across all curves cannot distinguish between a logarithmic decay $A\log(Bx)/x$ and a power-law $Ax^{-\alpha}$ where $x=a/\lambda_i$. The power-law fit shown in the inset, for example, gives $A=1.21$ and $\alpha = 0.600$, corresponding to a depth reduction of about $34\%$ each time ancilla capacity is doubled. This fit also predicts a break-even capacity $1.37\lambda$, consistent with Fig.~\ref{fig:algo_suite:lambda}.

The two circuit parameters thus capture different aspects of QUAC compilation: $\gamma_i$ predicts the gate-count overhead and $\lambda_i$ predicts the number of ancilla needed to break even in depth. These parameters need not be correlated: the HHL linear solver circuit has the second largest $\gamma_i$ but an ordinary $\lambda_i$ (relative to the benchmark ensemble), while the 2D Fermi-Hubbard dynamics circuit has the smallest $\gamma_i$ and one of the largest $\lambda_i$. Overall, these benchmark results suggest that QUAC compilation is more effective for circuits with a large ratio of two-qubit gates to non-Clifford gates (giving small $\gamma_i$) and circuits with little parallelism to begin with (giving small $\lambda_i$).

\subsection{Optimizing time evolution circuits} \label{sec:random_pauli}

We have seen that QUACs permit tunable spacetime tradeoffs with only a modest increase in the number of two-qubit gates across a range of algorithms. 
Here, we present a particular benchmark inspired by digital time evolution where QUACs give rise to approximately 2$\times$ reductions in two-qubit gate count, in addition to the tunable depth savings established previously, by utilizing measurement-based uncomputation. We demonstrate that these improved circuit metrics translate directly into both substantially higher fidelity and throughput when executing these circuits on hardware.

\begin{figure}
    \centering
    \includegraphics[width=\linewidth]{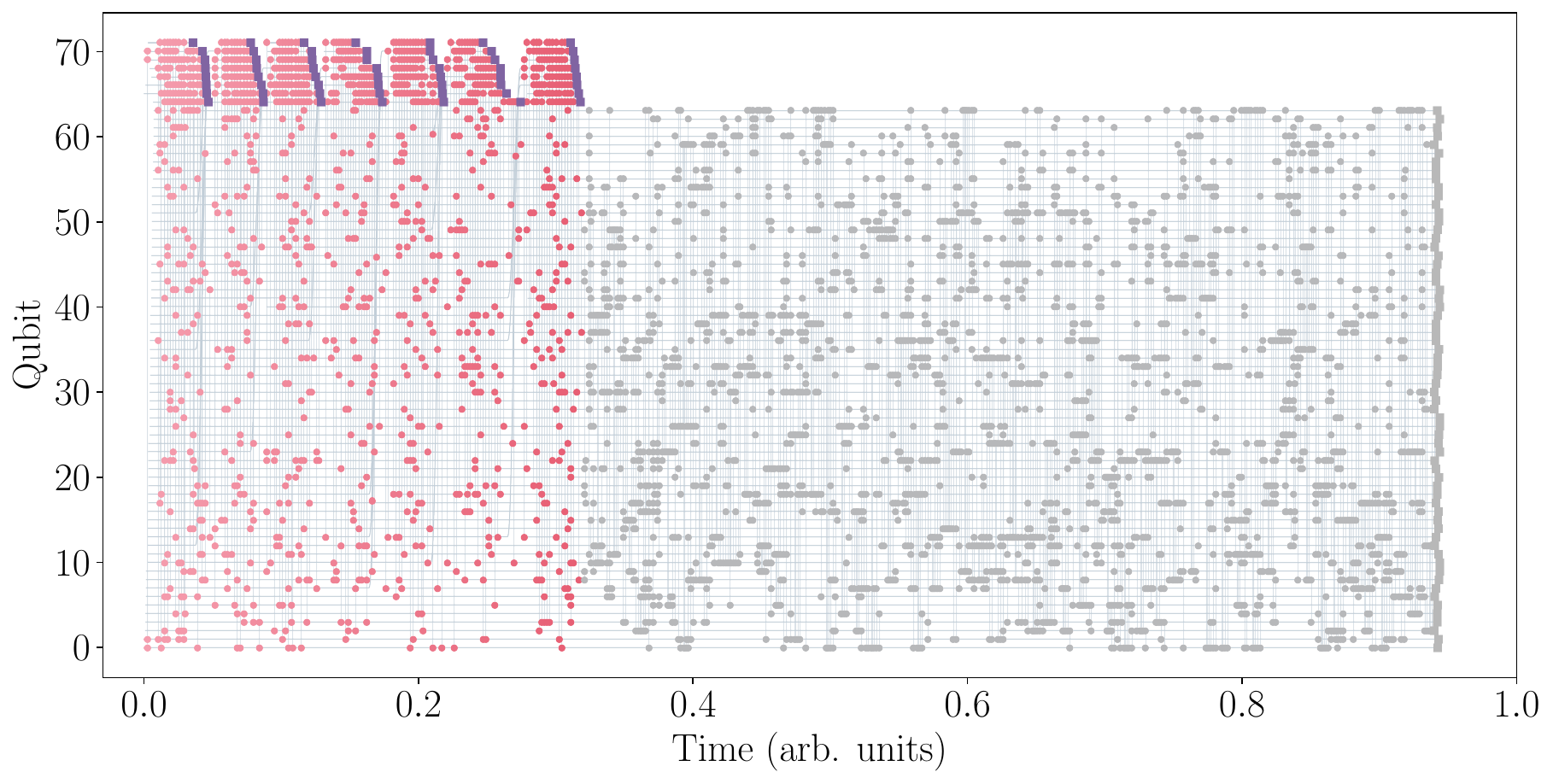}
    \caption{\textbf{QUACs as realized on quantum hardware}. This depicts the mirror circuit $M_1$ in Eq.~\eqref{eqn:mixed-mirrored} for a 64-qubit circuit with 56 random Pauli exponentials as it would run on the trapped-ion processor that we used. The colored section corresponds to the QUAC and the greyscale section to the unitary circuit. Each pink or grey circle represents one endpoint of a two-qubit gate, while purple squares represent adaptive measurements. Observe how the QUAC consists of 7 rounds, each measuring 8 ancilla. Permutations of qubits between rounds are not shown.}
    \label{fig:shotplot}
\end{figure}

\begin{figure*}[t]
    \centering
    \includegraphics[width=\linewidth]{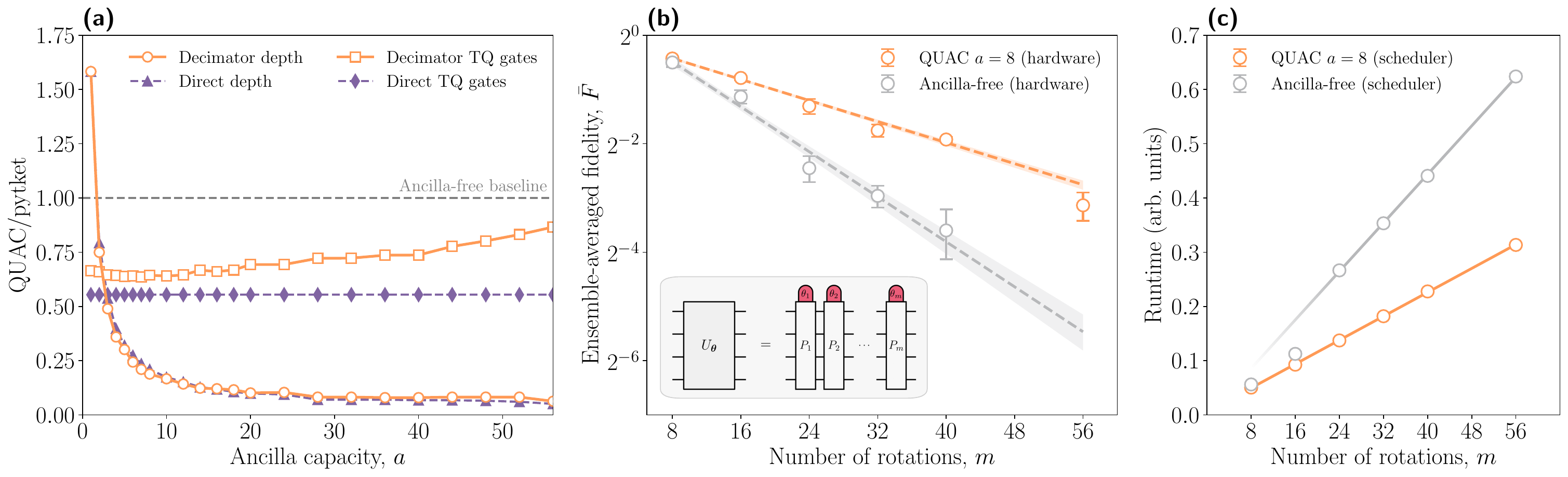}
    \caption{\textbf{Benchmarking random Pauli exponential circuits on hardware}.
    (a) Space-time tradeoffs for a fixed random sequence of Pauli exponentials. Both the two-qubit (TQ) gate count and TQ depth of the QUAC circuit, where the encoder is optimized using either graph decimation (orange lines, Sec.~\ref{sec:graph_decimation_main}) or direct reordering (purple lines, Sec.~\ref{sec:pauli_exp}), are shown as a function of ancilla capacity $a$. All curves are normalized by the pytket-optimized TQ gate count or depth. By construction the direct reordering optimization approach keeps the TQ gate count fixed at around half the ancilla-free baseline, but exhibits slightly higher depths at $a < 16$. 
    (b) Hardware results. Ensemble-averaged fidelity of the QUAC and ancilla-free compilations extracted via mirror circuit fidelity estimation on a 98-qubit quantum computer.
    The data for circuits containing a variable number of Pauli exponentials are fit to an exponential model $\bar{F} = A(1-\epsilon)^m$ using a Bayesian approach. The dashed lines represent the medians of the posterior distribution and the shaded regions represent a 68\% credible interval. (c) Circuit runtime of the QUAC and ancilla-free compilations estimated by running the circuit through the quantum computer's classical software stack to evaluate the routing, gate scheduling, and ion transport that would be performed when executing the circuit. After transient behavior at small $m$, where pytket is able to find additional simplifications, the runtime of both compilation strategies exhibits approximately linear growth with $m$. 
    }
    \label{fig:random-pauli-exponentials}
    \makeatletter      
    \def\@currentlabel{\thefigure{(a)}}\label{fig:random-pauli-exponentials:metrics}
    \def\@currentlabel{\thefigure{(b)}}\label{fig:random-pauli-exponentials:fidelity}
    \def\@currentlabel{\thefigure{(c)}}\label{fig:random-pauli-exponentials:time}
    \makeatother
\end{figure*}

Pauli exponentials are an important subroutine in quantum algorithms, arising naturally in the context of digitized time evolution and variational state preparation associated with Hamiltonians from across condensed matter and quantum chemistry.
When the Hamiltonian is naturally expressed in terms of fermionic operators, a qubit Hamiltonian can be obtained via a fermion-to-qubit mapping. Standard choices such as the Jordan-Wigner or Bravyi-Kitaev transformations generically introduce high-weight Pauli operators with weight $O(n)$ and $O(\log n)$ respectively, although other strategies can trade additional qubit overhead for lower Pauli weight~\cite{DerbyCompact}.
Our goal is to capture these general features of digital time-evolution circuits, namely their construction from Pauli exponentials and the possibility of high-weight Pauli strings, without imposing the specific structure associated with a particular application instance. Consequently, we construct unitary circuits built from random Pauli exponentials with tunable (average) Pauli weight $W$:
\begin{equation} \label{eqn:random-pauli-exps}
    U_{\bm{\theta}} = \prod_{i=1}^m R_{P_i}(\theta_i),
\end{equation}
where each Pauli $P_i$ is drawn independently from a distribution $\mu_W$ on $n$-qubit Pauli strings, i.e., $P_1, \dots, P_m \sim \mu_W$. Note that random circuits of the form~\eqref{eqn:random-pauli-exps} are not only representative of generic time evolution in many-body systems, but also arise explicitly in the context of randomized approaches to digital time evolution such as qDRIFT~\cite{qdrift}, where the distribution $\mu$ is determined by the coefficients of Pauli strings in the system's Hamiltonian.

For the purposes of benchmarking QUAC performance, we fix the distribution $\mu_W$ according to the following procedure. For each $i \in \{ 1, \dots, m \}$, select $\ell$ sites at random without replacement from the possible $n$ sites and populate each selected site with a uniformly random Pauli operator belonging to $\{ I, X, Y, Z \}$. The resulting weight of Pauli strings obeys a simple binomial distribution, $\text{Bin}(\ell, 3/4)$, and the mean weight $W = 3 \ell / 4$ is controlled directly by the maximum Pauli weight $\ell$.

\subsubsection{Space-time tradeoffs in time evolution circuits}
\label{sec:pauli-exp-tradeoffs}

For the following discussion, we focus on a specific, randomly chosen circuit instance, which permits comparisons with rigorous lower bounds on circuit depth for that instance, namely $m = 56$ Pauli exponentials on $n=64$ qubits with maximum weight $\ell= n/4 = 16$.
As in Sec.~\ref{sec:batching}, we compare the compiled QUACs with varying ancilla capacity $a$ against optimized unitary implementations of the same Pauli exponentials obtained via pytket. We use both the graph decimation method from Sec.~\ref{sec:graph_decimation_main} and the direct reordering method described in Sec.~\ref{sec:pauli_exp} to compile the QUACs. The resulting depth and gate-count comparisons are shown in Fig.~\ref{fig:random-pauli-exponentials:metrics}.

With direct reordering, the two-qubit gate count is independent of $a$ and is equal to the total Pauli weight, $W=\sum_j w(P_j)=657$. This is roughly half the 1186 gates in the optimized unitary circuit. For comparison, implementing each exponential unitarily with its own forward and backward parity ladders would require $2W-2m=1202$ gates, only 16 more than the pytket implementation.
Thus, the approximately halved gate count per-exponential resulting from measurement-based uncomputation carries over to an optimized circuit of many exponentials.
This is likely due to the random nature of the list of Paulis. Since each sampled Pauli is uncorrelated with the last, there is little opportunity to make use of parities already computed, so the parity computation and uncomputation steps of each exponential largely survive global unitary optimization. Compared to the direct reordering, the graph decimation method results in larger gate counts that grow mildly with $a$, although they are still always less than the unitary circuit.

It is worth comparing this behavior to that of Sec.~\ref{sec:algos} where all QUACs had a larger gate count than the optimized unitary circuits. Those structured algorithms can carry a parity forward and reuse it across several operations, so they already avoid much of the uncomputation required when implementing each rotation separately. With less uncomputation to eliminate, the extra gate per rotation needed to write the parity onto an ancilla plays a larger role. This is consistent with the observed gate-count overhead of roughly $\gamma_i$.

Turning to depth, we see a similar space-time tradeoff curve as in the benchmarks in Sec.~\ref{sec:algos}, with both compilation methods giving nearly identical results. In particular, the depth of the QUAC is lower than the depth of the optimized unitary circuit even with only $a=2$ ancilla. Interestingly, up until $a\approx 8$, the depth falls off almost exactly as $1/a$. According to Eq.~\eqref{eq:batch_depth}, this means that the depth required to implement $a$ Pauli rotations is constant up until this point. This is expected when there is little overlap between the Pauli strings in a batch, since their gates can be carried out in parallel and the batch depth is set mainly by the weight of the longest string. As the number of rotations per batch increases, more gates act on the same data qubits and depth is set mainly by the busiest qubit. The depth per batch therefore grows, and the total depth decreases more slowly than $1/a$.

Interestingly, in the range $a<16$, the graph decimator achieves lower depth than the direct reordering. In fact, it is easy to show that no reordering can achieve all depths achieved by the graph decimator. This is because each gate in the reordered circuit acts on one data and one ancilla qubit, so there can be at most $a$ gates per layer. Thus, the number of layers in a reordered circuit must be at least $\lceil W/a\rceil $ where $W = 657$ is the total number of gates. The graph decimator can apply gates between data qubits so is not bound in this way. For example, at $a=8$, it reaches 78 layers, compared with the reordering lower bound of $\lceil 657/8\rceil = 83$ and the depth of 87 actually achieved by reordering. It continues to beat the lower bound up to $a=8$ ancilla, but for $a\geq 16$ the direct reordering achieves lower depth than the decimator. By using more advanced search techniques in the graph decimation \cite{doherty2026faststabilizerstatepreparation}, it is likely that this crossover point could be pushed to larger values of $a$.

Overall, direct reordering gives a simple way to retain the gate-count savings of measurement-based uncomputation across all ancilla capacities, while graph decimation can buy additional depth reduction at the cost of extra gates. In both cases, the QUACs significantly outperform the optimized unitary circuits even with a small handful of ancilla. Therefore, circuits of independent high-weight Pauli exponentials, arising in randomized Hamiltonian simulation for example, provide a well-motivated class of examples where QUAC compilation can reduce gate count alongside depth.

\subsubsection{Benchmarking time evolution circuits on hardware}

To quantify the performance of the QUAC implementation of Eq.~\eqref{eqn:random-pauli-exps} on hardware, we adapt mirror-circuit fidelity estimation (MCFE)~\cite{ProctorScalableRB,mcfe} techniques and compare the process fidelity of the QUAC implementation with an ancilla-free reference compilation obtained using pytket.

We extract the process fidelity of both the QUAC and reference pytket compilations by running two families of mirror circuits:
\begin{subequations}
\begin{align}
    M_1 &= \mathcal{T}[U_{\bm{\theta}}^\dagger] \, \mathcal{Q}[U_{\bm{\theta}}] \label{eqn:mixed-mirrored} \\
    M_2 &= \mathcal{Q}[U_{\bm{\theta}}^\dagger] \, \mathcal{Q}[U_{\bm{\theta}}] \label{eqn:QUAC-mirrored}
\end{align}
\end{subequations}
where $\mathcal{Q}[U_{\bm{\theta}}]$ and $\mathcal{T}[U_{\bm{\theta}}]$ are the QUAC and pytket implementations of the circuit $U_{\bm{\theta}}$, respectively.
The $M_2$ ensemble involves an independently compiled QUAC for the forward and backward halves, whereas $M_1$ combines both the QUAC and ancilla-free reference circuits. 
While the ensemble $\mathcal{T}[U_{\bm{\theta}}^\dagger] \, \mathcal{T}[U_{\bm{\theta}}]$ may seem more natural, choosing $M_1$ as in Eq.~\eqref{eqn:mixed-mirrored} has favorable properties.
First, note that the QUACs $\mathcal{Q}[U_{\bm{\theta}}]$ and $\mathcal{Q}[U_{\bm{\theta}}^\dagger]$ do not necessarily share any structural similarities. Consequently, choosing $M_2$ as in~\eqref{eqn:QUAC-mirrored} vs mirroring $\mathcal{T}[U_{\bm{\theta}}]$ strengthens the assumptions underlying the fidelity procedure by preventing the systematic cancellation of coherent errors. Second, the mixed ensemble $M_1$ benefits from lower gate count and higher fidelity of the QUAC implementation (to be demonstrated below), which reduces the cost of the experiments.

We evaluate the \emph{process polarizations} of $M_i$, which we call $\gamma(M_i)$, by combining randomized product input states and measurement bases with classical post-processing to effectively average over all $n$-qubit stabilizer states (see Appendix~\ref{app:MCFE} for details)~\cite{mcfe}. We can then extract the polarizations $\gamma_\mathcal{Q}$ and $\gamma_{\mathcal{T}}$ of the individual constituent circuits up to state-preparation and measurement errors by solving $\gamma_\mathcal{Q}^2 = \gamma(M_2)$ and $\gamma_{\mathcal{T}} \gamma_\mathcal{Q} = \gamma(M_1)$.
Finally, we perform an average over angles $\bm{\theta}$ and randomly sampled Pauli exponentials to obtain estimates of the ensemble-averaged polarizations, which we then convert to fidelities using the relationship $\gamma = (F - 4^{-n})/(1 - 4^{-n})$.

The parameters we consider involve Pauli exponentials on $n=64$ qubits with maximum support $\ell = n / 4 = 16$ (average weight $12$) and a variable number of rotations $m$, as depicted in the inset of Fig.~\ref{fig:random-pauli-exponentials:fidelity}.
For the QUAC compilation we make use of the batching scheme described in Sec.~\ref{sec:batching} with $8$ ancillae, i.e., the circuit $U$ is split into $m/8$ subcircuits, each of which is compiled independently using the graph decimation technique. 
As discussed in Sec.~\ref{sec:pauli-exp-tradeoffs},
$a=8$ achieves most of the achievable depth savings, and furthermore using graph decimation to optimize the encoder is able to obtain provably lower depths than direct reordering at this ancilla capacity.
We also expect the choice $a=8$ to be particularly well-suited to the trapped-ion quantum computer used: Having eight gate zones, it can apply eight two-qubit gates in parallel without requiring transport of ions to/from the gate zones, such that $a=8$ already achieves most of the feasible circuit runtime savings. We depict how the gates and measurements of the $M_1$ mirror circuit with $m=56$ are scheduled on the trapped ion hardware in Fig.~\ref{fig:shotplot}. This figure clearly illustrates the space-time tradeoffs of QUACs borne out on hardware.

The ensemble-averaged fidelity measured on the quantum computer, as well as the corresponding averaged runtime, are shown in Figs.~\ref{fig:random-pauli-exponentials:fidelity} and \ref{fig:random-pauli-exponentials:time}, respectively. The circuit runtime is obtained using the quantum computer's software stack to evaluate the routing, gate scheduling, and ion transport that would be required, without needing to execute the circuit on hardware. Observe that, over all $m$ considered, the runtime of the QUAC is less than the corresponding ancilla-free circuit, equal to {${\sim}0.5\times$} of the ancilla-free circuit at the largest depths tested. Additionally, the estimated fidelity of the QUAC implementation exceeds that of the ancilla-free circuit for all tested $m$. Indeed, fitting to a simple exponential model $\bar{F} = A (1-\epsilon)^m$, we find that the per-exponential infidelity is $\epsilon = 0.0332(14)$ vs $\epsilon = 0.070(5)$. This means that a circuit with approximately double the number of Pauli exponentials can be run with the same fidelity when compared to the corresponding ancilla-free compilation. 
Although QUAC compilation requires additional qubits and measurements, these results demonstrate that the compilation flexibility and gate-count reductions that adaptivity affords lead to substantial performance gains on hardware.

\subsection{Compression of end-to-end circuits} \label{sec:endtoend}

\begin{figure}
    \centering
    \includegraphics[width=\linewidth]{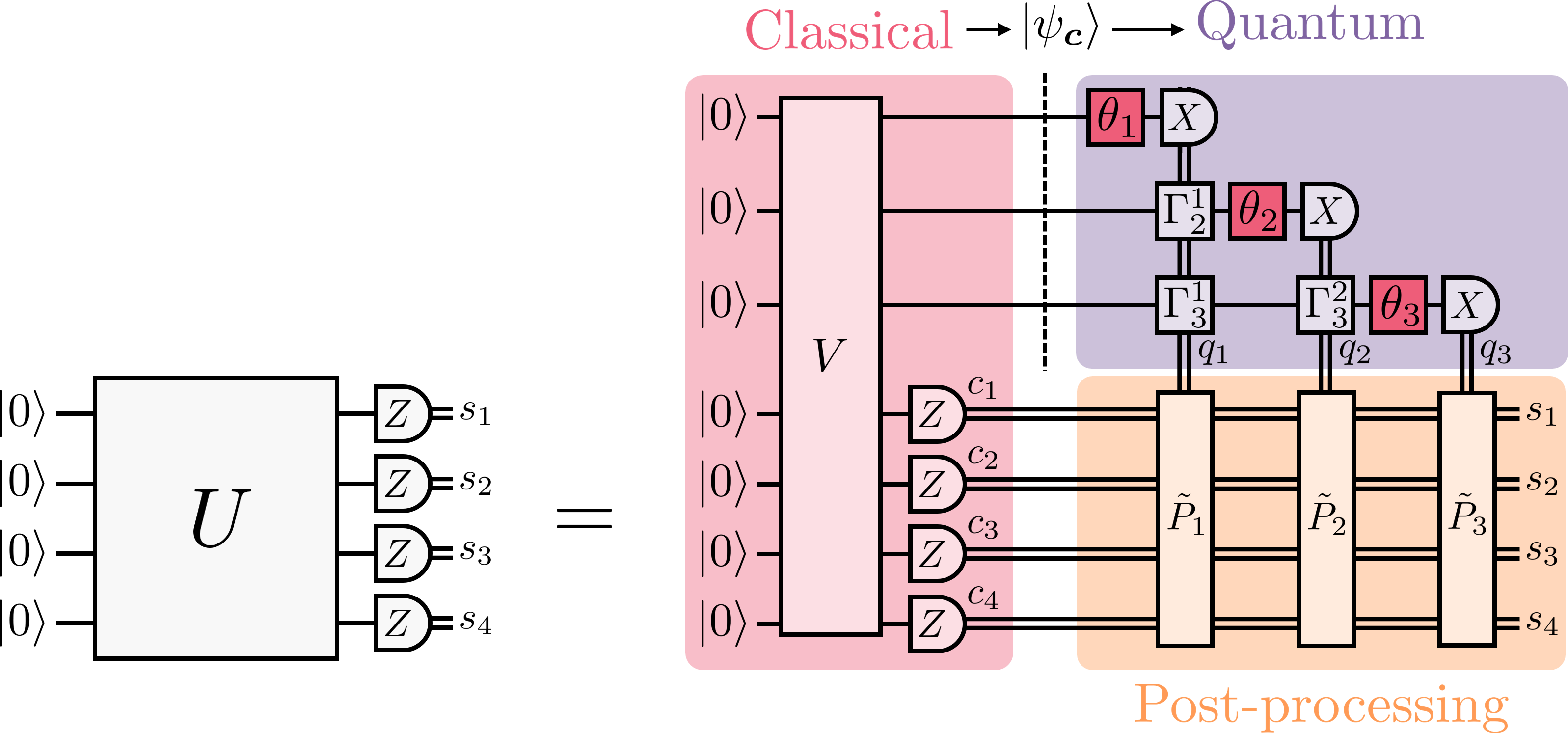}
    \caption{\textbf{Hybrid quantum-classical simulation of end-to-end circuits}. When an initial state and final measurement basis of the original circuit are specified, we can sample from a QUAC using a compressed quantum-classical workflow, as described in the main text.
    }
    \label{fig:endtoend}
\end{figure}

QUACs are designed to be fully modular: They implement a unitary $U$ exactly and accept arbitrary input states, allowing them to be flexibly inserted into the middle of any quantum circuit. However, if we specify a stabilizer input state and final stabilizer measurement basis, then we can significantly simplify a QUAC. Without loss of generality, assume the all-$\ket{0}$ input state and final $Z$-basis measurements of the data qubits. The simplification of the QUAC is based on two observations. First, the final measurement of the data qubits can be performed before the measurement ($\mathcal{M}_{\bm{\theta}}$) and correction ($\mathcal{C}$) steps. This is because the Pauli corrections $P_i$ in $\mathcal{C}$ can equivalently be implemented in a classical post-processing step as a map $\tilde{P}_i$ that acts on measurement outcome bits by flipping the $j$-th bit if $P_i$ acts as $X$ or $Y$ on qubit $j$, as shown in Fig.~\ref{fig:endtoend}. Second, the $Z$-basis measurements of the data qubits can then be efficiently classically simulated using stabilizer quantum mechanics, since the measured state $\mathcal{V}\ket{0}$ is a stabilizer state. After this measurement, the ancilla qubits are in the state $\ket{\psi_{\bm{c}}}$, which depends on the classically sampled measurement outcomes $\bm{c} = (c_1, \dots, c_n)$.

This suggests the following quantum-classical workflow steps:
\begin{enumerate}
    \item Classically simulate $Z$-basis measurements of the data qubits on the state $\mathcal{V}\ket{0}$, yielding a sample $\bm{c}$. 
    
    \item On the quantum computer, prepare the state $\ket{\psi_{\bm{c}}}$ and measure according to the adaptive measurement scheme $\mathcal{M}_{\bm{\theta}}$, yielding a sample $\bm{q} = (q_1,\dots,q_m)$. 
    
    \item Apply the map $\prod_i \tilde{P}_i^{q_i}$ to the bits $\bm{c}$ to obtain a final bitstring $\bm{s}=(s_1,\dots,s_n)$. 
\end{enumerate}
This final outcome $\bm{s}$ will be drawn from the same probability distribution as if 
we implemented the original circuit $U_{\bm{\theta}}$ on the quantum computer (in the absence of noise), i.e., $\Pr(\vec{s}) = \Abs{\braket{\bm{s} |U_{\bm{\theta}}|0}}^2$.
We can find an optimized preparation circuit for $\ket{\psi_{\bm{c}}}$, which is a stabilizer state, using the same graph decimation approach. Importantly, the states $\ket{\psi_{\bm{c}}}$ for different $\bm{c}$ only differ by the application of Paulis, so it is not necessary to rerun graph decimation for each $\bm{c}$. Furthermore, since these Paulis can be absorbed into the adaptive measurement bases, we can prepare the same state on the quantum computer each time we want to generate a new sample. Therefore, it is convenient to fix an arbitrary reference outcome $\bm{c}_0$, such that $\ket{\psi_{\bm{c}_0}}$ is the only state we need to prepare.

This hybrid quantum-classical workflow, shown in Fig.~\ref{fig:endtoend}, has previously been adopted in the MBQC literature, where it is known that Pauli measurements can be classically simulated before performing non-Pauli measurements \cite{Raussendorf2003measurementbased,Kaldenbach2025mapping,Vijayan2024,BravyiSmithSmolin2016}.
In QUACs, the only Pauli measurements are the final measurements of the data qubits, making the quantum-classical division particularly clear. 

\begin{figure*}[t]
    \centering
    \includegraphics[width=1.0\textwidth]{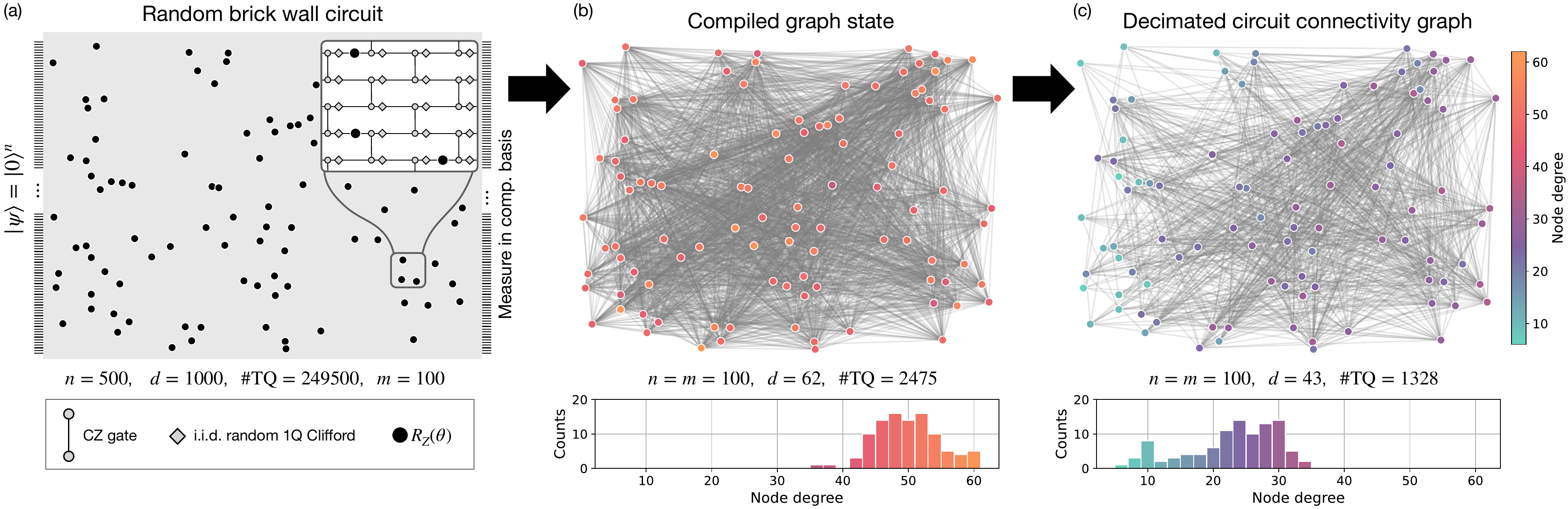}
    \caption{{\bf End-to-end compilation of random circuits.} Sampling from arbitrarily large circuits can be achieved using a number of qubits no larger than the number of non-Clifford gates. Here we start with a random brickwall circuit comprised of alternating layers of $\CZ$ gates interleaved with layers of random single-qubit Clifford gates [see inset of (a)]. Magic is introduced by choosing $m$ random locations to insert
    $R(\theta)$ gates into the circuit. Compiling to a QUAC and then following the hybrid approach described in Fig.~\ref{fig:endtoend} allows samples of the original circuit to be derived from samples obtained from the graph state shown in (b) (taken in adaptive, non-Clifford bases). Preparation of the graph state in (b) is considerably simplified using the graph-state decimation technique described in Appendix~\ref{app:decimation}, resulting in the circuit whose reduced connectivity is shown in (c).}
    \label{fig:random_brickwall_comp}
    \makeatletter      
    \def\@currentlabel{\thefigure{(a)}}\label{fig:random_brickwall_comp:def}  \def\@currentlabel{\thefigure{(b)}}\label{fig:random_brickwall_comp:graph}
    \def\@currentlabel{\thefigure{(c)}}\label{fig:random_brickwall_comp:decimated}
    \makeatother
\end{figure*}

By using the above workflow, an $n$-qubit Clifford~$+$~$R(\theta)$ circuit $U_{\bm{\theta}}$ can be sampled from by preparing and measuring an $m$-qubit stabilizer state, where $m$ is the number of $R(\theta)$ gates in $U_{\bm{\theta}}$. When $n \gg m$, which will be the case below, this can be a significant compression.
Conversely, when $n \ll m$, one may worry that we need to prepare all $m$ ancilla qubits at once, limiting opportunities for qubit re-use and space-time tradeoffs.
However, projecting the data qubits onto $\ket{\bm{c}}$ in Eq.~\eqref{eq:mps} leaves $\ket{\psi_{\bm{c}}}$ in the form of an MPS with bond dimension at most $2^n$. Thus, using standard techniques for the sequential generation and measurement of MPS~\cite{Schon2005sequential,Fossfeig2021}, we can prepare and adaptively measure $\ket{\psi_{\bm{c}_0}}$ using as few as $n+1$ qubits. 

\subsubsection{Random circuits with tunable magic}

We demonstrate the compression of end-to-end circuits by performing random circuit sampling (RCS) on a class of random circuits with a 1D brickwork architecture. 
The circuits are defined by applying a layer of Hadamard gates, and then alternating layers of $\CZ$ gates on even or odd pairs of qubits followed by iid, uniformly random single-qubit Clifford gates on each qubit. We then insert $R(\theta)$ gates
at $m$ random positions in this brickwork Clifford skeleton, giving a family of random circuits with a tunable amount of non-Cliffordness, or ``magic'', set by the number of $R(\theta)$ gates.  This setting can be viewed as an alternative strategy for scaling up the difficulty of RCS.  Previous demonstrations have progressed in difficulty by increasing accessible circuit volumes (and therefore entanglement) in circuits that are saturated with magic (see for example Refs.~\cite{arute2019quantum,PhysRevLett.127.180501,PhysRevX.15.021052} and related work). Here, we instead add progressively larger amounts of magic to a nominal large-volume (and highly entangling) circuit template.

We take $n = 500$, depth $d = 1000$, and consider a particular choice of random single-qubit Clifford gates, fixing the Clifford skeleton. We consider circuits with variable numbers of non-Clifford gates $m\in\{20,30,40,50,60,70,100\}$. For each run of the circuit at a given $m$, we use the same locations for non-Clifford gates but randomly choose the angles of the $R(\theta)$ gates such that they are replaced by either $T \equiv R(\pi/8)$ or $T^\dagger$ with equal probability; this randomization will improve the verifiability of the sampling task. Each circuit has a total of $\num{249500}$ $\CZ$ gates, as shown in Fig.~\ref{fig:random_brickwall_comp:def}. We initialize all qubits in the $\ket{0}$ state and sample the final output in the $Z$ basis.

To the best of our knowledge, these circuits cannot run directly on any currently available quantum processor with reasonable fidelity, either due to the large qubit number or massive gate count. Nevertheless, by turning each circuit into a QUAC and applying the hybrid quantum-classical workflow, we can sample from it by preparing an $m$-qubit stabilizer state and then measuring it adaptively in non-Clifford bases. For the particular circuit template that we chose at the largest number ($m=100$) of $T/T^{\dagger}$ gates, the reference stabilizer state $\ket{\psi_{\bm{c}_0}}$ can be written as a graph state with $\num{2475}$ edges and degree 62, meaning it can be naively prepared using $\num{2475}$ $\CZ$ gates in circuit depth at most 63, see Fig.~\ref{fig:random_brickwall_comp:graph}. By using graph decimation \cite{doherty2026faststabilizerstatepreparation}, we were able to produce an optimized circuit that prepares the same state using $\num{1328}$ two-qubit gates in depth 43, reducing the gate count by nearly one half, see Fig.~\ref{fig:random_brickwall_comp:decimated}. Augmenting the graph decimation approach with qubit-reuse techniques (see Appendix~\ref{app:space_aware_decimation}) produced circuits to prepare and measure the 100-qubit state $\ket{\psi_{\bm{c}_0}}$ using at most 98 qubits at any given time. It is interesting to note that, while the original circuit was defined using 1D nearest-neighbor gates, the compressed and optimized circuit has unstructured all-to-all connectivity, as is evident from Fig.~\ref{fig:random_brickwall_comp:decimated}. Therefore, the optimized circuit is also likely out of reach for current architectures with restricted-connectivity. 
On the other hand, trapped-ion devices with native all-to-all connectivity and sufficiently small gate error rates are well-suited to run this circuit with reasonably high fidelity.

\subsubsection{Fidelity estimation}

To benchmark our ability to sample from these compressed circuits, we build on the results of Ref.~\cite{stephen2026}, which shows that the average fidelity of MBQC using a noisy resource state $\rho$ can be captured by a correlation function $\Omega$ evaluated on $\rho$. Applying direct fidelity estimation~\cite{FlammiaDFE} to extract the fidelity of the state $\rho$ is a standard way to quantify the performance of MBQC. However, this approach is suboptimal in the sense that it can produce loose bounds on the specific quantity of interest, as shown in Ref.~\cite{stephen2026} when applied to bounding the fidelity of the computation. Here, our goal is to quantify the linear-XEB for circuits where exact evaluation of the output probabilities is classically intractable. In the spirit of Ref.~\cite{stephen2026}, rather than constructing a proxy for the XEB, we build a correlation function $\Omega$ whose expectation value (minus one) estimates the ensemble-averaged linear XEB \emph{directly}. Namely, we find $\Omega$ such that $\Omega$ evaluated on $\rho$ gives exactly the ensemble average of the linear-XEB over the family of random circuits described in the previous section.

Denote the state of the ancilla qubits for the reference outcomes $\vec{c}_0$ by $\rho_{\text{noisy}}(\vec{c}_0)$. This is the noisy state that is actually prepared on the quantum computer.
The expression for the averaged XEB derived in Appendix~\ref{app:xeb-estimation} is
\begin{equation} \label{eqn:xeb-average-main}
    \overline{\mathrm{XEB}} = 
    \Tr[ \Omega \rho_{\text{noisy}}(\vec{c}_0)] - 1, \quad
    \Omega = \sum_{ g \in G_0^{XY} }
    \frac{\alpha}{ 2^{\weight(g)}} \, g.
\end{equation}Therein, $G_{0}^{\textit{XY}}$ is the subset of stabilizers of the reference state $\rho_{\text{ideal}}(\vec{c}_0) = \ket{\psi_{\vec{c}_0}}\!\bra{\psi_{\vec{c}_0}}$
consisting only of $X$, $Y$ non-identity Pauli operators. 
{Note that changing to a different reference outcome $\vec{c}_1$ conjugates $\Omega$ by the Pauli operator that relates $\ket{\psi_{\vec{c}_0}}$ to $\ket{\psi_{\vec{c}_1}}$, which only changes the signs of the stabilizers $g$.}
Since the classical outcomes $\vec{c}$ are obtained by measuring a stabilizer state, they lie in an affine subspace $\mathcal{C} \subseteq \mathbb{F}_2^n$ with some dimension $k$. The quantity $\alpha$ in Eq.~\eqref{eqn:xeb-average-main} is then $\alpha = 2^{n-k}$.
{Typical random $(m+n)$-qubit stabilizer states obey $k=n$ for large $m$, since the probability of obtaining $k < n$ is suppressed exponentially in $m$. Consequently, all circuits that were executed on hardware obey $\alpha = 1$, implying that all of the $2^n$ possible classical outcomes occur with equal probability.}
To estimate~\eqref{eqn:xeb-average-main}, we employ the following algorithm:
\begin{enumerate}[label=(\arabic*)]
    \item sample a Pauli string $Q = \prod_{i=1}^m Q_i$ with each factor drawn from $Q_i \in \{ X_i, Y_i \}$ on each site with equal probability,
    \item measure each $Q_i$ in the state $\rho_{\text{noisy}}(\vec{c}_0)$ prepared on the quantum computer,
    \item identify the subgroup $H_Q \leq G_0$ of the stabilizer group $G_0$ of $\rho_{\text{ideal}}(\vec{c}_0)$
    that can be obtained (up to a sign) by replacing factors $Q_i \to I$ in $Q$ and return the quantity $\alpha \sum_{h \in H_Q} \sigma_h - 1$, where $\sigma_h$ is the sign of $h \in H_Q$ deduced from the measurement outcomes of $\{ Q_i \}$.
\end{enumerate}
Elements of $H_Q$ are equivalently the Pauli ``substrings'' of $Q$ that assume deterministic values $\in \{ \pm 1 \}$ in the state $\rho_{\text{ideal}}(\vec{c}_0)$. {In other words, the algorithm picks a random Pauli ``mask'' $Q$ and measures all stabilizers of $\rho_{\text{ideal}}(\vec{c}_0)$ that are compatible with this mask.} This procedure can be seen to reproduce Eq.~\eqref{eqn:xeb-average-main} in expectation since the probability of the substring $h$ being drawn is equal to $2^{-w(h)}$ because $h$ needs to agree with $Q$ in $w(h)$ distinct locations. Note that not all samples need to be executed on the quantum computer: if a string $Q$ is drawn that does not contain \emph{any} non-identity stabilizer substrings, we would simply return $\alpha - 1$ irrespective of the measurement outcomes.
{This procedure permits efficient estimation of the quantity $\overline{\XEB}$, with $O(\epsilon^{-2} \delta^{-1} \eta^{-1})$ samples being sufficient to achieve additive error $\epsilon$ and confidence $1-\delta$ for a fraction $1-\eta$ of sufficiently random Clifford templates (see Appendix~\ref{app:xeb-estimation}).}

The expectation value $\mathrm{tr}(\Omega \rho)$ captures the performance of a noisy state $\rho$ for the sampling task. It turns out that the estimation procedure we use to determine this value is equivalent to calculating the XEB of the ``Cliffordized'' circuit, where we replace all non-Clifford angles in the original circuit with random Clifford angles. Since a Clifford circuit can be efficiently classically simulated, the XEB can be directly measured, and this gives an equivalent perspective on our efficient estimation method.

\begin{figure}
    \centering
    \includegraphics[width=0.9\columnwidth]{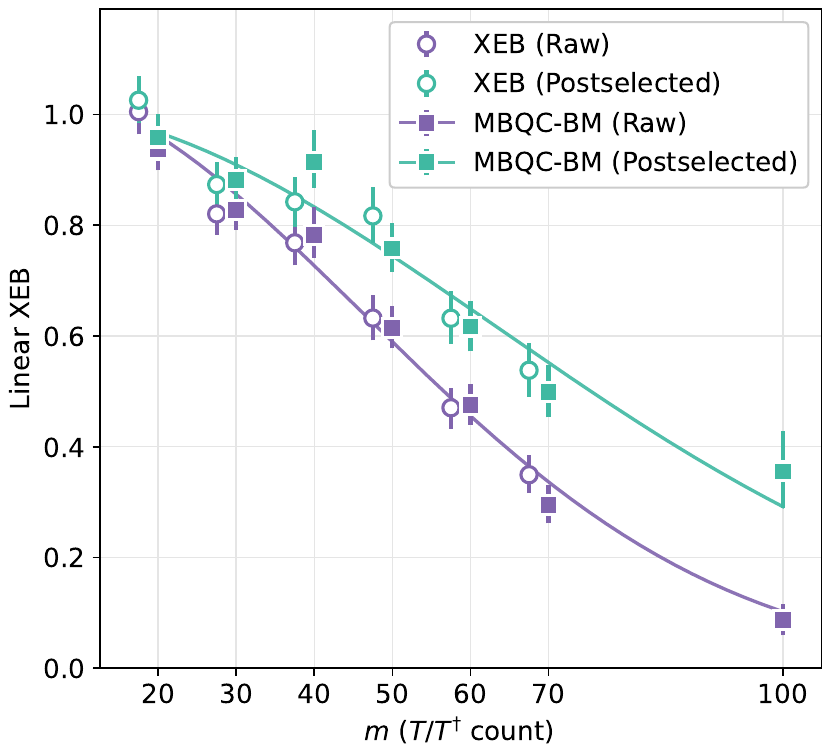}
    \caption{Comparison of XEB computed from samples (``XEB'', circles) with XEB estimates from MBQC-benchmarking (``MBQC-BM'', squares). XEB is only directly computed for $m\leq70$ due to computational limitations. All purple markers are from raw data, while green markers are obtained using the same data post-selected on no leakage detected in the final measurements. The solid lines are Gaussian fits to the MBQC-BM data, which is motivated by the observed roughly quadratic dependence of two-qubit gate count (in the decimated circuits) on $m$. All samples were obtained using the hybrid quantum classical workflow described in Fig.~\ref{fig:endtoend}, with the quantum subroutine run on a 98-qubit quantum computer. Error bars are asymmetric $68\%$ confidence intervals obtained by bootstrapping.
    }
    \label{fig:xeb_data}
\end{figure}

\subsubsection{Experimental results}

{We execute two families of circuits on hardware: sampling circuits, in which $R(\theta)$ gates are replaced by either $T$ or $T^\dagger$ with equal probability, and benchmarking circuits, which implement the linear-XEB estimation procedure described above. These two circuit families differ only in the single-qubit gates that are applied prior to measurement. To additionally ensure nearly identical ion transport in the two families, we enforce that the benchmarking circuits inherit the adaptive measurement schedule of the sampling circuits. We also randomly interleave sampling and benchmarking circuits, as well as circuits consisting of different numbers of non-Clifford gates. Finally, we employ noise tailoring by Pauli twirling two-qubit gates and measurements. Combined, these techniques ensure that benchmarking and sampling circuits experience similar noise channels in expectation, which helps to enforce that our efficient estimate of $\overline{\XEB}$ agrees closely with the value obtained by scoring genuine samples obtained from circuits with random $T$/$T^\dagger$ gates.}

Our experimental results are shown in Fig.~\ref{fig:xeb_data} for both raw samples and postselected samples, in which a sample is discarded if leakage is detected in the final measurements, enabled by performing ternary final measurements~\cite{ransford2025helios98qubittrappedionquantum}.
The average XEB inferred from the benchmarking circuits is compared with the linear-XEB computed from the sampling circuits, showing good agreement for $T$ counts up to $70$. The linear-XEB was estimated from samples using the open-source package QuiZX to compute amplitudes of each sample \cite{Kissinger_2022, quizx}. From extrapolating QuiZX runtimes, the validation of samples from $m=100$ circuits appears feasible though only with substantial effort (roughly $10^7$ seconds per sample per CPU), and we have not attempted to validate those samples. Nevertheless, the good agreement between XEB estimated from benchmarking and XEB estimated from samples suggests that the data points for $100$ T gates are reliable estimates of the true (raw and post-selected) sample-based XEB. 

 The difficulty of classically sampling from large $T$-doped Clifford circuits is less well explored than in more conventional RCS settings, but we believe the circuits run here are extremely difficult to sample from classically for the largest number of $T/T^{\dagger}$ gates used ($m=100$).  The most likely path to simulation is to attack the compiled circuits themselves, as represented in Fig.\ \ref{fig:random_brickwall_comp:decimated}. These circuits, in turn, could be simulated by exact or approximate tensor network contraction, or by Clifford+T methods \cite{Kissinger_2022}. Exact tensor network contraction was attempted on both the compiled graph states (which are IQP in structure and admit significant hyperindex-based simplifications) and on the decimated circuits, without finding any substantial savings over the worst-case memory-unconstrained cost of contracting a 98-qubit circuit. The circuits also appear to generate near-maximal bipartite entanglement entropy even when attempting heuristic partitioning based on the nominal or decimated graph-state circuit geometries, likely ruling out approximate/compressed TN methods. Extended stabilizer methods (i.e., augmenting Clifford simulations with stabilizer decompositions of injected T gates) are in our view the most likely to succeed. That said, sampling from circuits with 100 T gates at the XEB scores achieved here [$\overline{\rm XEB}= 0.36(7)$ for data postselected on no leakage] appears to be substantially beyond the largest-scale Clifford+T simulations we are aware of.

\section{Discussion} \label{sec:discussion}

In this paper, we introduced QUACs as a unifying framework for the compilation of adaptive quantum circuits and investigated their performance through a combination of analytical and numerical studies. We then demonstrated the advantages of QUACs on a 98-qubit trapped-ion quantum processor by simultaneously reducing runtime and increasing fidelity in time evolution circuits, and by enabling sampling from 500-qubit circuits with limited magic. We conclude by discussing some of the more conceptual aspects of QUACs. In particular, we show how known low-depth constructions for Clifford circuits and topological state preparation emerge naturally from our framework, we explore the relationship between QUACs and MBQC, and we discuss potential applications of QUACs to fault-tolerant quantum computation.

\subsection{Low-depth Clifford circuits and topological order with QUACs} \label{sec:clifford}

\begin{figure*}
    \centering
    \includegraphics[width=0.9\linewidth]{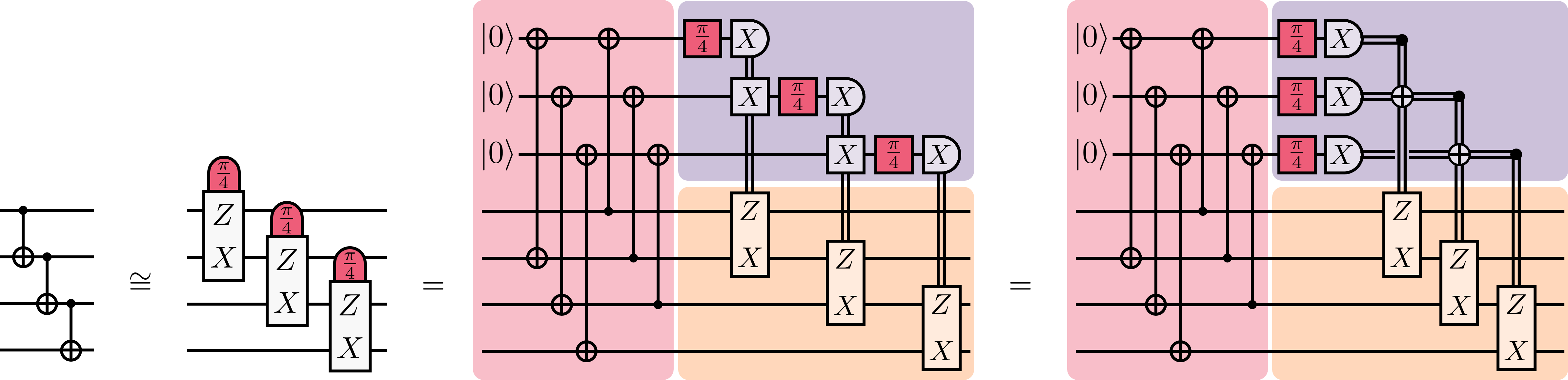}
    \caption{\textbf{Low-depth adaptive circuit for the \CNOT ladder}. By expressing the \CNOT ladder as a product of Pauli exponentials (up to local Cliffords), we can directly apply the method described in Sec.~\ref{sec:pauli_exp} to obtain a depth-2 QUAC encoder. Since the measurement angles are all $\pi/4$, the measurements can all be done in parallel if we modify the classical processing of outcomes. Each $\oplus$ symbol on a classical wire denotes an XOR operation, where the bits entering from above and from the left are added modulo two and transmitted to the right, while the bit entering from above is transmitted unchanged downwards.}
    \label{fig:cnot_ladder}
\end{figure*}

The most famous applications of low-depth adaptive circuit constructions typically apply to Clifford circuits. For example, the linear-depth \CNOT ladder can be implemented in constant depth as an adaptive circuit \cite{Baumer2024Dynamic}, as can general Clifford circuits with sufficiently many ancilla \cite{Raussendorf2002computationalmodel,Buhrman2024statepreparation}. A similar program of research aims to prepare certain long-range entangled states such as topologically ordered ground states as constant-depth adaptive circuits  \cite{Raussendorf2005,verresen2022efficiently,Tantivasadakarn2024,Bravyi2022Anyons,Tantivasadakarn2023shortest}, and several of these protocols have been demonstrated on hardware \cite{fossfeig2023experimental,Baumer2024Dynamic,Iqbal2024Toric,Iqbal2024nonabelian}. 

Here, we show how these low-depth Clifford circuits and state preparation circuits emerge immediately from the QUACs framework. By default, QUACs introduce one ancilla per non-Clifford rotation in the circuit, so the procedure has no effect on pure Clifford circuits. However, we can easily extend QUACs to Clifford circuits by expressing them in terms of a product of Clifford Pauli exponentials $R_P(\pi/4) = e^{i\frac{\pi}{4} P}$. For example, using the fact that $\CNOT_{i,j} = R_{Z_i}(-\pi/4)R_{X_j}(-\pi/4)R_{Z_iX_j}(\pi/4)$ (up to a global phase), the $\CNOT$ ladder can be rewritten as
\begin{equation}
    \prod_{i=1} \CNOT_{i,i+1} \cong \prod_i R_{Z_iX_{i+1}}(\pi/4),
\end{equation}
where `$\cong$' denotes equivalence up to local Cliffords. We can then compile a QUAC for this sequence of Pauli exponentials using the direct reordering method from Sec.~\ref{sec:pauli_exp}, see Fig.~\ref{fig:cnot_ladder}. Similar to the example in Fig.~\ref{fig:gadget_reordering:reorder}, the two-qubit gates can be reordered into two circuit layers. 

So far, these observations hold for arbitrary angles $\theta_i$ of the Pauli exponentials. 
Setting all $\theta_i=\pi/4$ also allows us to perform all measurements in a single layer~\cite{Raussendorf2002computationalmodel}. Indeed, each $R(\pi/4)$ rotation followed by an $X$ measurement is equivalent to a $Y$ measurement. Since $XYX=-Y$, each conditional $X$ gate in Fig.~\ref{fig:cnot_ladder} simply exchanges the two measurement outcomes.
Therefore, we recover a constant depth adaptive circuit implementation of the \CNOT ladder.
For the input $\ket{+}\ket{0}^{\otimes(n-1)}$, this also recovers the preparation of a GHZ state by measuring a 1D cluster state, up to local Cliffords \cite{Raussendorf2001,Tantivasadakarn2024}. 

As a second example, we can adapt the linear-depth circuits of Refs.~\cite{Chen2024,Tantivasadakarn2024string} to prepare a toric code ground state on a square patch with open boundaries. The unitary circuit is defined by initializing all edge qubits in $\ket{0}$ and sweeping through the plaquettes from bottom to top, one row at a time, applying $R_{P_p}(-\pi/4)$ to each plaquette, where
\begin{equation}
    P_p=Y_{p,N}X_{p,E}X_{p,S}X_{p,W},
\end{equation}
and $N,E,S,W$ denote the four edges of $p$. The corresponding QUAC encoder uses one ancilla per plaquette and has depth four. Indeed, we can couple every ancilla to the north edge of its plaquette in parallel, followed by the east, south, and west edges in turn. This preserves the order of the two couplings on every shared edge. All ancilla can then be measured in a single layer. As in the GHZ example, up to single-qubit Clifford gates, the encoder prepares a cluster state and the measurements are performed in the $X$ basis, recovering the construction of Refs.~\cite{Raussendorf2005,Tantivasadakarn2024}.

These constructions can be generalized to any sequential Clifford circuit $U=\prod_j u_j$. Here, we use  sequential in the sense of Ref.~\cite{Chen2024}, where each gate acts on at most $w$ qubits and each qubit is acted on by at most $k$ gates, with $w$ and $k$ independent of system size. Up to a Pauli correction, any $w$-qubit Clifford can be decomposed into at most $2w+1$ Pauli exponentials with angle $\pi/4$, each supported within the original gate \cite{Callan1976Transvections,pllaha2021decomposition}. After expanding each gate in this way and propagating all Pauli corrections to the end of the circuit, each qubit is acted on by at most $k(2w+1)$ Pauli exponentials of weight at most $w$. Thus, the direct reordering method of Sec.~\ref{sec:pauli_exp} gives a QUAC encoder of depth at most $kw(2w+1)$. As above, all measurements can be performed in a single layer, giving a constant-depth adaptive implementation of $U$.

While constant-depth implementations of Clifford circuits are already known, for example using gate teleportation \cite{gottesman1999demonstrating,jozsa2006introduction,Buhrman2024statepreparation} or MBQC \cite{Raussendorf2002computationalmodel,Broadbent2009}, our construction allows us to bound the resource requirements directly in terms of the original circuit. In particular, since each of the $n$ data qubits participates in at most $k(2w+1)$ two-qubit gates in the encoder, the total two-qubit gate count is at most $nk(2w+1)$. Thus, for fixed $k$ and $w$, we obtain a constant-depth adaptive circuit with both gate count and ancilla count scaling at most linearly in $n$. This is particularly efficient when the circuit is expressed in terms of relatively few, low-weight Pauli exponentials, such as the toric code and \CNOT ladder examples.

\subsection{Relationship to MBQC} \label{sec:mbqc}

QUACs can be viewed as a particular framework for deriving and reasoning about MBQC resource states. A previous unifying framework for MBQC is that of open graph states with generalized flow (gflow)  \cite{Browne2007gflow}. This describes MBQC schemes wherein $n$ data qubits in an arbitrary input state are coupled with $m$ ancilla qubits initialized in the $\ket{+}$ state using a circuit of \CZ gates whose connectivity describes a graph. The gflow conditions are constraints on this graph, the input and output qubit sets, and the measurement bases that ensure the adaptive measurements and corrections give a deterministic output \cite{Browne2007gflow}. However, determining the precise map from input to output can be cumbersome and unintuitive \cite{Miyazaki2015analysis,Backens2021therebackagain}.
In comparison, the standard form of direct QUAC encoders, where we replace every $R(\theta)$ gate with a \CNOT targeting an ancilla qubit as in Fig.~\ref{fig:main:separated}, gives an intuitive way to turn a unitary circuit into an MBQC pattern and back. We prove in Appendix \ref{app:gflow} that all open graphs with gflow can be expressed in terms of a direct QUAC encoder, in particular the MPS form given in Eq.~\eqref{eq:mps}, up to permutations and local Cliffords. In fact, QUACs are more general than open graphs with gflow, since QUAC encoders are not necessarily equivalent to \CZ circuits, even if we allow local Cliffords before and after.
The link between MBQC and MPS is well known and has played a crucial role in many works \cite{Yoran2006,Gross2007,Miyake2008,Miller2015,Else2012,Stephen2017,Stephen2019subsystem}. This result shows that all MBQC schemes based on open graphs with gflow can be viewed in terms of MPS with bond dimension bounded by $2^n$, thereby extending the range of validity of this valuable technical tool.

This result also allows us to extend the general results we have obtained about QUACs to all MBQC schemes based on open graphs with gflow. Importantly, in the framework of QUACs, it is natural to allow arbitrary two-qubit Clifford gates when implementing the QUAC encoder. In contrast, the standard preparation of an open graph applies one \CZ per edge. This leads to a rich theory relating state preparation circuits and graph theory \cite{Vandennest2004,Hoyer2005resources,Cabello2011,Mhalla2013,Dahlberg2018,connolly2026efficientpreparationgraphstates,Elman2025,Sharma2026minimisingnumberof}. However, in the context of a universal gate-based quantum computer, it is unnecessary to restrict to \CZ gates alone. Indeed, it has recently been more deeply appreciated that allowing other two-qubit Clifford gates such as \CNOT{}s can greatly reduce both gate count and circuit depth needed to prepare graph states \cite{Gachechiladze2017,Patil2023,bataille2021reducedquantumcircuitsstabilizer,li2022photonic,kaldenbach2025efficientpreparationresourcestates,GoubaultdeBrugiere2025graphstatebased,davies2025preparinggraphstatesforbidding,kumabe2025complexitygraphstatepreparationclifford,doherty2026faststabilizerstatepreparation}.
The following results extend this line of thinking. 

For example, preparing an open graph with \CZ{}s  requires at least as many layers as the maximum vertex degree $\delta_{\mathrm{max}}$ of the graph \cite{mhalla2004complexitygraphstatepreparation}. It is possible to reduce preparation depth by using local complementation to find equivalent graphs with lower $\delta_{\mathrm{max}}$ \cite{Hoyer2005resources,Cabello2011,Adcock2020mappinggraphstate,connolly2026efficientpreparationgraphstates,Sharma2026minimisingnumberof}. This approach is limited, however, since certain graph states like star graphs (equivalent to a GHZ state) have degree proportional to the number of vertices even after local complementation. In contrast, our result shows that every graph state with gflow, including GHZ states, can be prepared in depth that scales logarithmically with the number of ancilla qubits when arbitrary two-qubit Clifford gates are allowed.

Similarly, several works have studied the minimal number of active qubits needed to prepare and measure a general graph state using \CZ gates only. In particular, Ref.~\cite{Houshmand2018} showed that this number is equal to $n+1$ for graph states satisfying the `flow' condition (a much stronger constraint than gflow \cite{Danos2006flow}), but they also showed that this number can grow linearly with the total number of vertices $n+m$ for graphs with gflow. In general, computing the minimal space needed to prepare and measure a fixed graph state when using \CZ gates alone is NP-hard \cite{Elman2025}, even without taking an adaptive measurement scheme into account. When we allow arbitrary two-qubit Clifford gates, QUACs give a straightforward solution: every MBQC resource state with gflow can be prepared and adaptively measured using $n+1$ qubits. This follows from the picture in Fig.~\ref{fig:main:insert-gadget} and also the general result for MPS \cite{Schon2005sequential}.

\subsection{Fault tolerance and QUACs} \label{sec:ft}

\begin{figure}
    \centering
    \includegraphics[width=\linewidth]{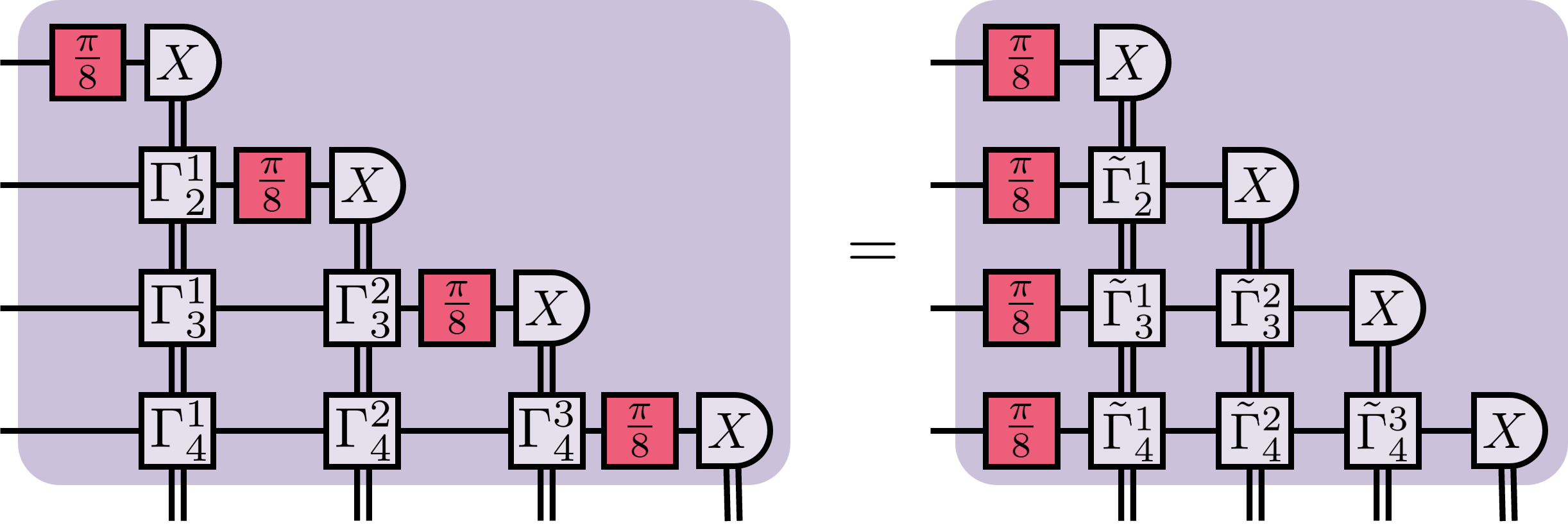}
    \caption{\textbf{Parallelizing $T$ gates in QUACs.} When all angles are $\pi/8$, the adaptive measurement scheme can be simplified to the right picture, where $\tilde{\Gamma}^i_j = (XS)^{o^i_j}$ with $o^i_j$ as in Eq.~\eqref{eq:causal_order}, in which all $T$ gates are applied in parallel and the ancilla are adaptively measured in the $X$ or $-Y$ basis.}
    \label{fig:postcorrected_t}
\end{figure}

Our discussion until now concerned circuits at the logical level, agnostic of any underlying error-correction scheme. In this way, QUACs give a second, largely independent knob to achieve space-time tradeoffs.

We envision fault-tolerant QUACs being implemented by preparing logical ancilla states, entangling them with logical data qubits using logical Clifford gates, and making logical measurements of the ancilla codes. This contrasts with the typical structure of fault-tolerant MBQC, wherein a physical resource state such as a 3D cluster state is prepared and measured at the level of single physical qubits, with fault-tolerance stemming from topological properties of that resource state. Of course, this represents one way to effectively prepare and measure entangled states of logical qubits, but QUACs can be implemented using any fault-tolerant architecture. 
From this perspective, QUACs have a few potentially advantageous properties. 

First, as discussed in Sec.~\ref{sec:construction}, QUACs automatically allow non-Clifford rotations to be performed in the minimal number of parallel layers obtainable by reordering commuting Pauli rotations. In the context of fault tolerance, the number of non-Clifford layers, often called the $T$-depth for Clifford~$+$~$T$ circuits~\cite{Amy2013meet,amy2014polynomial,selinger2013quantum}, can be the bottleneck for time-to-solution estimates~\cite{gidney2019flexiblelayoutsurfacecode,Litinski2019gameofsurfacecodes}. In this respect, QUACs are closely related to time-optimal computation~\cite{fowler2013timeoptimalquantumcomputation,gidney2019flexiblelayoutsurfacecode,Litinski2019gameofsurfacecodes}, where the commutation relations between Pauli rotations similarly determine the adaptive measurement depth.
Importantly, even mutually commuting Pauli rotations cannot always be performed in parallel in an ancilla-free circuit. For example, the Toffoli gate requires at least seven $T$ gates and hence at least three $T$ layers in an ancilla-free Clifford~$+$~$T$ circuit~\cite{Amy2013meet,gosset2013algorithmtcount}. However, the seven Pauli rotations in the standard decomposition all commute, so applying QUACs recovers the familiar $T$-depth-one construction from MBQC~\cite{browne2016one}, which can also be achieved unitarily using additional ancillae~\cite{selinger2013quantum}.

We can further reduce the non-Clifford depth in the case that all angles are $\theta_i=\pi/8$, \textit{i.e.}, all non-Clifford gates are $T$-gates. Then, since $TX^s=(XS)^sT$ for any measurement outcome $s=0,1$, where $S = R(-\pi/4)$ is the familiar Clifford $S$ gate that exchanges the $X$ and $Y$ bases, we can implement the adaptive measurements in QUACs by applying all $T$ gates at once and then adaptively measuring each qubit in either the $X$ or the $(XS)^\dagger X(XS) = -Y$ basis, similar to the post-corrected $T$-gate of \cite{Litinski2019gameofsurfacecodes}, see Fig.~\ref{fig:postcorrected_t}. 
An interesting space-time tradeoff arises depending on whether we apply QUAC compilation before or after gate synthesis, wherein arbitrary rotations $R(\theta)$ are approximated by sequences of Clifford and $T$ gates~\cite{Kitaev1997quantum,Ross2016optimal}. If we apply QUAC compilation after gate synthesis, all $T$ gates within each QUAC subcircuit can be performed in parallel as in Fig.~\ref{fig:postcorrected_t}. However, since synthesizing a single rotation to precision $\epsilon$ typically requires $O(\log(1/\epsilon))$ $T$ gates and each $T$ gate creates an ancilla in the QUAC, this can greatly increase the number of ancillae and measurements introduced by QUAC compilation. Alternatively, we can apply QUAC compilation before gate synthesis, introducing only one ancilla per original rotation, and subsequently synthesize the rotations appearing in the adaptive measurement scheme $\mathcal{M}_{\bm{\theta}}$. In this case, we retain the smaller ancilla overhead at the expense of an increased $T$-depth.

Second, all entangling gates and all Clifford gates are collected into larger monolithic layers, namely the QUAC encoders $\mathcal{V}_i$. This greatly increases the flexibility in Clifford compilation. Rather than a prescribed series of targeted Clifford gates, the compilation task is to implement a smaller number of Clifford isometries, one for each subcircuit (as in Sec.~\ref{sec:batching}). This reduces the number of independent synthesis tasks, and the stabilizers provided by the ancilla qubits in each isometry increase the space of valid synthesis targets.
For many QEC codes, especially those with higher encoding rate, targeted Clifford gates are difficult to implement, but more complex Clifford operations may be accessible using transversal or near-transversal operations. The flexibility in Clifford synthesis afforded by QUACs lessens the dependence on targeted Clifford gates and offers more opportunities to utilize unconventional transversal operations.

Finally, all non-Clifford gates occur immediately before a qubit is measured. This leads to lower-overhead methods to implement the non-Clifford gates.
For example, we can code-switch to a code that supports a transversal $T$-gate, and then immediately measure the logical qubit, thereby saving the cost of code-switching back to the starting code.  
Alternatively, in a partially fault tolerant setting, we can switch to a lower distance code (or even a bare logical qubit) before implementing the non-Clifford gate and quickly measuring, thereby minimizing the time spent at lower distance.

\section{Acknowledgments}

We acknowledge the entire Quantinuum team for their many contributions towards successful operation of the Helios quantum computer. We are grateful to Noah Berthusen and Tyler LeBlond for reviewing the manuscript, and Johnnie Gray for helpful suggestions regarding tensor network contraction of graph states. A.V.G.~was supported in part by NQVL:QSTD:Design:FTL, NSF STAQ program, NSF RQS (award No.~2553574), DoE ASCR Quantum Testbed Pathfinder program (award No.~DE-SC0024220), ONR MURI, AFOSR MURI, and  ARL (W911NF-24-2-0107). A.V.G.~also acknowledges support from the U.S.~Department of Energy, Office of Science, National Quantum Information Science Research Centers, Quantum Systems Accelerator (award No.~DE-SCL0000121) and from the U.S.~Department of Energy, Office of Science, Accelerated Research in Quantum Computing, Fundamental Algorithmic Research toward Quantum Utility (FAR-Qu).
DH acknowledges support by the Swiss National Science Foundation through Ambizione Grant No.\ 223764 and by a Simons postdoctoral fellowship through DOE QSA and NSF QLCI Grant No.\ 2016245.

\bibliography{biblio.bib}

@article{Fossfeig2021,
  title = {Holographic quantum algorithms for simulating correlated spin systems},
  author = {Foss-Feig, Michael and Hayes, David and Dreiling, Joan M. and Figgatt, Caroline and Gaebler, John P. and Moses, Steven A. and Pino, Juan M. and Potter, Andrew C.},
  journal = {Phys. Rev. Res.},
  volume = {3},
  issue = {3},
  pages = {033002},
  numpages = {12},
  year = {2021},
  month = {Jul},
  publisher = {American Physical Society},
  doi = {10.1103/PhysRevResearch.3.033002},
  url = {https://link.aps.org/doi/10.1103/PhysRevResearch.3.033002}
}

@article{browne2016one,
  title={One-Way Quantum Computation},
  author={Browne, Dan and Briegel, Hans},
  journal={Quantum information: From foundations to quantum technology applications},
  pages={449--473},
  year={2016},
  publisher={Wiley Online Library}
}

@article{Kitaev1997quantum,
  author = {Kitaev, A. Yu.},
  title = {Quantum computations: algorithms and error correction},
  journal = {Russian Mathematical Surveys},
  volume = {52},
  number = {6},
  pages = {1191--1249},
  year = {1997},
  doi = {10.1070/RM1997v052n06ABEH002155}
}

@article{Ross2016optimal,
  author = {Ross, Neil J. and Selinger, Peter},
  title = {Optimal ancilla-free {Clifford+T} approximation
           of {$z$}-rotations},
  journal = {Quantum Information and Computation},
  volume = {16},
  number = {11--12},
  pages = {901--953},
  year = {2016},
  doi = {10.26421/QIC16.11-12-1},
  eprint = {1403.2975},
  archivePrefix = {arXiv}
}

@misc{zhang2019optimizingtgatescliffordt,
      title={Optimizing T gates in Clifford+T circuit as $\pi/4$ rotations around Paulis}, 
      author={Fang Zhang and Jianxin Chen},
      year={2019},
      eprint={1903.12456},
      archivePrefix={arXiv},
      primaryClass={quant-ph},
      url={https://arxiv.org/abs/1903.12456}, 
}

@article{Callan1976Transvections,
    author  = {Callan, David},
    title   = {The Generation of {$\mathrm{Sp}(\mathbb{F}_2)$} by Transvections},
    journal = {Journal of Algebra},
    volume  = {42},
    number  = {2},
    pages   = {378--390},
    year    = {1976},
    doi     = {10.1016/0021-8693(76)90105-8}
}

@article{cowtan2020generic,
  title={A generic compilation strategy for the unitary coupled cluster ansatz},
  author={Cowtan, Alexander and Simmons, Will and Duncan, Ross},
  journal={arXiv preprint arXiv:2007.10515},
  year={2020}
}

@article{Verstraete2005RG,
  author = {Verstraete, F. and Cirac, J. I. and Latorre, J. I. and Rico, E. and Wolf, M. M.},
  title = {Renormalization-Group Transformations on Quantum States},
  journal = {Phys. Rev. Lett.},
  volume = {94},
  pages = {140601},
  year = {2005},
  doi = {10.1103/PhysRevLett.94.140601}
}

@article{Malz2024MPS,
  author = {Malz, Daniel and Styliaris, Georgios and Wei, Zhi-Yuan and Cirac, J. Ignacio},
  title = {Preparation of Matrix Product States with Log-Depth Quantum Circuits},
  journal = {Phys. Rev. Lett.},
  volume = {132},
  pages = {040404},
  year = {2024},
  doi = {10.1103/PhysRevLett.132.040404}
}

@misc{gosset2013algorithmtcount,
      title={An algorithm for the T-count}, 
      author={David Gosset and Vadym Kliuchnikov and Michele Mosca and Vincent Russo},
      year={2013},
      eprint={1308.4134},
      archivePrefix={arXiv},
      primaryClass={quant-ph},
      url={https://arxiv.org/abs/1308.4134}, 
}

@inproceedings{pllaha2021decomposition,
  title={Decomposition of Clifford gates},
  author={Pllaha, Tefjol and Volanto, Kalle and Tirkkonen, Olav},
  booktitle={2021 IEEE Global Communications Conference (GLOBECOM)},
  pages={01--06},
  year={2021},
  organization={IEEE}
}

@article{peham2026synthesis,
  title={Synthesis and Optimization of Encoding Circuits for Fault-Tolerant Quantum Computation},
  author={Peham, Tom and Steinberg, Matthew and Wille, Robert and Heu{\ss}en, Sascha},
  journal={arXiv preprint arXiv:2605.15266},
  year={2026}
}

@article{amy2014polynomial,
  title={Polynomial-time T-depth optimization of Clifford+ T circuits via matroid partitioning},
  author={Amy, Matthew and Maslov, Dmitri and Mosca, Michele},
  journal={IEEE Transactions on Computer-Aided Design of Integrated Circuits and Systems},
  volume={33},
  number={10},
  pages={1476--1489},
  year={2014},
  publisher={IEEE}
}

@article{selinger2013quantum,
  title={Quantum circuits of T-depth one},
  author={Selinger, Peter},
  journal={Physical Review A—Atomic, Molecular, and Optical Physics},
  volume={87},
  number={4},
  pages={042302},
  year={2013},
  publisher={APS}
}

@ARTICLE{Amy2013meet,
  author={Amy, Matthew and Maslov, Dmitri and Mosca, Michele and Roetteler, Martin},
  journal={IEEE Transactions on Computer-Aided Design of Integrated Circuits and Systems}, 
  title={A Meet-in-the-Middle Algorithm for Fast Synthesis of Depth-Optimal Quantum Circuits}, 
  year={2013},
  volume={32},
  number={6},
  pages={818-830},
  doi={10.1109/TCAD.2013.2244643}}

@article{song2025constant,
  title={Constant-depth fan-out with real-time feedforward on a superconducting quantum processor},
  author={Song, Yongxin and Beltr{\'a}n, Liberto and Besedin, Ilya and Kerschbaum, Michael and Pechal, Marek and Swiadek, Fran{\c{c}}ois and Hellings, Christoph and Colao Zanuz, Dante and Flasby, Alexander and Besse, Jean-Claude and others},
  journal={Physical Review Applied},
  volume={24},
  number={2},
  pages={024068},
  year={2025},
  publisher={APS}
}

@article{Paetznick2023,
  title = {Performance of Planar Floquet Codes with Majorana-Based Qubits},
  author = {Paetznick, Adam and Knapp, Christina and Delfosse, Nicolas and Bauer, Bela and Haah, Jeongwan and Hastings, Matthew B. and da Silva, Marcus P.},
  journal = {PRX Quantum},
  volume = {4},
  issue = {1},
  pages = {010310},
  numpages = {15},
  year = {2023},
  month = {Jan},
  publisher = {American Physical Society},
  doi = {10.1103/PRXQuantum.4.010310},
  url = {https://link.aps.org/doi/10.1103/PRXQuantum.4.010310}
}

@article{moses2023race,
  title={A race-track trapped-ion quantum processor},
  author={Moses, Steven A and Baldwin, Charles H and Allman, Michael S and Ancona, R and Ascarrunz, L and Barnes, C and Bartolotta, J and Bjork, B and Blanchard, P and Bohn, M and others},
  journal={Physical Review X},
  volume={13},
  number={4},
  pages={041052},
  year={2023},
  publisher={APS}
}

@article{Breuckmann2024foldtransversal,
  doi = {10.22331/q-2024-06-13-1372},
  url = {https://doi.org/10.22331/q-2024-06-13-1372},
  title = {Fold-{T}ransversal {C}lifford {G}ates for {Q}uantum {C}odes},
  author = {Breuckmann, Nikolas P. and Burton, Simon},
  journal = {{Quantum}},
  issn = {2521-327X},
  publisher = {{Verein zur F{\"{o}}rderung des Open Access Publizierens in den Quantenwissenschaften}},
  volume = {8},
  pages = {1372},
  month = jun,
  year = {2024}
}

@article{williamson2026low,
  title={Low-overhead fault-tolerant quantum computation by gauging logical operators},
  author={Williamson, Dominic J and Yoder, Theodore J},
  journal={Nature Physics},
  pages={1--6},
  year={2026},
  publisher={Nature Publishing Group UK, London}
}

@article{Cohen2022,
   title={Low-overhead fault-tolerant quantum computing using long-range connectivity},
   volume={8},
   ISSN={2375-2548},
   url={http://dx.doi.org/10.1126/sciadv.abn1717},
   DOI={10.1126/sciadv.abn1717},
   number={20},
   journal={Science Advances},
   publisher={American Association for the Advancement of Science (AAAS)},
   author={Cohen, Lawrence Z. and Kim, Isaac H. and Bartlett, Stephen D. and Brown, Benjamin J.},
   year={2022},
   month=May }

@misc{brown2026realtimedecodingquantumkirigami,
      title={Real-time decoding of quantum kirigami for fast computation with a high-rate code}, 
      author={Natalie C. Brown and Elijah Durso-Sabina and David T. Stephen and Esha Swaroop and Simon Burton and Cameron Foltz and Kartik Singhal and Jim Walker and Neal Erickson and Jake Arkinstall and Bruce Evans and Kyle Hoffman and Joan Dreiling and Michael Mills and Annie Park and Adam Reed and Richard Morrison and Isobel Hooper and Chester Wringe and Will Angenent and Justin G. Lietz and Muyuan Li and Ben Howe and Alex Chernoguzov and Andrew C. Potter},
      year={2026},
      eprint={2612.02257},
      archivePrefix={arXiv},
      primaryClass={quant-ph},
      url={https://arxiv.org/abs/2612.02257}, 
}

@article{bravyi2024high,
  title={High-threshold and low-overhead fault-tolerant quantum memory},
  author={Bravyi, Sergey and Cross, Andrew W and Gambetta, Jay M and Maslov, Dmitri and Rall, Patrick and Yoder, Theodore J},
  journal={Nature},
  volume={627},
  number={8005},
  pages={778--782},
  year={2024},
  publisher={Nature Publishing Group UK, London}
}

@article{breuckmann2021quantum,
  title={Quantum low-density parity-check codes},
  author={Breuckmann, Nikolas P and Eberhardt, Jens Niklas},
  journal={PRX quantum},
  volume={2},
  number={4},
  pages={040101},
  year={2021},
  publisher={APS}
}

@article{dennis2002topological,
  title={Topological quantum memory},
  author={Dennis, Eric and Kitaev, Alexei and Landahl, Andrew and Preskill, John},
  journal={Journal of Mathematical Physics},
  volume={43},
  number={9},
  pages={4452--4505},
  year={2002},
  publisher={American Institute of Physics}
}

@article{bravyi1998quantum,
  title={Quantum codes on a lattice with boundary},
  author={Bravyi, Sergey B and Kitaev, A Yu},
  journal={arXiv preprint quant-ph/9811052},
  year={1998}
}

@article{Raussendorf2007,
  title = {Fault-Tolerant Quantum Computation with High Threshold in Two Dimensions},
  author = {Raussendorf, Robert and Harrington, Jim},
  journal = {Phys. Rev. Lett.},
  volume = {98},
  issue = {19},
  pages = {190504},
  numpages = {4},
  year = {2007},
  month = {May},
  publisher = {American Physical Society},
  doi = {10.1103/PhysRevLett.98.190504},
  url = {https://link.aps.org/doi/10.1103/PhysRevLett.98.190504}
}

@article{Fowler2012,
  title = {Surface codes: Towards practical large-scale quantum computation},
  author = {Fowler, Austin G. and Mariantoni, Matteo and Martinis, John M. and Cleland, Andrew N.},
  journal = {Phys. Rev. A},
  volume = {86},
  issue = {3},
  pages = {032324},
  numpages = {48},
  year = {2012},
  month = {Sep},
  publisher = {American Physical Society},
  doi = {10.1103/PhysRevA.86.032324},
  url = {https://link.aps.org/doi/10.1103/PhysRevA.86.032324}
}

@article{Piroli2021,
  title = {Quantum Circuits Assisted by Local Operations and Classical Communication: Transformations and Phases of Matter},
  author = {Piroli, Lorenzo and Styliaris, Georgios and Cirac, J. Ignacio},
  journal = {Phys. Rev. Lett.},
  volume = {127},
  issue = {22},
  pages = {220503},
  numpages = {6},
  year = {2021},
  month = {Nov},
  publisher = {American Physical Society},
  doi = {10.1103/PhysRevLett.127.220503},
  url = {https://link.aps.org/doi/10.1103/PhysRevLett.127.220503}
}

@article{Corcoles2021,
  title = {Exploiting Dynamic Quantum Circuits in a Quantum Algorithm with Superconducting Qubits},
  author = {C{\'o}rcoles, A. D. and Takita, Maika and Inoue, Ken and Lekuch, Scott and Minev, Zlatko K. and Chow, Jerry M. and Gambetta, Jay M.},
  journal = {Phys. Rev. Lett.},
  volume = {127},
  issue = {10},
  pages = {100501},
  numpages = {6},
  year = {2021},
  month = {Aug},
  publisher = {American Physical Society},
  doi = {10.1103/PhysRevLett.127.100501},
  url = {https://link.aps.org/doi/10.1103/PhysRevLett.127.100501}
}

@article{PerezGarcia2007,
author = {Perez-Garcia, D. and Verstraete, F. and Wolf, M. M. and Cirac, J. I.},
title = {Matrix product state representations},
year = {2007},
issue_date = {July 2007},
publisher = {Rinton Press, Incorporated},
address = {Paramus, NJ},
volume = {7},
number = {5},
issn = {1533-7146},
journal = {Quantum Info. Comput.},
month = jul,
pages = {401–430},
numpages = {30}
}

@misc{xu2023constantoverheadfaulttolerantquantumcomputation,
      title={Constant-Overhead Fault-Tolerant Quantum Computation with Reconfigurable Atom Arrays}, 
      author={Qian Xu and J. Pablo Bonilla Ataides and Christopher A. Pattison and Nithin Raveendran and Dolev Bluvstein and Jonathan Wurtz and Bane Vasic and Mikhail D. Lukin and Liang Jiang and Hengyun Zhou},
      year={2023},
      eprint={2308.08648},
      archivePrefix={arXiv},
      primaryClass={quant-ph},
      url={https://arxiv.org/abs/2308.08648}, 
}

@misc{tripier2026faulttolerantquantumcomputingtrapped,
      title={Fault-Tolerant Quantum Computing with Trapped Ions: The Walking Cat Architecture}, 
      author={Felix Tripier and Woo Chang Chung and Jacob Young and Safwan Alam and Bryce Bjork and Aharon Brodutch and Finn Lasse Buessen and Nolan J. Coble and Thomas Dellaert and Dmitri Maslov and Martin Roetteler and Edwin Tham and Mark Webster and Min Ye and John Gamble and Andrii Maksymov and J. P. Marceaux and Nicolas Delfosse},
      year={2026},
      eprint={2604.19481},
      archivePrefix={arXiv},
      primaryClass={quant-ph},
      url={https://arxiv.org/abs/2604.19481}, 
}

@misc{yoder2025tourgrossmodularquantum,
      title={Tour de gross: A modular quantum computer based on bivariate bicycle codes}, 
      author={Theodore J. Yoder and Eddie Schoute and Patrick Rall and Emily Pritchett and Jay M. Gambetta and Andrew W. Cross and Malcolm Carroll and Michael E. Beverland},
      year={2025},
      eprint={2506.03094},
      archivePrefix={arXiv},
      primaryClass={quant-ph},
      url={https://arxiv.org/abs/2506.03094}, 
}

@misc{beverland2022assessingrequirementsscalepractical,
      title={Assessing requirements to scale to practical quantum advantage}, 
      author={Michael E. Beverland and Prakash Murali and Matthias Troyer and Krysta M. Svore and Torsten Hoefler and Vadym Kliuchnikov and Guang Hao Low and Mathias Soeken and Aarthi Sundaram and Alexander Vaschillo},
      year={2022},
      eprint={2211.07629},
      archivePrefix={arXiv},
      primaryClass={quant-ph},
      url={https://arxiv.org/abs/2211.07629}, 
}

@misc{berthusen2026experimentalvalidationcompactfaulttolerant,
      title={Experimental validation of a compact fault-tolerant architecture for trapped ions}, 
      author={Noah Berthusen and Ali Lavasani and Asmae Benhemou and M. S. Allman and Joan Dreiling and Brian Estey and Cameron Foltz and Trent Jacobs and Michael Mills and Annie Jihyun Park and Adam P. Reed and David Hayes and Tzvetan S. Metodi and Andrew C. Potter},
      year={2026},
      eprint={2609.03194},
      archivePrefix={arXiv},
      primaryClass={quant-ph},
      url={https://arxiv.org/abs/2609.03194}, 
}

@misc{cain2026shorsalgorithmpossible10000,
      title={Shor's algorithm is possible with as few as 10,000 reconfigurable atomic qubits}, 
      author={Madelyn Cain and Qian Xu and Robbie King and Lewis R. B. Picard and Harry Levine and Manuel Endres and John Preskill and Hsin-Yuan Huang and Dolev Bluvstein},
      year={2026},
      eprint={2603.28627},
      archivePrefix={arXiv},
      primaryClass={quant-ph},
      url={https://arxiv.org/abs/2603.28627}, 
}

@article{chen2025nishimori,
  title={Nishimori transition across the error threshold for constant-depth quantum circuits},
  author={Chen, Edward H and Zhu, Guo-Yi and Verresen, Ruben and Seif, Alireza and B{\"a}umer, Elisa and Layden, David and Tantivasadakarn, Nathanan and Zhu, Guanyu and Sheldon, Sarah and Vishwanath, Ashvin and others},
  journal={Nature Physics},
  volume={21},
  number={1},
  pages={161--167},
  year={2025},
  publisher={Nature Publishing Group UK, London}
}

@article{Gidney2018halvingcostof,
  doi = {10.22331/q-2018-06-18-74},
  url = {https://doi.org/10.22331/q-2018-06-18-74},
  title = {Halving the cost of quantum addition},
  author = {Gidney, Craig},
  journal = {{Quantum}},
  issn = {2521-327X},
  publisher = {{Verein zur F{\"{o}}rderung des Open Access Publizierens in den Quantenwissenschaften}},
  volume = {2},
  pages = {74},
  month = jun,
  year = {2018}
}

@article{chan2024measurement,
  title={Measurement-based infused circuits for variational quantum eigensolvers},
  author={Chan, Albie and Shi, Zheng and Dellantonio, Luca and D{\"u}r, Wolfgang and Muschik, Christine A},
  journal={Physical Review Letters},
  volume={132},
  number={24},
  pages={240601},
  year={2024},
  publisher={APS}
}

@article{Vijayan2024,
doi = {10.1088/2058-9565/ad1f39},
url = {https://doi.org/10.1088/2058-9565/ad1f39},
year = {2024},
month = {feb},
publisher = {IOP Publishing},
volume = {9},
number = {2},
pages = {025005},
author = {Krishnan Vijayan, Madhav and Paler, Alexandru and Gavriel, Jason and Myers, Casey R and Rohde, Peter P and Devitt, Simon J},
title = {Compilation of algorithm-specific graph states for quantum circuits},
journal = {Quantum Science and Technology},
}

@article{raussendorf2006fault,
  title={A fault-tolerant one-way quantum computer},
  author={Raussendorf, Robert and Harrington, Jim and Goyal, Kovid},
  journal={Annals of physics},
  volume={321},
  number={9},
  pages={2242--2270},
  year={2006},
  publisher={Elsevier}
}

@article{Mhalla2013,
  author        = {Mhalla, Mehdi and Perdrix, Simon},
  title         = {Graph States, Pivot Minor, and Universality of {$(X,Z)$}-Measurements},
  journal       = {International Journal of Unconventional Computing},
  year          = {2013},
  volume        = {9},
  number        = {1--2},
  pages         = {153--171},
  eprint        = {1202.6551},
  archivePrefix = {arXiv},
  primaryClass  = {quant-ph}
}

@article{Adcock2020mappinggraphstate,
  doi = {10.22331/q-2020-08-07-305},
  url = {https://doi.org/10.22331/q-2020-08-07-305},
  title = {Mapping graph state orbits under local complementation},
  author = {Adcock, Jeremy C. and Morley-Short, Sam and Dahlberg, Axel and Silverstone, Joshua W.},
  journal = {{Quantum}},
  issn = {2521-327X},
  publisher = {{Verein zur F{\"{o}}rderung des Open Access Publizierens in den Quantenwissenschaften}},
  volume = {4},
  pages = {305},
  month = aug,
  year = {2020}
}

@article{Dahlberg2018,
   title={Transforming graph states using single-qubit operations},
   volume={376},
   ISSN={1471-2962},
   url={http://dx.doi.org/10.1098/rsta.2017.0325},
   DOI={10.1098/rsta.2017.0325},
   number={2123},
   journal={Philosophical Transactions of the Royal Society A: Mathematical, Physical and Engineering Sciences},
   publisher={The Royal Society},
   author={Dahlberg, Axel and Wehner, Stephanie},
   year={2018},
   month=May, pages={20170325} }

@article{Vandennest2004,
  title = {Graphical description of the action of local Clifford transformations on graph states},
  author = {Van den Nest, Maarten and Dehaene, Jeroen and De Moor, Bart},
  journal = {Phys. Rev. A},
  volume = {69},
  issue = {2},
  pages = {022316},
  numpages = {7},
  year = {2004},
  month = {Feb},
  publisher = {American Physical Society},
  doi = {10.1103/PhysRevA.69.022316},
  url = {https://link.aps.org/doi/10.1103/PhysRevA.69.022316}
}

@article{jozsa2006introduction,
  title={An introduction to measurement based quantum computation},
  author={Jozsa, Richard},
  journal={NATO Science Series, III: Computer and Systems Sciences. Quantum Information Processing-From Theory to Experiment},
  volume={199},
  pages={137--158},
  year={2006}
}

@article{gottesman1999demonstrating,
  title={Demonstrating the viability of universal quantum computation using teleportation and single-qubit operations},
  author={Gottesman, Daniel and Chuang, Isaac L},
  journal={Nature},
  volume={402},
  number={6760},
  pages={390--393},
  year={1999},
  publisher={Nature Publishing Group UK, London}
}

@article{Broadbent2009,
   title={Parallelizing quantum circuits},
   volume={410},
   ISSN={0304-3975},
   url={http://dx.doi.org/10.1016/j.tcs.2008.12.046},
   DOI={10.1016/j.tcs.2008.12.046},
   number={26},
   journal={Theoretical Computer Science},
   publisher={Elsevier BV},
   author={Broadbent, Anne and Kashefi, Elham},
   year={2009},
   month={Jun}, pages={2489–2510} }

@article{Buhrman2024statepreparation,
  doi = {10.22331/q-2024-12-09-1552},
  url = {https://doi.org/10.22331/q-2024-12-09-1552},
  title = {State preparation by shallow circuits using feed forward},
  author = {Buhrman, Harry and Folkertsma, Marten and Loff, Bruno and Neumann, Niels M. P.},
  journal = {{Quantum}},
  issn = {2521-327X},
  publisher = {{Verein zur F{\"{o}}rderung des Open Access Publizierens in den Quantenwissenschaften}},
  volume = {8},
  pages = {1552},
  month = dec,
  year = {2024}
}

@article{Raussendorf2002computationalmodel,
author = {Raussendorf, Robert and Briegel, Hans J.},
title = {Computational model underlying the one-way quantum computer},
year = {2002},
issue_date = {October 2002},
publisher = {Rinton Press, Incorporated},
address = {Paramus, NJ},
volume = {2},
number = {6},
issn = {1533-7146},
journal = {Quantum Info. Comput.},
month = oct,
pages = {443–486},
numpages = {44}
}

@misc{verresen2022efficiently,
      title={Efficiently preparing Schr\"odinger's cat, fractons and non-Abelian topological order in quantum devices}, 
      author={Ruben Verresen and Nathanan Tantivasadakarn and Ashvin Vishwanath},
      year={2022},
      eprint={2112.03061},
      archivePrefix={arXiv},
      primaryClass={quant-ph},
      url={https://arxiv.org/abs/2112.03061}, 
}

@article{Tantivasadakarn2024string,
  title = {String operators for Cheshire strings in topological phases},
  author = {Tantivasadakarn, Nathanan and Chen, Xie},
  journal = {Phys. Rev. B},
  volume = {109},
  issue = {16},
  pages = {165149},
  numpages = {8},
  year = {2024},
  month = {Apr},
  publisher = {American Physical Society},
  doi = {10.1103/PhysRevB.109.165149},
  url = {https://link.aps.org/doi/10.1103/PhysRevB.109.165149}
}

@article{Chen2024,
  title = {Sequential quantum circuits as maps between gapped phases},
  author = {Chen, Xie and Dua, Arpit and Hermele, Michael and Stephen, David T. and Tantivasadakarn, Nathanan and Vanhove, Robijn and Zhao, Jing-Yu},
  journal = {Phys. Rev. B},
  volume = {109},
  issue = {7},
  pages = {075116},
  numpages = {21},
  year = {2024},
  month = {Feb},
  publisher = {American Physical Society},
  doi = {10.1103/PhysRevB.109.075116},
  url = {https://link.aps.org/doi/10.1103/PhysRevB.109.075116}
}

@article{leighton1994packet,
  title={Packet routing and job-shop scheduling in O (congestion+ dilation) steps},
  author={Leighton, Frank Thomson and Maggs, Bruce M and Rao, Satish B},
  journal={Combinatorica},
  volume={14},
  number={2},
  pages={167--186},
  year={1994},
  publisher={Springer}
}

@article{Tantivasadakarn2024,
  title = {Long-Range Entanglement from Measuring Symmetry-Protected Topological Phases},
  author = {Tantivasadakarn, Nathanan and Thorngren, Ryan and Vishwanath, Ashvin and Verresen, Ruben},
  journal = {Phys. Rev. X},
  volume = {14},
  issue = {2},
  pages = {021040},
  numpages = {22},
  year = {2024},
  month = {Jun},
  publisher = {American Physical Society},
  doi = {10.1103/PhysRevX.14.021040},
  url = {https://link.aps.org/doi/10.1103/PhysRevX.14.021040}
}

@article{Raussendorf2003measurementbased,
  title = {Measurement-based quantum computation on cluster states},
  author = {Raussendorf, Robert and Browne, Daniel E. and Briegel, Hans J.},
  journal = {Phys. Rev. A},
  volume = {68},
  issue = {2},
  pages = {022312},
  numpages = {32},
  year = {2003},
  month = {Aug},
  publisher = {American Physical Society},
  doi = {10.1103/PhysRevA.68.022312},
  url = {https://link.aps.org/doi/10.1103/PhysRevA.68.022312}
}

@article{Iqbal2024Toric,
  author = {Iqbal, Mohsin and Tantivasadakarn, Nathanan and Gatterman, Thomas M. and Gerber, Justin A. and Gilmore, Kevin and Gresh, Dan and Hankin, Aaron and Hewitt, Nathan and Horst, Chandler V. and Matheny, Mitchell and Mengle, Tanner and Neyenhuis, Brian and Vishwanath, Ashvin and Foss-Feig, Michael and Verresen, Ruben and Dreyer, Henrik},
  title = {Topological order from measurements and feed-forward on a trapped ion quantum computer},
  journal = {Communications Physics},
  volume = {7},
  pages = {205},
  year = {2024},
  doi = {10.1038/s42005-024-01698-3}
}

@article{Bluvstein2024Logical,
  author = {Bluvstein, Dolev and Evered, Simon J. and Geim, Alexandra A. and Li, Sophie H. and Zhou, Hengyun and Manovitz, Tom and Ebadi, Sepehr and Cain, Madelyn and Kalinowski, Marcin and Hangleiter, Dominik and Bonilla Ataides, J. Pablo and Maskara, Nishad and Cong, Iris and Gao, Xun and Sales Rodriguez, Pedro and Karolyshyn, Thomas and Semeghini, Giulia and Gullans, Michael J. and Greiner, Markus and Vuleti\'{c}, Vladan and Lukin, Mikhail D.},
  title = {Logical quantum processor based on reconfigurable atom arrays},
  journal = {Nature}, volume = {626}, pages = {58--65}, year = {2024},
  doi = {10.1038/s41586-023-06927-3}
}

@article{ransford2025helios98qubittrappedionquantum,
  author = {Ransford, Anthony and others},
  title = {A 98-qubit trapped-ion quantum computer with all-to-all connectivity},
  journal = {Nature}, volume = {655}, pages = {81--86}, year = {2026},
  doi = {10.1038/s41586-026-10676-4}
}

@article{BravyiSmithSmolin2016,
  author = {Bravyi, Sergey and Smith, Graeme and Smolin, John A.},
  title = {Trading Classical and Quantum Computational Resources},
  journal = {Physical Review X}, volume = {6}, pages = {021043}, year = {2016},
  doi = {10.1103/PhysRevX.6.021043}
}

@article{Tantivasadakarn2023shortest,
  title = {Shortest Route to Non-Abelian Topological Order on a Quantum Processor},
  author = {Tantivasadakarn, Nathanan and Verresen, Ruben and Vishwanath, Ashvin},
  journal = {Phys. Rev. Lett.},
  volume = {131},
  issue = {6},
  pages = {060405},
  numpages = {5},
  year = {2023},
  month = {Aug},
  publisher = {American Physical Society},
  doi = {10.1103/PhysRevLett.131.060405},
  url = {https://link.aps.org/doi/10.1103/PhysRevLett.131.060405}
}

@misc{aharonov2018quantumcircuitdepthlower,
      title={Quantum Circuit Depth Lower Bounds For Homological Codes}, 
      author={Dorit Aharonov and Yonathan Touati},
      year={2018},
      eprint={1810.03912},
      archivePrefix={arXiv},
      primaryClass={quant-ph},
      url={https://arxiv.org/abs/1810.03912}, 
}

@misc{fossfeig2023experimental,
      title={Experimental demonstration of the advantage of adaptive quantum circuits}, 
      author={Michael Foss-Feig and Arkin Tikku and Tsung-Cheng Lu and Karl Mayer and Mohsin Iqbal and Thomas M. Gatterman and Justin A. Gerber and Kevin Gilmore and Dan Gresh and Aaron Hankin and Nathan Hewitt and Chandler V. Horst and Mitchell Matheny and Tanner Mengle and Brian Neyenhuis and Henrik Dreyer and David Hayes and Timothy H. Hsieh and Isaac H. Kim},
      year={2023},
      eprint={2302.03029},
      archivePrefix={arXiv},
      primaryClass={quant-ph},
      url={https://arxiv.org/abs/2302.03029}, 
}

@article{Iqbal2024nonabelian,
   title={Non-Abelian topological order and anyons on a trapped-ion processor},
   volume={626},
   ISSN={1476-4687},
   url={http://dx.doi.org/10.1038/s41586-023-06934-4},
   DOI={10.1038/s41586-023-06934-4},
   number={7999},
   journal={Nature},
   publisher={Springer Science and Business Media LLC},
   author={Iqbal, Mohsin and Tantivasadakarn, Nathanan and Verresen, Ruben and Campbell, Sara L. and Dreiling, Joan M. and Figgatt, Caroline and Gaebler, John P. and Johansen, Jacob and Mills, Michael and Moses, Steven A. and Pino, Juan M. and Ransford, Anthony and Rowe, Mary and Siegfried, Peter and Stutz, Russell P. and Foss-Feig, Michael and Vishwanath, Ashvin and Dreyer, Henrik},
   year={2024},
   month=Feb, pages={505–511} }

@misc{Bravyi2022Anyons,
  author = {Bravyi, Sergey and Kim, Isaac and Kliesch, Alexander and Koenig, Robert},
  title = {Adaptive constant-depth circuits for manipulating non-{Abelian} anyons},
  year = {2022},
  eprint = {2205.01933},
  archivePrefix = {arXiv},
  primaryClass = {quant-ph},
  doi = {10.48550/arXiv.2205.01933}
}

@article{Baumer2024Dynamic,
  author = {B{\"a}umer, Elisa and Tripathi, Vinay and Wang, Derek S. and Rall, Patrick and Chen, Edward H. and Majumder, Swarnadeep and Seif, Alireza and Minev, Zlatko K.},
  title = {Efficient Long-Range Entanglement Using Dynamic Circuits},
  journal = {PRX Quantum},
  volume = {5},
  pages = {030339},
  year = {2024},
  doi = {10.1103/PRXQuantum.5.030339}
}

@misc{gidney2019flexiblelayoutsurfacecode,
      title={Flexible layout of surface code computations using AutoCCZ states}, 
      author={Craig Gidney and Austin G. Fowler},
      year={2019},
      eprint={1905.08916},
      archivePrefix={arXiv},
      primaryClass={quant-ph},
      url={https://arxiv.org/abs/1905.08916}, 
}

@article{Schon2005sequential,
  title = {Sequential Generation of Entangled Multiqubit States},
  author = {Sch{\"o}n, C. and Solano, E. and Verstraete, F. and Cirac, J. I. and Wolf, M. M.},
  journal = {Phys. Rev. Lett.},
  volume = {95},
  issue = {11},
  pages = {110503},
  numpages = {4},
  year = {2005},
  month = {Sep},
  publisher = {American Physical Society},
  doi = {10.1103/PhysRevLett.95.110503},
  url = {https://link.aps.org/doi/10.1103/PhysRevLett.95.110503}
}

@article{Miyake2008,
  title = {Measurement-Based Quantum Computer in the Gapped Ground State of a Two-Body Hamiltonian},
  author = {Brennen, Gavin K. and Miyake, Akimasa},
  journal = {Phys. Rev. Lett.},
  volume = {101},
  issue = {1},
  pages = {010502},
  numpages = {4},
  year = {2008},
  month = {Jul},
  publisher = {American Physical Society},
  doi = {10.1103/PhysRevLett.101.010502},
  url = {https://link.aps.org/doi/10.1103/PhysRevLett.101.010502}
}

@article{Miller2015,
  title = {Resource Quality of a Symmetry-Protected Topologically Ordered Phase for Quantum Computation},
  author = {Miller, Jacob and Miyake, Akimasa},
  journal = {Phys. Rev. Lett.},
  volume = {114},
  issue = {12},
  pages = {120506},
  numpages = {5},
  year = {2015},
  month = {Mar},
  publisher = {American Physical Society},
  doi = {10.1103/PhysRevLett.114.120506},
  url = {https://link.aps.org/doi/10.1103/PhysRevLett.114.120506}
}

@article{Yoran2006,
  title = {Classical Simulation of Limited-Width Cluster-State Quantum Computation},
  author = {Yoran, Nadav and Short, Anthony J.},
  journal = {Phys. Rev. Lett.},
  volume = {96},
  issue = {17},
  pages = {170503},
  numpages = {4},
  year = {2006},
  month = {May},
  publisher = {American Physical Society},
  doi = {10.1103/PhysRevLett.96.170503},
  url = {https://link.aps.org/doi/10.1103/PhysRevLett.96.170503}
}

@article{Stephen2017,
  title = {Computational Power of Symmetry-Protected Topological Phases},
  author = {Stephen, David T. and Wang, Dong-Sheng and Prakash, Abhishodh and Wei, Tzu-Chieh and Raussendorf, Robert},
  journal = {Phys. Rev. Lett.},
  volume = {119},
  issue = {1},
  pages = {010504},
  numpages = {5},
  year = {2017},
  month = {Jul},
  publisher = {American Physical Society},
  doi = {10.1103/PhysRevLett.119.010504},
  url = {https://link.aps.org/doi/10.1103/PhysRevLett.119.010504}
}

@article{Stephen2019subsystem,
  doi = {10.22331/q-2019-05-20-142},
  url = {https://doi.org/10.22331/q-2019-05-20-142},
  title = {Subsystem symmetries, quantum cellular automata, and computational phases of quantum matter},
  author = {Stephen, David T. and Nautrup, Hendrik Poulsen and Bermejo-Vega, Juani and Eisert, Jens and Raussendorf, Robert},
  journal = {{Quantum}},
  issn = {2521-327X},
  publisher = {{Verein zur F{\"{o}}rderung des Open Access Publizierens in den Quantenwissenschaften}},
  volume = {3},
  pages = {142},
  month = may,
  year = {2019}
}

@article{Else2012,
  title = {Symmetry-Protected Phases for Measurement-Based Quantum Computation},
  author = {Else, Dominic V. and Schwarz, Ilai and Bartlett, Stephen D. and Doherty, Andrew C.},
  journal = {Phys. Rev. Lett.},
  volume = {108},
  issue = {24},
  pages = {240505},
  numpages = {5},
  year = {2012},
  month = {Jun},
  publisher = {American Physical Society},
  doi = {10.1103/PhysRevLett.108.240505},
  url = {https://link.aps.org/doi/10.1103/PhysRevLett.108.240505}
}

@article{Gross2007,
  title = {Novel Schemes for Measurement-Based Quantum Computation},
  author = {Gross, D. and Eisert, J.},
  journal = {Phys. Rev. Lett.},
  volume = {98},
  issue = {22},
  pages = {220503},
  numpages = {4},
  year = {2007},
  month = {May},
  publisher = {American Physical Society},
  doi = {10.1103/PhysRevLett.98.220503},
  url = {https://link.aps.org/doi/10.1103/PhysRevLett.98.220503}
}

@article{Cabello2011,
  title = {Optimal preparation of graph states},
  author = {Cabello, Ad{\'a}n and Danielsen, Lars Eirik and L{\'o}pez-Tarrida, Antonio J. and Portillo, Jos{\'e} R.},
  journal = {Phys. Rev. A},
  volume = {83},
  issue = {4},
  pages = {042314},
  numpages = {7},
  year = {2011},
  month = {Apr},
  publisher = {American Physical Society},
  doi = {10.1103/PhysRevA.83.042314},
  url = {https://link.aps.org/doi/10.1103/PhysRevA.83.042314}
}

@article{Houshmand2018,
  title = {Minimal qubit resources for the realization of measurement-based quantum computation},
  author = {Houshmand, Monireh and Houshmand, Mahboobeh and Fitzsimons, Joseph F.},
  journal = {Phys. Rev. A},
  volume = {98},
  issue = {1},
  pages = {012318},
  numpages = {5},
  year = {2018},
  month = {Jul},
  publisher = {American Physical Society},
  doi = {10.1103/PhysRevA.98.012318},
  url = {https://link.aps.org/doi/10.1103/PhysRevA.98.012318}
}

@article{Gachechiladze2017,
doi = {10.1088/1751-8121/aa676a},
url = {https://dx.doi.org/10.1088/1751-8121/aa676a},
year = {2017},
month = {apr},
publisher = {IOP Publishing},
volume = {50},
number = {19},
pages = {19LT01},
author = {Gachechiladze, Mariami and Tsimakuridze, Nikoloz and Gühne, Otfried},
title = {Graphical description of unitary transformations on hypergraph states},
journal = {Journal of Physics A: Mathematical and Theoretical}
}

@misc{Patil2023,
      title={Clifford Manipulations of Stabilizer States: A graphical rule book for Clifford unitaries and measurements on cluster states, and application to photonic quantum computing}, 
      author={Ashlesha Patil and Saikat Guha},
      year={2023},
      eprint={2312.02377},
      archivePrefix={arXiv},
      primaryClass={quant-ph},
      url={https://arxiv.org/abs/2312.02377}, 
}

@misc{bataille2021reducedquantumcircuitsstabilizer,
      title={Reduced quantum circuits for stabilizer states and graph states}, 
      author={Marc Bataille},
      year={2021},
      eprint={2107.00885},
      archivePrefix={arXiv},
      primaryClass={quant-ph},
      url={https://arxiv.org/abs/2107.00885}, 
}

@article{li2022photonic,
  title={Photonic resource state generation from a minimal number of quantum emitters},
  author={Li, Bikun and Economou, Sophia E and Barnes, Edwin},
  journal={npj Quantum Information},
  volume={8},
  number={1},
  pages={11},
  year={2022},
  publisher={Nature Publishing Group UK London}
}

@article{GoubaultdeBrugiere2025graphstatebased,
  doi = {10.22331/q-2025-01-14-1589},
  url = {https://doi.org/10.22331/q-2025-01-14-1589},
  title = {A graph-state based synthesis framework for {C}lifford isometries},
  author = {Goubault de Brugi{\`{e}}re, Timoth{\'{e}}e and Martiel, Simon and Vuillot, Christophe},
  journal = {{Quantum}},
  issn = {2521-327X},
  publisher = {{Verein zur F{\"{o}}rderung des Open Access Publizierens in den Quantenwissenschaften}},
  volume = {9},
  pages = {1589},
  month = jan,
  year = {2025}
}

@misc{davies2025preparinggraphstatesforbidding,
      title={Preparing graph states forbidding a vertex-minor}, 
      author={James Davies and Andrew Jena},
      year={2025},
      eprint={2504.00291},
      archivePrefix={arXiv},
      primaryClass={quant-ph},
      url={https://arxiv.org/abs/2504.00291}, 
}

@misc{kumabe2025complexitygraphstatepreparationclifford,
      title={Complexity of graph-state preparation by Clifford circuits}, 
      author={Soh Kumabe and Ryuhei Mori and Yusei Yoshimura},
      year={2025},
      eprint={2402.05874},
      archivePrefix={arXiv},
      primaryClass={quant-ph},
      url={https://arxiv.org/abs/2402.05874}, 
}

@misc{doherty2026faststabilizerstatepreparation,
      title={Fast stabilizer state preparation via AI-optimized graph decimation}, 
      author={Michael Doherty and Matteo Puviani and Jasmine Brewer and Gabriel Matos and David Amaro and Ben Criger and David T. Stephen},
      year={2026},
      eprint={2603.17743},
      archivePrefix={arXiv},
      primaryClass={quant-ph},
      url={https://arxiv.org/abs/2603.17743}, 
}

@article{Danos2006flow,
  title = {Determinism in the one-way model},
  author = {Danos, Vincent and Kashefi, Elham},
  journal = {Phys. Rev. A},
  volume = {74},
  issue = {5},
  pages = {052310},
  numpages = {6},
  year = {2006},
  month = {Nov},
  publisher = {American Physical Society},
  doi = {10.1103/PhysRevA.74.052310},
  url = {https://link.aps.org/doi/10.1103/PhysRevA.74.052310}
}

@article{Browne2007gflow,
doi = {10.1088/1367-2630/9/8/250},
url = {https://doi.org/10.1088/1367-2630/9/8/250},
year = {2007},
month = {aug},
publisher = {},
volume = {9},
number = {8},
pages = {250},
author = {Browne, Daniel E and Kashefi, Elham and Mhalla, Mehdi and Perdrix, Simon},
title = {Generalized flow and determinism in measurement-based quantum computation},
journal = {New Journal of Physics},
}

@article{Miyazaki2015analysis,
  title = {Analysis of the trade-off between spatial and temporal resources for measurement-based quantum computation},
  author = {Miyazaki, Jisho and Hajdu{\ifmmode \check{s}\else \v{s}\fi{}}ek, Michal and Murao, Mio},
  journal = {Phys. Rev. A},
  volume = {91},
  issue = {5},
  pages = {052302},
  numpages = {18},
  year = {2015},
  month = {May},
  publisher = {American Physical Society},
  doi = {10.1103/PhysRevA.91.052302},
  url = {https://link.aps.org/doi/10.1103/PhysRevA.91.052302}
}

@article{Elman2025,
  title = {Optimal scheduling of graph states via path decompositions},
  author = {Elman, Samuel J. and Gavriel, Jason and Mann, Ryan L.},
  journal = {Phys. Rev. A},
  volume = {111},
  issue = {1},
  pages = {012627},
  numpages = {4},
  year = {2025},
  month = {Jan},
  publisher = {American Physical Society},
  doi = {10.1103/PhysRevA.111.012627},
  url = {https://link.aps.org/doi/10.1103/PhysRevA.111.012627}
}

@InProceedings{Hoyer2005resources,
author="H{\o}yer, Peter
and Mhalla, Mehdi
and Perdrix, Simon",
editor="Asano, Tetsuo",
title="Resources Required for Preparing Graph States",
booktitle="Algorithms and Computation",
year="2006",
publisher="Springer Berlin Heidelberg",
address="Berlin, Heidelberg",
pages="638--649",
}

@misc{mhalla2004complexitygraphstatepreparation,
      title={Complexity of Graph State Preparation}, 
      author={Mehdi Mhalla and Simon Perdrix},
      year={2004},
      eprint={quant-ph/0412071},
      archivePrefix={arXiv},
      primaryClass={quant-ph},
      url={https://arxiv.org/abs/quant-ph/0412071}, 
}

@misc{connolly2026efficientpreparationgraphstates,
      title={Efficient Preparation of Graph States using the Quotient-Augmented Strong Split Tree}, 
      author={Nicholas Connolly and Shin Nishio and Dan E. Browne and William John Munro and Kae Nemoto},
      year={2026},
      eprint={2603.23892},
      archivePrefix={arXiv},
      primaryClass={quant-ph},
      url={https://arxiv.org/abs/2603.23892}, 
}

@article{Sharma2026minimisingnumberof,
  doi = {10.22331/q-2026-02-09-2001},
  url = {https://doi.org/10.22331/q-2026-02-09-2001},
  title = {Minimising the number of edges in {LC}-equivalent graph states},
  author = {Sharma, Hemant and Goodenough, Kenneth and Borregaard, Johannes and Rozp{\k{e}}dek, Filip and Helsen, Jonas},
  journal = {{Quantum}},
  issn = {2521-327X},
  publisher = {{Verein zur F{\"{o}}rderung des Open Access Publizierens in den Quantenwissenschaften}},
  volume = {10},
  pages = {2001},
  month = feb,
  year = {2026}
}

@misc{fattal2004entanglementstabilizerformalism,
      title={Entanglement in the stabilizer formalism}, 
      author={David Fattal and Toby S. Cubitt and Yoshihisa Yamamoto and Sergey Bravyi and Isaac L. Chuang},
      year={2004},
      eprint={quant-ph/0406168},
      archivePrefix={arXiv},
      primaryClass={quant-ph},
      url={https://arxiv.org/abs/quant-ph/0406168}, 
}

@misc{smith2026resiliencelightconeerrordetected,
      title={Resilience Beyond the Light Cone: Error-Detected Primitives for Practical Dynamic Circuits}, 
      author={Kevin C. Smith and Bibek Pokharel and Satvik Maurya and Maika Takita},
      year={2026},
      eprint={2609.08925},
      archivePrefix={arXiv},
      primaryClass={quant-ph},
      url={https://arxiv.org/abs/2609.08925}, 
}

@misc{fowler2013timeoptimalquantumcomputation,
      title={Time-optimal quantum computation}, 
      author={Austin G. Fowler},
      year={2013},
      eprint={1210.4626},
      archivePrefix={arXiv},
      primaryClass={quant-ph},
      url={https://arxiv.org/abs/1210.4626}, 
}

@article{Raussendorf2005,
  title = {Long-range quantum entanglement in noisy cluster states},
  author = {Raussendorf, Robert and Bravyi, Sergey and Harrington, Jim},
  journal = {Phys. Rev. A},
  volume = {71},
  issue = {6},
  pages = {062313},
  numpages = {6},
  year = {2005},
  month = {Jun},
  publisher = {American Physical Society},
  doi = {10.1103/PhysRevA.71.062313},
  url = {https://link.aps.org/doi/10.1103/PhysRevA.71.062313}
}

@misc{stephen2026,
      title={Directly estimating the fidelity of measurement-based quantum computation}, 
      author={David T. Stephen and Michael Foss-Feig},
      year={2026},
      eprint={2603.13753},
      archivePrefix={arXiv},
      primaryClass={quant-ph},
      url={https://arxiv.org/abs/2603.13753}, 
}

@article{FlammiaDFE,
  title = {Direct Fidelity Estimation from Few Pauli Measurements},
  author = {Flammia, Steven T. and Liu, Yi-Kai},
  journal = {Phys. Rev. Lett.},
  volume = {106},
  issue = {23},
  pages = {230501},
  numpages = {4},
  year = {2011},
  month = {Jun},
  publisher = {American Physical Society},
  doi = {10.1103/PhysRevLett.106.230501},
  url = {https://link.aps.org/doi/10.1103/PhysRevLett.106.230501}
}

@article{Smith2024,
  title = {Constant-Depth Preparation of Matrix Product States with Adaptive Quantum Circuits},
  author = {Smith, Kevin C. and Khan, Abid and Clark, Bryan K. and Girvin, S.M. and Wei, Tzu-Chieh},
  journal = {PRX Quantum},
  volume = {5},
  issue = {3},
  pages = {030344},
  numpages = {36},
  year = {2024},
  month = {Sep},
  publisher = {American Physical Society},
  doi = {10.1103/PRXQuantum.5.030344},
  url = {https://link.aps.org/doi/10.1103/PRXQuantum.5.030344}
}

@article{Duncan2020graphtheoretic,
  doi = {10.22331/q-2020-06-04-279},
  url = {https://doi.org/10.22331/q-2020-06-04-279},
  title = {Graph-theoretic {S}implification of {Q}uantum {C}ircuits with the {ZX}-calculus},
  author = {Duncan, Ross and Kissinger, Aleks and Perdrix, Simon and van de Wetering, John},
  journal = {{Quantum}},
  issn = {2521-327X},
  publisher = {{Verein zur F{\"{o}}rderung des Open Access Publizierens in den Quantenwissenschaften}},
  volume = {4},
  pages = {279},
  month = jun,
  year = {2020}
}

@article{Litinski2019gameofsurfacecodes,
  doi = {10.22331/q-2019-03-05-128},
  url = {https://doi.org/10.22331/q-2019-03-05-128},
  title = {A {G}ame of {S}urface {C}odes: {L}arge-{S}cale {Q}uantum {C}omputing with {L}attice {S}urgery},
  author = {Litinski, Daniel},
  journal = {{Quantum}},
  issn = {2521-327X},
  publisher = {{Verein zur F{\"{o}}rderung des Open Access Publizierens in den Quantenwissenschaften}},
  volume = {3},
  pages = {128},
  month = mar,
  year = {2019}
}

@article{Kaldenbach2025mapping,
doi = {10.1088/2058-9565/ad802b},
url = {https://doi.org/10.1088/2058-9565/ad802b},
year = {2024},
month = {oct},
publisher = {IOP Publishing},
volume = {10},
number = {1},
pages = {015010},
author = {Kaldenbach, Thierry N and Heller, Matthias},
title = {Mapping quantum circuits to shallow-depth measurement patterns based on graph states},
journal = {Quantum Science and Technology},
}

@misc{kaldenbach2025efficientpreparationresourcestates,
      title={Efficient Preparation of Resource States for Hamiltonian Simulation and Universal Quantum Computation}, 
      author={Thierry N. Kaldenbach and Isaac D. Smith and Hendrik Poulsen Nautrup and Matthias Heller and Hans J. Briegel},
      year={2025},
      eprint={2509.05404},
      archivePrefix={arXiv},
      primaryClass={quant-ph},
      url={https://arxiv.org/abs/2509.05404}, 
}

@article{Raussendorf2001,
  title = {A One-Way Quantum Computer},
  author = {Raussendorf, Robert and Briegel, Hans J.},
  journal = {Phys. Rev. Lett.},
  volume = {86},
  issue = {22},
  pages = {5188--5191},
  numpages = {0},
  year = {2001},
  month = {May},
  publisher = {American Physical Society},
  doi = {10.1103/PhysRevLett.86.5188},
  url = {https://link.aps.org/doi/10.1103/PhysRevLett.86.5188}
}

@article{Backens2021therebackagain,
  doi = {10.22331/q-2021-03-25-421},
  url = {https://doi.org/10.22331/q-2021-03-25-421},
  title = {There and back again: {A} circuit extraction tale},
  author = {Backens, Miriam and Miller-Bakewell, Hector and de Felice, Giovanni and Lobski, Leo and van de Wetering, John},
  journal = {{Quantum}},
  issn = {2521-327X},
  publisher = {{Verein zur F{\"{o}}rderung des Open Access Publizierens in den Quantenwissenschaften}},
  volume = {5},
  pages = {421},
  month = mar,
  year = {2021}
}

@ARTICLE{mcfe,
  title         = "Establishing trust in quantum computations",
  author        = "Proctor, Timothy and Seritan, Stefan and Nielsen, Erik and
                   Rudinger, Kenneth and Young, Kevin and Blume-Kohout, Robin
                   and Sarovar, Mohan",
  journal       = "arXiv [quant-ph]",
  month         =  apr,
  year          =  2022,
  url           = "http://arxiv.org/abs/2204.07568",
  archivePrefix = "arXiv",
  primaryClass  = "quant-ph",
  eprint        = "2204.07568"
}

@article{qdrift,
  title = {Random Compiler for Fast Hamiltonian Simulation},
  author = {Campbell, Earl},
  journal = {Phys. Rev. Lett.},
  volume = {123},
  issue = {7},
  pages = {070503},
  numpages = {5},
  year = {2019},
  month = {Aug},
  publisher = {American Physical Society},
  doi = {10.1103/PhysRevLett.123.070503},
  url = {https://link.aps.org/doi/10.1103/PhysRevLett.123.070503}
}

@article{pytket,
   title={t|ket⟩: a retargetable compiler for NISQ devices},
   volume={6},
   ISSN={2058-9565},
   url={http://dx.doi.org/10.1088/2058-9565/ab8e92},
   DOI={10.1088/2058-9565/ab8e92},
   number={1},
   journal={Quantum Science and Technology},
   publisher={IOP Publishing},
   author={Sivarajah, Seyon and Dilkes, Silas and Cowtan, Alexander and Simmons, Will and Edgington, Alec and Duncan, Ross},
   year={2020},
   month=Nov, pages={014003} }

@article{TurkeshiMeasuringNonstabilizerness,
  title = {Measuring nonstabilizerness via multifractal flatness},
  author = {Turkeshi, Xhek and Schir{\`o}, Marco and Sierant, Piotr},
  journal = {Phys. Rev. A},
  volume = {108},
  issue = {4},
  pages = {042408},
  numpages = {8},
  year = {2023},
  month = {Oct},
  publisher = {American Physical Society},
  doi = {10.1103/PhysRevA.108.042408},
  url = {https://link.aps.org/doi/10.1103/PhysRevA.108.042408}
}

@article{MagniAnticoncentration,
  title = {Anticoncentration in Clifford Circuits and Beyond: From Random Tensor Networks to Pseudomagic States},
  author = {Magni, Beatrice and Christopoulos, Alexios and De Luca, Andrea and Turkeshi, Xhek},
  journal = {Phys. Rev. X},
  volume = {15},
  issue = {3},
  pages = {031071},
  numpages = {16},
  year = {2025},
  month = {Sep},
  publisher = {American Physical Society},
  doi = {10.1103/p8dn-glcw},
  url = {https://link.aps.org/doi/10.1103/p8dn-glcw}
}

@article{DerbyCompact,
  title = {Compact fermion to qubit mappings},
  author = {Derby, Charles and Klassen, Joel and Bausch, Johannes and Cubitt, Toby},
  journal = {Phys. Rev. B},
  volume = {104},
  issue = {3},
  pages = {035118},
  numpages = {12},
  year = {2021},
  month = {Jul},
  publisher = {American Physical Society},
  doi = {10.1103/PhysRevB.104.035118},
  url = {https://link.aps.org/doi/10.1103/PhysRevB.104.035118}
}

@article{ProctorScalableRB,
  title = {Scalable Randomized Benchmarking of Quantum Computers Using Mirror Circuits},
  author = {Proctor, Timothy and Seritan, Stefan and Rudinger, Kenneth and Nielsen, Erik and Blume-Kohout, Robin and Young, Kevin},
  journal = {Phys. Rev. Lett.},
  volume = {129},
  issue = {15},
  pages = {150502},
  numpages = {7},
  year = {2022},
  month = {Oct},
  publisher = {American Physical Society},
  doi = {10.1103/PhysRevLett.129.150502},
  url = {https://link.aps.org/doi/10.1103/PhysRevLett.129.150502}
}

@article{Schumacher1996,
  title = {Sending entanglement through noisy quantum channels},
  author = {Schumacher, Benjamin},
  journal = {Phys. Rev. A},
  volume = {54},
  issue = {4},
  pages = {2614--2628},
  numpages = {0},
  year = {1996},
  month = {Oct},
  publisher = {American Physical Society},
  doi = {10.1103/PhysRevA.54.2614},
  url = {https://link.aps.org/doi/10.1103/PhysRevA.54.2614}
}

@article{Kissinger_2022,
	author = {Kissinger, Aleks and van de Wetering, John},
	doi = {10.1088/2058-9565/ac5d20},
	journal = {Quantum Science and Technology},
	month = {jul},
	number = {4},
	pages = {044001},
	publisher = {IOP Publishing},
	title = {Simulating quantum circuits with ZX-calculus reduced stabiliser decompositions},
	url = {https://doi.org/10.1088/2058-9565/ac5d20},
	volume = {7},
	year = {2022}}

@misc{quizx,
   title        = {{QuiZX}: A quick {Rust} port of {PyZX}},
  year         = {2026},
  howpublished = {\url{https://github.com/zxcalc/quizx}}
}

@article{pymc2023,
  title = {{PyMC}: A Modern and Comprehensive Probabilistic Programming Framework in {P}ython},
  author = {Oriol Abril-Pla and Virgile Andreani and Colin Carroll and Larry Dong and Christopher J. Fonnesbeck and Maxim Kochurov and Ravin Kumar and Junpeng Lao and Christian C. Luhmann and Osvaldo A. Martin and Michael Osthege and Ricardo Vieira and Thomas Wiecki and Robert Zinkov },
  journal = {{PeerJ} Computer Science},
  volume = {9},
  number = {e1516},
  doi = {10.7717/peerj-cs.1516},
  year = {2023}
}

@article{Martin2026,
doi = {10.21105/joss.09889},
url = {https://doi.org/10.21105/joss.09889},
year = {2026},
publisher = {The Open Journal},
volume = {11},
number = {119},
pages = {9889},
author = {Martin, Osvaldo A. and Abril-Pla, Oriol and Deklerk, Jordan and Axen, Seth D. and Carroll, Colin and Hartikainen, Ari and Vehtari, Aki},
title = {ArviZ: a modular and flexible library for exploratory analysis of Bayesian models},
journal = {Journal of Open Source Software}}

@article{arute2019quantum,
  title={Quantum supremacy using a programmable superconducting processor},
  author={Arute, Frank and Arya, Kunal and Babbush, Ryan and Bacon, Dave and Bardin, Joseph C and Barends, Rami and Biswas, Rupak and Boixo, Sergio and Brandao, Fernando GSL and Buell, David A and others},
  journal={Nature},
  volume={574},
  number={7779},
  pages={505--510},
  year={2019},
  publisher={Nature Publishing Group},
  doi={10.1038/s41586-019-1666-5}
}

@article{PhysRevLett.127.180501,
  title = {Strong Quantum Computational Advantage Using a Superconducting Quantum Processor},
  author = {Wu, Yulin and Bao, Wan-Su and Cao, Sirui and Chen, Fusheng and Chen, Ming-Cheng and Chen, Xiawei and Chung, Tung-Hsun and Deng, Hui and Du, Yajie and Fan, Daojin and Gong, Ming and others},
  journal = {Phys. Rev. Lett.},
  volume = {127},
  issue = {18},
  pages = {180501},
  numpages = {7},
  year = {2021},
  month = {Oct},
  publisher = {American Physical Society},
  doi = {10.1103/PhysRevLett.127.180501},
  url = {https://link.aps.org/doi/10.1103/PhysRevLett.127.180501}
}

@article{PhysRevX.15.021052,
  title = {Computational Power of Random Quantum Circuits in Arbitrary Geometries},
  author = {DeCross, M. and Haghshenas, R. and Liu, M. and Rinaldi, E. and Gray, J. and Alexeev, Y. and Baldwin, C. H. and Bartolotta, J. P. and Bohn, M. and Chertkov, E. and others},
  journal = {Phys. Rev. X},
  volume = {15},
  issue = {2},
  pages = {021052},
  numpages = {39},
  year = {2025},
  month = {May},
  publisher = {American Physical Society},
  doi = {10.1103/PhysRevX.15.021052},
  url = {https://link.aps.org/doi/10.1103/PhysRevX.15.021052}
}

\appendix

\section{Graph decimation} \label{app:decimation}

\begin{figure*}
    \centering
    \includegraphics[width=\linewidth]{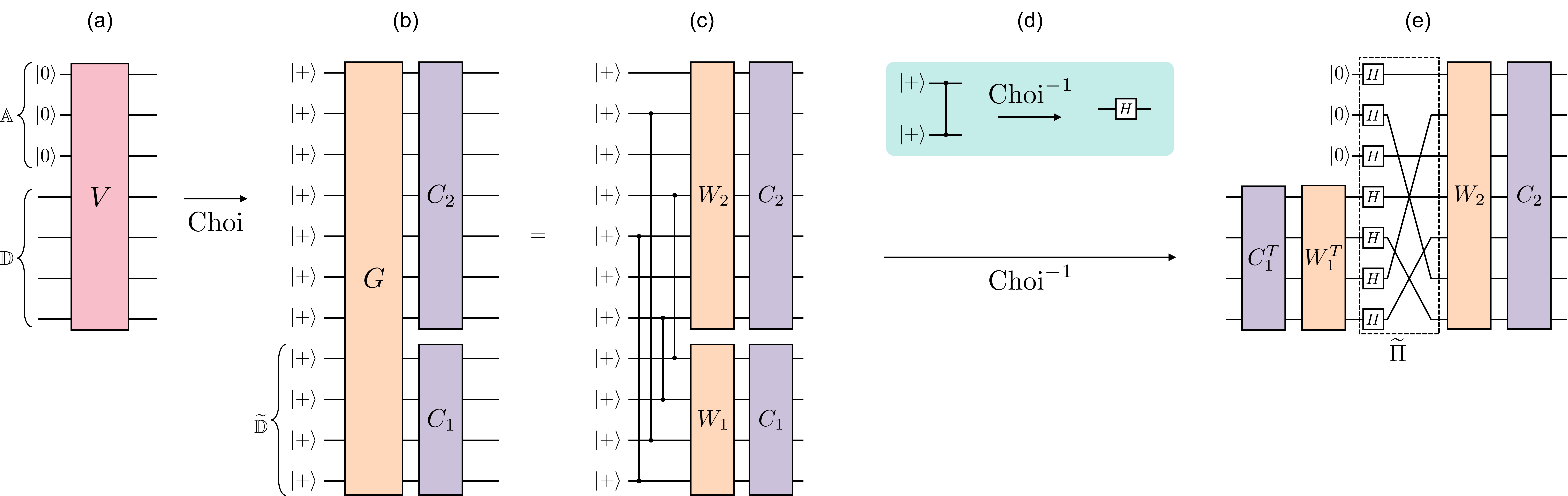}
    \caption{\textbf{Optimization of $\mathcal{V}$ via graph decimation}. (a) A general $n\to n+m$ qubit Clifford isometry $\mathcal{V}$ can be written as a Clifford unitary $V$ acting on the $n$ data qubits and $m$ ancilla, pictured here with $n=4$ and $m=3$. (b) The Choi state associated to $\mathcal{V}$ is a graph state $\ket{G}$ up to single-qubit Clifford layers $C_1$ and $C_2$. (c) We use a greedy gate-by-gate search to find Clifford circuits $W_1$ and $W_2$ that reduce $\ket{G}$ to a product of $n$ disjoint $\CZ$s, one for each input qubit. Using the rule in (d), we then (e) undo the Choi isomorphism, resulting in an operator $\tilde{\Pi}$ consisting of a Hadamard on all qubits followed by a permutation determined by the connectivity of the $\CZ$s in (c).}
    \label{fig:decimation}
    \makeatletter      
    \def\@currentlabel{\thefigure{(a)}}\label{fig:decimation:a}  \def\@currentlabel{\thefigure{(b)}}\label{fig:decimation:b}
    \def\@currentlabel{\thefigure{(c)}}\label{fig:decimation:c}
    \def\@currentlabel{\thefigure{(d)}}\label{fig:decimation:d}
    \def\@currentlabel{\thefigure{(e)}}\label{fig:decimation:e}
    \makeatother
\end{figure*}

Here we review the graph decimation procedure from Ref.~\cite{doherty2026faststabilizerstatepreparation} and explain how it must be modified to synthesize Clifford isometries. The result bears similarity to circuit extraction from graph-like ZX diagrams \cite{Duncan2020graphtheoretic,Backens2021therebackagain} and the graph-state-based synthesis of Clifford isometries in Ref.~\cite{GoubaultdeBrugiere2025graphstatebased}.

We use the notation $\mathbb{D}$ and $\mathbb{A}$ to denote the Hilbert spaces of the data and ancilla qubits, respectively. 
In order to apply graph decimation, we consider the Choi state of $\mathcal{V}$ which can be defined as 
\begin{equation}
    \ket{\mathcal{V}} = (\id_{\widetilde{\mathbb{D}}}\otimes V_{\mathbb{D}\otimes\mathbb{A}})(\ket{\Omega}_{\widetilde{\mathbb{D}}\otimes{\mathbb{D}}}\otimes \ket{0}_{\mathbb{A}})
\end{equation}
where $\widetilde{\mathbb{D}}$ is a copy of the Hilbert space $\mathbb{D}$ and $\ket{\Omega} = 2^{-n/2}\sum_{i} \ket{ii}$ is a Bell state between $\widetilde{\mathbb{D}}$ and $\mathbb{D}$. We refer to qubits belonging to $\widetilde{\mathbb{D}}$ and $\mathbb{D}\otimes\mathbb{A}$ as input and output qubits, respectively. Since $\ket{\Omega}$ is a stabilizer state and $V$ is Clifford, the Choi state $\ket{\mathcal{V}}$ is a stabilizer state defined on $\widetilde{\mathbb{D}}\otimes\mathbb{D}\otimes\mathbb{A}$. Therefore, it can be expressed as a graph state up to local Clifford \cite{Vandennest2004},
\begin{equation}
    \ket{\mathcal{V}} = C_1 C_2 \ket{G}_{\widetilde{\mathbb{D}}\otimes\mathbb{D}\otimes\mathbb{A}}
\end{equation}
where $C_1$ and $C_2$ are products of single-qubit Clifford gates acting on $\widetilde{\mathbb{D}}$ and $\mathbb{D}\otimes\mathbb{A}$, respectively, and $\ket{G}$  is a graph state, \textit{i.e.},
\begin{equation} \label{eq:decimation_graph}
    \ket{G} = \prod_{(i,j)\in G} CZ_{i,j} \ket{+}
\end{equation}
where $G$ is a graph defined as a list of pairs of qubits. The Choi state is shown in Fig.~\ref{fig:decimation:b}.

Graph decimation for stabilizer states searches for a sequence of two-qubit Clifford gates that disentangle the graph state $\ket{G}$ \cite{doherty2026faststabilizerstatepreparation}, terminating once we reach the trivial graph with no edges. When synthesizing an isometry, however, we must preserve the entanglement between the input and output qubits. Therefore, our goal is instead to reduce the graph to a product of disjoint pairs. Specifically, we search for a pair of Clifford circuits $W_1$ and $W_2$ acting on $\widetilde{\mathbb{D}}$ and $\mathbb{D}\otimes\mathbb{A}$, respectively, such that,
\begin{equation}
    W_1^\dagger W_2^\dagger \ket{G}  =  \prod_{i\in\widetilde{\mathbb{D}}} CZ_{i,\pi(i)} \left(\ket{+}_{\widetilde{\mathbb{D}}}\otimes \ket{+}_{\mathbb{D}}\otimes\ket{+}_{\mathbb{A}}\right)
\end{equation}
where $\pi:\widetilde{\mathbb{D}}\rightarrow \mathbb{D} \cup \mathbb{A}$ is an injective map, see Fig.~\ref{fig:decimation:c}. If we apply the circuit identity in Fig.~\ref{fig:decimation:d} to replace the auxiliary qubits and $\CZ$s with a permutation, we obtain the final circuit,
\begin{equation}
    \mathcal{V} = C_2 W_2 \widetilde{\Pi} W_1^T C_1^T \ket{0}_{\mathbb{A}}
\end{equation}
where $\widetilde{\Pi}$ applies $H$ to all qubits followed by any permutation that maps qubit $i\in\mathbb{D}$ to qubit $\pi(i)$ (using the obvious isomorphism between $\mathbb{D}$ and $\widetilde{\mathbb{D}}$). This final expression is shown in Fig.~\ref{fig:decimation:e}. Pulling $\widetilde{\Pi}$ to the beginning of the circuit gives a circuit of the form of Eq.~\eqref{eq:v_opt}. 

The key to the success of graph decimation lies in the construction of the circuits $W_1$ and $W_2$ with low depth and gate count. While advanced search methods can lead to better circuits \cite{doherty2026faststabilizerstatepreparation}, here we employ the simple greedy approach for simplicity. To begin, we simplify the initial graph state in Eq.~\eqref{eq:decimation_graph} using local complementation operations, which are products of single-qubit Clifford gates that change a graph state into a new graph state with different edge connectivity \cite{Vandennest2004}. We perform a simple simulated annealing over these operations to minimize graph edge count (more specifically we only consider pivot operations which are a particular sequence of three local complementations \cite{Mhalla2013}).

\begin{table*}[t]
    \centering
    \caption{\textbf{Two-qubit Clifford gates considered during greedy graph decimation.}
    The qubits $i\ne j$ must both be inputs or both be outputs. We write $N_i$ for the neighborhood of $i$ before applying the gate and define $A=N_i\setminus N_j$, $B=N_j\setminus N_i$, and $C=N_i\cap N_j$.
    Toggling an edge removes it if present and adds it otherwise.}
    \label{tab:decimation_gates}
    \smallskip
    \small
    \setlength{\tabcolsep}{5pt}
    \begin{tabular}{llll}
        \toprule
        Gate & Relation to $\CZ$ & Condition on $i$ and $j$ & Effect on the graph \\
        \midrule
        $\CZ_{i,j}$
        & $\CZ$
        & \parbox[t]{0.260\linewidth}{\raggedright $i$ and $j$ are adjacent.}
        & \parbox[t]{0.355\linewidth}{\raggedright Remove the edge $(i,j)$.} \\
        \addlinespace[0.6em]
        $\CX_{i,j}$
        & $(I\otimes H)\CZ(I\otimes H)$
        & \parbox[t]{0.260\linewidth}{\raggedright $i$ and $j$ are nonadjacent and share a neighbor.}
        & \parbox[t]{0.355\linewidth}{\raggedright Toggle $(i,k)$ for each $k\in N_j$.} \\
        \addlinespace[0.6em]
        $\CY_{i,j}^{\dagger}$
        & $(S^\dagger\otimes SH)\CZ(I\otimes HS^\dagger)$
        & \parbox[t]{0.260\linewidth}{\raggedright $i$ and $j$ are adjacent and share a neighbor.}
        & \parbox[t]{0.355\linewidth}{\raggedright Remove $(i,j)$ and toggle $(i,k)$ for each $k\in N_j\setminus\{i\}$.} \\
        \addlinespace[0.6em]
        $\mathsf{XCX}_{i,j}$
        & $(H\otimes H)\CZ(H\otimes H)$
        & \parbox[t]{0.260\linewidth}{\raggedright $i$ and $j$ are nonadjacent and joined by a path of length three.}
        & \parbox[t]{0.355\linewidth}{\raggedright Toggle all edges between each pair of sets $(A,B)$, $(A,C)$, and $(B,C)$. Track a $Z$ correction on each qubit in $C$.} \\
        \bottomrule
    \end{tabular}
\end{table*}

After this initial step, the rest of the construction largely follows a greedy search over two-qubit Clifford gates. The gates that we consider, their valid targets, and their effects on the graph are shown in Table \ref{tab:decimation_gates}. At each greedy step, we choose the gate among all valid candidates that reduces the number of edges in the graph the most. We apply a tunable penalty to gates that would require starting a new circuit layer in order to minimize circuit depth. 

In rare cases, this greedy search can stall, in that none of the available two-qubit gates reduce edge count. This failure state could not occur in the original graph decimation algorithm that was used to prepare stabilizer states. In that case, any remaining edge could be removed by applying the corresponding $\CZ$ gate. When implementing isometries, however, we are restricted to gates acting solely within the input or output qubits, so edges connecting an input to an output cannot be directly removed. 

When the greedy search stalls, we perform a Gaussian elimination step to isolate a single edge connecting an input qubit to an output qubit. Specifically, let $A$ denote the binary adjacency matrix between input and output qubits. Given an edge $(i,j)$, we use a sequence of $\mathrm{CX}$ gates between output qubits to clear all other entries in row $i$, followed by a sequence of $\mathrm{CX}$ gates between input qubits to clear all other entries in column $j$. This requires $d(i)+d(j)-2$ gates, where $d(i)$ denotes the degree of vertex $i$. We choose the edge minimizing this quantity among those that are not already isolated, and subsequently resume the greedy search.
While this procedure can temporarily increase the number of edges in the graph, it guarantees that the decimation algorithm terminates. Indeed, since the Choi state is maximally entangled across the input-output bipartition, $A$ has full row rank over $\mathbb F_2$. Isolating an input-output pair preserves the full row rank of the remaining submatrix, ensuring that all $n$ input qubits can be paired with distinct output qubits in this way.

\subsection{Space-aware graph decimation}
\label{app:space_aware_decimation}

Here we describe how graph decimation can be augmented to account for space constraints. Once an ancilla qubit has undergone its last two-qubit gate and its measurement basis is known, we can measure it and reuse it to initialize another ancilla. This allows us to limit the number of qubits used by a QUAC without first dividing the original circuit into batches as in Sec.~\ref{sec:batching}. In Sec.~\ref{sec:endtoend}, we use this approach to prepare and adaptively measure a $100$-qubit stabilizer state using $98$ physical qubits.

Suppose we wish to prepare and measure an $m$-qubit stabilizer state using at most $M<m$ physical qubits. For simplicity, first assume that the qubits can be measured in any order. Recall that graph decimation constructs the preparation circuit \textit{backwards}. Thus, the first gate acting on a qubit during graph decimation is the \textit{last} two-qubit gate acting on it in the preparation circuit. We can therefore measure the qubit immediately after this gate. Similarly, once a vertex becomes isolated during graph decimation, we can initialize the corresponding qubit immediately before that depth layer of the preparation circuit.

To keep track of the number of qubits required by the circuit, we maintain a set $\mathcal A$ of active qubits, initially empty. We add a qubit to $\mathcal A$ the first time we act on it during graph decimation. At the end of each depth layer, we remove all qubits whose vertices became isolated during that layer. We exclude from the greedy search any gate that would cause $|\mathcal A|$ to exceed $M$.

For adaptive measurements, let $i\prec j$ denote that qubit $i$ must be measured before qubit $j$. Even if qubit $j$ has undergone its last two-qubit gate, we must keep it active until we have measured qubit $i$. Thus, when we activate $i$ during graph decimation, we must also activate $j$ if we have not already done so. The same holds for any qubit whose measurement depends indirectly on the outcome of measuring $i$.

More precisely, let $\mathcal S$ be the set of qubits whose measurements we have already scheduled, including those that have since been removed from $\mathcal A$. The additional qubits that must be activated when we act on $i$ are then given by
\begin{equation}
    F(i)=\bigl(\{i\}\cup\{k:i\prec k\}\bigr)\setminus\mathcal S.
\end{equation}
We therefore restrict the greedy search to gates acting on pairs of qubits $i,j$ satisfying
\begin{equation}\label{eq:decimation_space}
    |\mathcal A|+|F(i)\cup F(j)|\leq M.
\end{equation}
Upon choosing a gate, we add the qubits in $F(i)\cup F(j)$ to both $\mathcal A$ and $\mathcal S$ and schedule their measurements immediately after the gate in the preparation circuit, in an order consistent with $\prec$. 

If the search fails, meaning that there are no gates that reduce edge count and respect Eq.~\eqref{eq:decimation_space}, we can try again with different choices among equally favorable gates, or we can increase $M$. There is no guarantee that this approach will work for any $M<m$.

For a QUAC encoder (or general Clifford isometry) with $n$ data qubits and a budget of $a$ additional qubits, we set $M=n+a$. Since the $n$ output data qubits are never measured, we initialize $\mathcal A$ to contain these qubits and set $F(i)=\emptyset$ for each of them. We then impose the space constraint in Eq.~\eqref{eq:decimation_space} only on gates belonging to $W_2$. Indeed, as is apparent from Fig.~\ref{fig:decimation:e}, the gates belonging to $W_1^T$ act solely on the $n$ input data qubits before any ancillae need to be initialized, and therefore incur no additional space cost.

We can verify the total qubit cost by traversing the final circuit in the forward direction. Starting with the input qubits, we increase the count by one for each additional qubit initialized and decrease it by one for each qubit measured. Provided the measurement order respects $\prec$ and the count never exceeds $M$, we can implement the circuit by resetting and reusing qubits without ever exceeding $M$ total qubits.

\section{From gflow to a direct QUAC encoder}
\label{app:gflow}

Here we show that the resource state of any open graph with gflow can be prepared using a direct QUAC encoder, up to a permutation of qubits and single-qubit Clifford gates on the measured qubits.

To begin, recall that the direct encoder $\mathcal{V}$ consists of a Clifford unitary $C$ acting on the data qubits followed by a sequence of $X$-controlled Paulis $U=G_m\cdots G_1$ [see Eqs.~\eqref{eq:pauli_encoder_gate} and~\eqref{eq:pauli_exp_encoder}]. Since each ancilla $j$ is initialized in $\ket{0}$, the encoded state $\mathcal{V}\ket{\psi}$ is stabilized by
\begin{equation}\label{eq:gflow-generators}
    U Z_j U^\dagger = Z_j \prod_{k>j} X_k^{o^j_k} \otimes P_j
\end{equation}
for any input state $\ket{\psi}$. Indeed, propagating $Z_j$ through $G_j$ gives $Z_j\otimes P_j$. As we propagate $P_j$ through each subsequent gate $G_k$, we pick up an $X_k$ precisely when $P_j$ and $P_k$ anticommute, as in Eq.~\eqref{eq:causal_order}.
The key observation is that stabilizers of precisely this form arise in MBQC from the \textit{focused} form of extended gflow \cite{Backens2021therebackagain}, after changing the local basis at each qubit with a single-qubit Clifford, and this is what we use to establish the correspondence with QUACs. The rest of the proof simply elaborates this idea.

Consider a graph $G=(V,E)$ with input and output sets $I$ and $O$, respectively. Let $W_G$ denote the isometry that takes an arbitrary input state on $I$, initializes all other qubits in $\ket{+}$, and applies a $\CZ$ gate along each edge of $G$. This is the equivalent of the QUAC encoder in the context of open graphs with gflow. Whenever the graph and measurement planes admit a gflow~\cite{Browne2007gflow}, we can choose a focused gflow $(g,\prec)$ without changing the partial order $\prec$~\cite{Backens2021therebackagain}.
For each measured qubit $j$, the correcting set $g(j)\subseteq V\setminus I$ gives a stabilizer of $W_G\ket{\psi}$,
\begin{equation}
    S_j=\prod_{u\in g(j)} K_u,\qquad
    K_u=X_u\prod_{v\sim u} Z_v,
\end{equation}
since each $u\in g(j)$ was initialized in $\ket{+}$. The gflow conditions ensure that $S_j$ acts on qubit $j$ as the Pauli perpendicular to its measurement plane and can only act nontrivially on another measured qubit $k$ if $j\prec k$. By applying local Cliffords, we can change the measurement plane to $XY$ such that $S_j$ acts as $Z$ on qubit $j$. The advantage of a focused gflow is that all other $S_i$ acting nontrivially on qubit $j$ do so with the same Pauli lying in its measurement plane, and we can use a Clifford rotation about the $Z$ axis to ensure that this Pauli is $X$. 

We identify the $m=|V\setminus O|$ measured qubits with the QUAC ancillae, ordered consistently with $\prec$, and the $n=|O|$ outputs with the data qubits. The resulting state $\widetilde W_G\ket{\psi}$ after applying the local Cliffords has stabilizers
\begin{equation}
    \widetilde S_j=Z_j\prod_{k>j} X_k^{b_{jk}}\otimes P_j,
\end{equation}
where $b_{jk}\in\{0,1\}$ and $P_j$ is a signed Pauli acting on the data (output) qubits. For $j<k$, the only ancilla on which $\widetilde S_j$ and $\widetilde S_k$ can anticommute is qubit $k$. Since the two stabilizers commute, $b_{jk}=1$ if and only if $P_j$ and $P_k$ anticommute. Thus $b_{jk}=o^j_k$, and we recover Eq.~\eqref{eq:gflow-generators}. Moreover, since $b_{jk}=1$ only if $j\prec k$, the adaptive measurements of the QUAC respect the original gflow order.

We now construct $U=G_m\cdots G_1$ using the Paulis $P_j$ appearing in the stabilizers $\widetilde S_j$. By Eq.~\eqref{eq:gflow-generators}, we have $U^\dagger\widetilde S_j U=Z_j$ for every $j$, so applying $U^\dagger$ disentangles all $m$ ancillae. Equivalently,
\begin{equation}
    \widetilde W_G\ket{\psi}
    =G_m\cdots G_1\bigl(\ket{0}^{\otimes m}\otimes W_0\ket{\psi}\bigr),
\end{equation}
where $W_0$ is an isometry from $I$ to $O$. If $P_j=\pm\id$, the corresponding ancilla is simply in a product state and has no effect on the computation.

It remains to show that $W_0$ is a Clifford isometry. Its Choi state is a stabilizer state since we can prepare it by applying $U^\dagger\widetilde W_G$ to one half of each of $|I|$ Bell pairs and discarding the disentangled ancillae. Since the reference qubits are maximally mixed, the Choi state consists of $|I|$ Bell pairs and $n-|I|$ additional output qubits in $\ket{0}$, up to a Clifford on each side~\cite{fattal2004entanglementstabilizerformalism}. Moving the reference Clifford through the Bell pairs gives $W_0\ket{\psi}=C(\ket{\psi}\otimes\ket{0}^{\otimes(n-|I|)})$ for some $n$-qubit Clifford $C$. We thus recover the direct encoder of Eq.~\eqref{eq:pauli_exp_encoder} and hence the MPS representation of Eq.~\eqref{eq:mps}.      

Note that the data qubits of the direct QUAC encoder correspond to the output vertices $O$ of the open graph. Since the input state $\ket{\psi}$ is originally defined on $I$, we must in general apply a permutation at the beginning of the circuit to map the $|I|$ input qubits to a subset of the $n$ data qubits. This is precisely the freedom afforded by the permutation $\Pi$ in Eq.~\eqref{eq:v_opt}, and it can be seen in the 1D cluster state example in Fig.~\ref{fig:decimation_ex:cluster}.

\section{Mirror circuit fidelity estimation} \label{app:MCFE}

To compare the performance of QUAC and ancilla-free compilation strategies, we adapt mirror circuit fidelity estimation (MCFE)~\cite{mcfe} to estimate the process fidelity (aka entanglement fidelity) between the ideal and noisy implementations of the circuit. Here, we provide a concise review of the relevant techniques and describe the random Pauli exponential experiment in further detail.

MCFE relies on two key ingredients.
The first is the use of \emph{local} unitary 2-designs and classical reweighting to reproduce a Haar average over $n$-qubit states. This reduces the cost of experiments and helps to enforce that different randomized state preparations experience similar error channels. The second is approximate factorizability of the polarization for a suitably chosen reference compilation. 

The process fidelity~\cite{Schumacher1996} is defined using the $2n$-qubit Bell state $\Omega$ by $F(\mathcal{E}) = \braket{\Omega | (I \otimes \mathcal{E})[\ket{\Omega}\!\bra{\Omega}] | \Omega}$. In MCFE~\cite{mcfe} (see also Ref.~\cite{ProctorScalableRB}), we express the quantity $F(\mathcal{E})$ as a weighted sum of transition probabilities from an arbitrary bitstring $y \to x$, averaged over local unitary 2-designs (denoted $\mathbb{E}_L$):
\begin{equation}\label{eqn:mcfe-fidelity-decomposition}
    F(\mathcal{E}) = \mathbb{E}_L \sum_x w(x, y) \Tr[ \Pi_x \mathcal{L}^\dagger \mathcal{E} \mathcal{L} (\Pi_y) ]
\end{equation}
where $\mathcal{L}[\rho] = L \rho L^\dagger$ with $L = \prod_i L_i$ and the weight $w(x, y) = (-1/2)^{h(x, y)}$ with $h(x, y)$ the Hamming distance between bitstrings $x$ and $y$. The projector $\Pi_{x} = \ket{x}\!\bra{x}$ and similarly for $\Pi_y$. To see why this expression gives rise to the desired result, write it in diagrammatic form:
\begin{equation}\label{eqn:MCFE-tensor-diagram}
\begin{tikzpicture}[x=1cm,y=1cm]
    \node[mcfe math,anchor=east] at (-3.04,-1.29) {$\displaystyle\mathbb{E}_{L}\sum_x w(x,y)$};
    \MCFEFourWireNetwork
    \coordinate (channel) at (-1.02,-2.15);
    \coordinate (out3) at (-.63,-1.72);
    \coordinate (out4) at (-.63,-2.58);
    \MCFENestedBellPairs{-.78}{-1.48}{-1.41}{270}
    \draw[mcfe wire] (out3) -- (u3.west);
    \draw[mcfe wire] (out4) -- (u4.west);
    \node[mcfe box,fill=mcfechannel,minimum height=15.0mm]
      at (channel.center) {$\mathcal{E}$};
\end{tikzpicture}
\end{equation}
and then apply the following identity when averaging over local unitary 2-designs over $\mathrm{SU}(2)$, i.e., $L = \prod_i L_i$:
\begin{equation}\label{eqn:MCFE-tensor-average}
\begin{tikzpicture}[x=1cm,y=1cm]
    \node[mcfe math,anchor=east] at (-2.64,-1.29) 
      {$\displaystyle\mathbb{E}_{L}\sum_x w(x, y)$};
    \begin{scope}[xshift=-1.72cm]
      \MCFEFourWireNetwork
    \end{scope}
    \node[mcfe math] at (.72,-1.29) {$=$};
    \node[mcfe math] at (1.43,-1.29) {$\displaystyle\frac{1}{4^n}$};
    \MCFENestedBellPairs{2.00}{2.14}{2.00}{-90}
\end{tikzpicture}
\end{equation}
Therefore, substituting~\eqref{eqn:MCFE-tensor-average} into \eqref{eqn:MCFE-tensor-diagram} gives the normalized trace of $\mathcal{E}$ interpreted as a matrix, as required.
Equation~\eqref{eqn:mcfe-fidelity-decomposition} suggests the following estimator for the process fidelity given a circuit $c$ whose ideal action is the identity or a known Pauli operator:
\begin{equation} \label{eqn:fidelity-estimator}
    \hat{F}(c) = \sum_{k=0}^n \left(-\frac{1}{2}\right)^k \hat{p}_k (c) ,
\end{equation}
where $\hat{p}_k(c)$ is the empirical probability that the measured output has Hamming distance $k$ from the ideal output bitstring.
Insofar as Eq.~\eqref{eqn:mcfe-fidelity-decomposition} describes the experiment, this estimator is unbiased, as can be seen by averaging Eq.~\eqref{eqn:fidelity-estimator} over random unitaries $L$ and measurement outcomes. In the following, it is more convenient to work with the process \emph{polarization} $\gamma$, which is a rescaling of the process fidelity:
\begin{equation} \label{eqn:polarization-estimator}
    \hat{\gamma}(c) = \frac{4^n \hat{F}(c) - 1}{4^n-1} .
\end{equation}
However, since $F$ and $\gamma$ differ by an amount exponentially small in $n$, the difference between the two quantities is immaterial at the circuit sizes we study ($n=64$).

The second step is to isolate the error channel of the noisy implementation without access to the ideal unitary. If $\mathcal{U}$ and $\mathcal{W}$ represent the ideal and noisy actions of the unitary channel of interest respectively, then we are interested in $F(\mathcal{U}^{-1}\mathcal{W})$. Standard MCFE overcomes the lack of access to an ideal inverse by introducing an ensemble of reference circuit compilations that experiences Pauli stochastic errors in expectation and then using approximate factorizability of the process polarization to isolate the relevant contribution. Since we want to evaluate the polarizations of \emph{both} the ancilla-free and QUAC compilations, we use the QUAC compilation as the reference. This differs from standard MCFE since we do not make use of a common randomized reference circuit. However, this choice allows us to execute circuits from only two ensembles. While the use of a randomized reference circuit would strengthen the noise-model assumptions underlying MCFE, it would necessitate running circuits from at least four ensembles.

To estimate the polarizations of the QUAC $\mathcal{Q}[U_{\bm{\theta}}]$ and ancilla-free $\mathcal{T}[U_{\bm{\theta}}]$ compilations, we embed the two circuit ensembles defined in the main text inside layers of random Clifford unitaries, which obey the required 2-design property. Namely,
\begin{subequations}\label{eqn:mcfe-ensembles-embedded}\begin{align}
    M_1 &= L' \mathcal{T}[U_{\bm{\theta}}^\dagger] \, \mathcal{Q}[U_{\bm{\theta}}] L \label{eqn:M1-embedded} \\
    M_2 &= L' \mathcal{Q}[U_{\bm{\theta}}^\dagger] \, \mathcal{Q}[U_{\bm{\theta}}] L \label{eqn:M2-embedded}
\end{align}
\end{subequations}
where $L$ corresponds to a random single-qubit Clifford gate applied independently to every qubit.
The operator $L'$ is also a random product of single-qubit Clifford gates distributed such that $L'L$ corresponds to a uniformly random Pauli string. Under the assumption that the process polarizations factorize, and that the polarization of $\mathcal{Q}[U_{\bm{\theta}}^\dagger]$ equals that of $\mathcal{Q}[U_{\bm{\theta}}]$, we have
\begin{equation}\label{eqn:factorized-polarizations}
    \gamma_1 =  \gamma_{\mathcal{T}} \gamma_{\mathcal{Q}} \gamma_{\text{spam}}^2 ,
    \qquad 
    \gamma_2 =  \gamma_{\mathcal{Q}} \gamma_{\mathcal{Q}} \gamma_{\text{spam}}^2 .
\end{equation}
Therefore, for a fixed circuit consisting of randomly sampled Pauli strings and randomly sampled angles, we can extract $\gamma_{\mathcal{Q}} \gamma_{\text{spam}}$ and $\gamma_{\mathcal{T}} \gamma_{\text{spam}}$ by running circuits sampled from the ensembles~\eqref{eqn:mcfe-ensembles-embedded}, constructing the estimator~\eqref{eqn:polarization-estimator} to estimate $\gamma_1$ and $\gamma_2$, and solving Eq.~\eqref{eqn:factorized-polarizations} to obtain the polarizations of the constituents.
Finally, we repeat this procedure for randomly chosen $U_{\bm{\theta}}$ to obtain the ensemble-averaged polarization. If desired, the SPAM contribution can be isolated by running circuits from a third ensemble $M_3 = L' L$. 

Each data point in Fig.~\ref{fig:random-pauli-exponentials:fidelity} was constructed from 100 independent samples from both the $M_1$ and $M_2$ circuit ensembles (200 total) for $m \leq 40$ and 200 independent samples (400 total) for $m=56$. Each such sample contains randomly sampled Clifford layers $L$, $L'$, generated using runtime random number generation. The resulting polarizations are then averaged over 10 circuits (for $m \leq 40$) or 7 circuits (for $m = 56$).
The error bars represent the standard error of the mean obtained by error propagation, taking into account the covariance between $\gamma_1$ and $\gamma_2$. All experiments made use of dynamical decoupling. 
We fit each data series separately to a simple exponential model $A(1-\epsilon)^m$, where $m$ is the number of rotations, using a Gaussian likelihood.
The parameters $A$ and $\sigma_m$ are given half-normal priors with scales 1 and 0.1 (for all $m$), respectively, and the parameter $\epsilon$ is assigned a normal distribution prior with scale 0.1 truncated to $[0, 1]$. The posterior is sampled using PyMC~\cite{pymc2023} and we summarize the posterior draws using ArviZ~\cite{Martin2026}.

\section{Efficient XEB estimation}\label{app:xeb-estimation}

{In this Appendix we introduce the efficient estimator for the angle-averaged XEB that we employ on hardware in Fig.~\ref{fig:xeb_data}, building on the results of Ref.~\cite{stephen2026}. We find an observable $\Omega$ that, when evaluated on the resource state, gives the angle-averaged XEB. Combined with the scheme for sampling Pauli operators introduced in the main text, this gives rise to an efficient estimator for the angle-averaged XEB. We further show in Sec.~\ref{sec:xeb-sample-complexity} that this estimator achieves additive inverse-polynomial precision for the majority of random Clifford templates.
} 

\subsection{General considerations}

Our goal is to construct an efficient estimator for the XEB. In particular, we would like to quantify the XEB that would have been obtained by directly verifying samples against an ideal distribution in settings where classical simulation is challenging.
Below, we show that it is possible to construct an efficient estimator for the XEB when averaging uniformly over the angles in our random Clifford+$R(\theta)$ circuits.
Let $\vec{\theta} = (\theta_1, \dots, \theta_m)$ denote the angles of the $m$ non-Clifford rotations in a specific Clifford+$R(\theta)$ circuit, which we denote $U_{\vec{\theta}}$. Below, we show how to construct an estimator for the angle-averaged XEB that (for typical Clifford skeletons under the randomness assumption in Sec.~\ref{sec:xeb-sample-complexity}) achieves additive precision $\epsilon$ with confidence $1-\delta$ using $O(1/(\delta \epsilon^2))$ quantum samples and a polynomial-time classical computation.

Given fixed angles $\vec{\theta}$, the XEB is defined as
\begin{equation}
    \XEB({\vec{\theta}}) = 2^n \sum_{z \in \{ 0, 1 \}^n } p_{\text{ideal}} (z | \vec{\theta}) \, p_{\text{noisy}} (z | \vec{\theta}) 
    - 1,
\end{equation}
which quantifies the difference between the ideal and noisy distributions from which samples $z$ are drawn. For the circuit $U_{\vec{\theta}}$, the ideal probabilities obey $p_{\text{ideal}}(z | \vec{\theta}) = \Abs{\braket{z | \psi_{\vec{\theta}}}}^2$ where the state $\ket{\psi_{\vec{\theta}}} = U_{\vec{\theta}}\ket{0}$ is the noise-free output state when running the circuit $U_{\vec{\theta}}$.
We are interested in evaluating its average given a fixed Clifford skeleton and fixed $R(\theta)$ locations
\begin{equation}
    \overline{\text{XEB}} = \int \frac{d\vec{\theta}}{(2\pi)^m} \XEB({\vec{\theta}}) .
\end{equation}
Introduce the $\mathbb{Z}_2$ Fourier transform of both distributions $\widehat{p}_a(y | \vec{\theta}) = \sum_{z} (-1)^{y \cdot z} p_a(z | \vec{\theta})$, where $a$ runs over noisy and ideal. For the ideal distribution we have $\widehat{p}_{\text{ideal}}(y | \vec{\theta}) = \braket{\psi_{\vec{\theta}} | Z^y | \psi_{\vec{\theta}}}$. Throughout, given a binary vector $y \in \{ 0, 1 \}^n$, we use the shorthand notation $Z^y$ for the operator $\prod_{i = 1}^n Z_i^{y_i}$.
Then, Plancherel's theorem gives
\begin{align}
    \XEB({\vec{\theta}}) &= \sum_{y \in \{ 0, 1 \}^n } \widehat{p}_{\text{ideal}} (y | \vec{\theta}) \, \widehat{p}_{\text{noisy}} (y | \vec{\theta}) 
    - 1 \label{eqn:XEB-fourier-space} \\
    &= \sum_{y \in \{ 0, 1 \}^n } \widehat{p}_{\text{ideal}} (y | \vec{\theta}) \, \mathbb{E}_{z \sim p_{\text{noisy}}}[(-1)^{y \cdot z}]
    - 1 \label{eqn:XEB-expectation-value-over-samples}
\end{align}
The second line makes use of the expression $\widehat{p}_{\text{noisy}}(y|\vec{\theta}) = \mathbb{E}_z[(-1)^{y\cdot z}]$ and suggests an unbiased single-shot estimator for the quantity $\XEB({\vec{\theta}})$:
\begin{equation}
    X(z, \vec{\theta}) = \sum_{y \in \{ 0, 1 \}^n } (-1)^{y \cdot z} \, \widehat{p}_{\text{ideal}} (y | \vec{\theta})
    - 1 
    \label{eqn:single-shot-estimator}
\end{equation}
such that evaluating the average of $X(z, \vec{\theta})$ over $z$ drawn from the distribution $p_{\text{noisy}}(z | \vec{\theta})$ then straightforwardly reproduces Eq.~\eqref{eqn:XEB-expectation-value-over-samples}. Averaging Eq.~\eqref{eqn:single-shot-estimator} over angles and samples gives the desired quantity $\overline{\XEB}$. 

Assume for now that the average over $\theta \in [0, 2\pi)$ can be replaced with one over Clifford angles.
We will show in the next section that the mean $\mathbb{E}_{z,\vec{\theta}}[X] = \overline{\XEB}$ is identical in the following three scenarios: (1) when averaging uniformly over angles $\theta \in [0, 2\pi)$, (2) when each $R(\theta)$ gate is replaced with either $T$ or $T^\dagger$ with equal probability ($\theta = \pm \pi / 8$), and (3) when sampling only over discrete Clifford angles $\theta = k\pi/4$ for an integer $k$.
When the angles $\vec{\theta}$ are Clifford, the ideal output state $\ket{\psi_{\vec{\theta}}}$ is a stabilizer state. Consequently, $\widehat{p}_{\text{ideal}}(y | \vec{\theta}) = \braket{\psi_{\vec{\theta}} | Z^y | \psi_{\vec{\theta}}}$ is nonzero if and only if $Z^y$ is equal to a stabilizer of $\ket{\psi_{\vec{\theta}}}$ up to a sign. Let $G_{\vec{\theta}}$ be the stabilizer group of the state $\ket{\psi_{\vec{\theta}}}$, then
\begin{equation}
    \widehat{p}_{\text{ideal}}(y | \vec{\theta}) =
    \begin{cases}
        (-1)^{s_{\vec{\theta}}(y)} &\text{ if } (-1)^{s_{\vec{\theta}}(y)} Z^y \in G_{\vec{\theta}} , \\
        0 &\text{ otherwise. }
    \end{cases}
\end{equation}
Fix a basis for the $Z$-like stabilizers, $(-1)^{s_i} Z^{b_i}$ (suppressing the $\vec{\theta}$ dependence), and arrange the vectors $b_i$ into the rows of a matrix $B_{\vec{\theta}}$ whose row rank is $r_{\vec{\theta}}$.
All $y$ such that $Z^y$ is an element of the stabilizer group up to a sign can therefore be written $y = \sum_i \lambda_i b_i$ for coefficients $\lambda_i \in \{ 0, 1 \}$. 
The sum over $y$ in Eq.~\eqref{eqn:single-shot-estimator} can then be performed by restricting to $y$ of this form:
\begin{align}
    X(z, \vec{\theta}) &= \sum_{\lambda} (-1)^{\sum_i \lambda_i (b_i \cdot z +  s_i)} 
    -1   \\
    &=
    2^{r_{\vec{\theta}}}  \mathbf{1}(B_{\vec{\theta}} z = s) - 1, \label{eqn:xeb-efficient-estimator}
\end{align}
where $\mathbf{1}$ is the indicator function.
The interpretation of this expression is simple. Given Clifford angles $\vec{\theta}$, the state $\ket{\psi_{\vec{\theta}}}$ has stabilizer group $G_{\vec{\theta}}$. Consider all stabilizers in $G_{\vec{\theta}}$ of the form $Z^y$ up to a sign, which are generated by $r_{\vec{\theta}}$ diagonal operators. If the sampled outcome $z$ has the correct parity for all generators, then $X=2^{r_{\vec{\theta}}}-1$. If at least one of the outcome parities is incorrect, then $X=-1$. Note that the variance of the estimator $X$ is bounded by $\mathbb{E}[4^{r_{\vec{\theta}}}]$. We will discuss this in Sec.~\ref{sec:xeb-sample-complexity} and show that for random states this quantity does not scale with $n$.

\subsection{Evaluation with QUACs}

The QUAC implementation combines classical ($c$) and quantum ($q$) measurement outcomes to construct a sample $z$ from the original circuit $U_{\vec{\theta}}$. From Sec.~\ref{sec:endtoend}, we have that the sampled outcome is equal to $z(c, q) = c\oplus Mq$. The binary matrix $M$ is determined by the adaptive Pauli corrections: 
row $i$ contains a $1$ at column $j$ if the Pauli $P_j$ contains an $X$ or $Y$ on site $i$ and is zero otherwise.
Let $\pi({c})$ be the probability of obtaining classical outcome $c$, then $p_{a}(z | \vec{\theta})$ is equal to the sum over all outcomes $c$, $q$ compatible with the bitstring $z$, i.e.,
\begin{align}
    p_{a}(z | \vec{\theta}) &=
    \sum_{c, q} 
    \mathbf{1}(z = z(c, q)) \pi({c})
    \Tr[E_q(\vec{\theta}) \rho_{a}(c)] ,
\end{align}
where the indicator function enforces the constraint $z=z(c, q)$. The state $\rho_a(c)$ is the conditional state of the ancilla qubits given classical outcomes $c$ on the data.
Equivalently, its Fourier transform evaluates to
\begin{align}
    \widehat{p}_{a}(y | \vec{\theta}) &=
    \sum_{c,q} 
    (-1)^{ y \cdot z(c, q)}   \pi(c)
    \Tr[E_q(\vec{\theta}) \rho_{a}(c)] .
    \label{eqn:QUAC-probability-fourier}
\end{align}
The adaptive measurement pattern applied to the ancilla qubits can be written in terms of the operators
\begin{subequations}
\begin{align}
    E_q(\vec{\theta}) &= 2^{-m}
    \prod_{i=1}^m 
    \left[
        I + (-1)^{q_i} 
        Q_i(q, \vec{\theta})
    \right] \\
    Q_i(q, \vec{\theta}) &= X_i \cos2\theta_i + (-1)^{(Oq)_i} Y_i \sin2\theta_i
\end{align}\end{subequations}
which follow from conjugating the $X$-basis measurement by $R(\tilde{\theta}_i)$, where $\tilde{\theta}_i$ is given in Eq.~\eqref{eq:adaptive_angles}.
We introduced the matrix $O_{ij} = o^{j}_i$ defined in Eq.~\eqref{eq:causal_order}, which is a lower triangular matrix that describes the adaptivity of the measurements: $(Oq)_i = \sum_{j < i} O_{ij} q_j$ over $\mathbb{F}_2$. At this point, it is convenient to perform the average over angles. Since the operators $E_q$ appear in both the ideal and noisy distributions with the same angle pattern, we are interested in the average
\begin{multline} \label{eqn:projector-angle-average}
    \overline{E_q(\vec{\theta}) \otimes E_{q'}(\vec{\theta})} = \\
    2^{-2m}
    \prod_{i=1}^m 
    \left[
        I + \frac{(-1)^{q_i+q_i'}}{2}
        \left(
            X_i^{\otimes 2} + (-1)^{(O(q+q'))_i} Y_i^{\otimes 2}
        \right)
    \right]
\end{multline}
This expression holds if all off-diagonal terms vanish, i.e., $\mathbb{E}_\theta[{\cos2\theta}] = \mathbb{E}_\theta[{\sin2\theta}] = \mathbb{E}_\theta[{\cos2\theta\sin2\theta}] = 0$, 
and the diagonal terms average to $1/2$. This occurs for both the uniform distribution and when averaging over discrete Clifford angles $k \pi / 4$ for integer $k$. Expanding out the product over ancilla qubits, we obtain a sum over Pauli strings consisting only of Paulis in $P_{XY} = \{ I, X, Y \}$ paired across the two copies:
\begin{equation}
    \overline{E_q(\vec{\theta}) \otimes E_{q'}(\vec{\theta})} = \!
    \sum_{P \in P_{XY}^m } \! {
        \frac{(-1)^{f(P) \cdot (q+q')}}{2^{2m}2^{\weight(P)}} 
        P \otimes P
    }
\end{equation}
where the sign is controlled by $f(P) = u(P)\oplus O^T v(P)$, in which $u(P)$ describes the non-identity support of $P$ and $v(P)$ describes the $Y$ support of $P$. The function $\weight(P)$ is the weight of Pauli string $P$, which is equal to the size of the support of $u(P)$. Observe that 
\begin{equation}
    \sum_c \pi(c) (-1)^{y \cdot c} 
    \Tr_{\mathbb{A}}[
        P \rho_{\text{ideal}}(c)
    ] =
    \Tr_{{\mathbb{D}\otimes\mathbb{A}}}[
        (Z^y \otimes P) \tilde{\rho}_{\text{ideal}}
    ]
\end{equation}
where the second trace is over data and ancilla qubits, and $\tilde{\rho}_{\text{ideal}} = \mathcal{V}\ket{0}_{\mathbb{D}}\!\bra{0}_{\mathbb{D}}\mathcal{V}^\dagger$ is the joint state after applying the encoder. This expression vanishes unless $M^Ty = f(P)$, which follows from the fact that $Z^y \otimes P$ is not a stabilizer of $\mathcal{V}\ket{0}_{\mathbb{D}}$ when $M^Ty \neq f(P)$. This can be seen by propagating $Z_j$ on ancilla qubit $j$ through the Clifford gates in the encoder, producing the stabilizer
\begin{equation}
    S_j = P_{j} \otimes Z_{j} \prod_{k > j} X_{k}^{O_{kj}}
\end{equation}
of $\mathcal{V}\ket{0}_{\mathbb{D}}$. Then, at least one $S_j$ anticommutes with $Z^y \otimes P$ whenever $M^Ty \neq f(P)$. Hence, combining with Eqs.~\eqref{eqn:XEB-fourier-space} and \eqref{eqn:QUAC-probability-fourier}, the sums over quantum outcomes $q$, $q'$ can be performed trivially, each of which gives a factor of $2^m$. We are therefore left with
\begin{multline}
    1+\overline{\XEB} = 
    \sum_{y} \sum_{c, c'}
    (-1)^{ y \cdot (c + c') }  \pi({c})  \pi({c'}) \times \\
    \sum_{P \in P_{XY}^m}  2^{-\weight(P)}  \Tr[P \rho_{\text{ideal}}(c)] \Tr[ P \rho_{\text{noisy}}(c') ]
\end{multline}
which can be simplified by first performing the summation over $y$, which enforces $c=c'$,
\begin{multline}
    1+\overline{\XEB} = 
    2^n \sum_{c}
    \pi({c})^2  \times \\
    \sum_{P \in P_{XY}^m}  2^{-\weight(P)}  \Tr[P \rho_{\text{ideal}}(c_0)] \Tr[ P \rho_{\text{noisy}}(c_0) ]
\end{multline}
and using the fact that $\rho_a(c) = F_c \rho_a(c_0) F_c^\dagger$ for some arbitrary reference outcome $c_0$ and some Pauli frame $F_c$. The possible sign from $F^\dagger_c P F_c$ cancels between the two trace factors. From these simplifications, we arrive at the final expression
\begin{subequations}
\begin{gather}
    \overline{\mathrm{XEB}} = 
    \Tr[ \Omega \rho_{\text{noisy}}(c_0)] - 1, \quad \Omega = \sum_{ P \in P_{XY}^{m} }
    \alpha_P P, \\
    \alpha_P = \frac{2^n}{\abs{\mathcal{C}} 2^{\weight(P)}}
    \Tr[P\rho_{\text{ideal}}(c_0)]
\end{gather}\label{eqn:mbqc-xeb-observable}
\end{subequations}

To see that the same expression holds when averaging over $\{ T, T^\dagger \}$, note that the expectation value $\mathbb{E}[\cos2\theta] = 1/\sqrt{2}$ no longer vanishes. This means that Eq.~\eqref{eqn:projector-angle-average} includes an additional term 
\begin{equation}
    \frac{1}{\sqrt{2}} \left( 
        (-1)^{q_i }X_i \otimes I + (-1)^{q_i'} I \otimes X_i
    \right)
\end{equation}
for each $i \in [m]$. As a result, the sum over Paulis that are paired across the two copies now includes contributions from non-identical Paulis $P_1 \otimes P_2$. However, performing the summations over $q$ and $q'$ gives the constraints $f(P_1) = M^T y = f(P_2)$. Since Pauli $Y$ only appears as $Y \otimes Y$, the constraint $f(P_1) = f(P_2)$ implies $u(P_1) = u(P_2)$, which removes $I\otimes X$ and $X \otimes I$ terms, ensuring that the only surviving terms are the ones where the Paulis agree between the two copies.

\subsection{Sample complexity}
\label{sec:xeb-sample-complexity}

We now discuss the sample complexity of the estimator~\eqref{eqn:xeb-efficient-estimator}. The variance of the estimator is bounded from above by $B(C) = \mathbb{E}_{\theta}[4^{r_{\vec{\theta}}} | C]$, where $C$ denotes the fixed Clifford skeleton. The worst-case value of $4^{r_{\vec{\theta}}}$ is $4^n$, which is saturated by the state $\ket{0}^{\otimes n}$. However, for most $C$, the mean $\mathbb{E}_{\theta}[4^{r_{\vec{\theta}}} | C]$ assumes a constant value independent of $n$, as we will show below. Denoting $\mathbb{E}_{z,\theta}[X] = \mu$ and $\hat{\mu}_N = {N}^{-1}\sum_{i=1}^N X_i$ we have $\Pr( | \hat{\mu}_N - \mu | \geq \epsilon) \leq B(C)/(N\epsilon^2) $ for $N$ samples by Chebyshev's inequality. Thus, to achieve confidence $1-\delta$, it suffices to collect $B(C)/(\delta\epsilon^2)$ samples.

We now discuss the quantity $B(C)$.
Note that $4^{r_{\vec{\theta}}}$ can be related to the inverse participation ratio (IPR) of the stabilizer state $\ket{\psi_{\vec{\theta}}}$. In particular, 
\begin{equation}
    I_3(\psi_{\vec{\theta}}) \coloneq \sum_{z} p_{\text{ideal}}(z | \vec{\theta})^3 .
\end{equation}
From Eq.~\eqref{eqn:xeb-efficient-estimator} we have that $p_{\text{ideal}}(z | \vec{\theta}) = 2^{r_{\vec{\theta}} - n}  \mathbf{1}(B_{\vec{\theta}} z = s)$. Since the matrix $B_{\vec{\theta}}$ has rank $r_{\vec{\theta}}$, this system of equations has $2^{n-r_{\vec{\theta}}}$ solutions. For each solution, the probability is uniform, therefore
\begin{equation}
    I_3(\psi_{\vec{\theta}}) = 2^{n-r_{\vec{\theta}}} 2^{3(r_{\vec{\theta}} - n)} = \frac{4^{r_{\vec{\theta}}}}{2^{2n}} .
\end{equation}
Now, assuming that sampling $C$ and random Clifford angles produces a uniformly random $n$-qubit Clifford (and hence a uniformly random stabilizer state), we can evaluate the Haar average of $I_3$. This uses the fact that, for our Clifford skeletons consisting of a brickwork CZ circuit decorated with random single-qubit Cliffords, the random Clifford angles can be absorbed into the average of single-qubit Cliffords. For $\mathbb{E}_C[B(C)]$ this gives~\cite{TurkeshiMeasuringNonstabilizerness, MagniAnticoncentration}
\begin{equation}
    \mathbb{E}_C[B(C)] = \mathbb{E}_{\text{Haar}}[4^n I_3] = 6 \frac{2^{2n}}{(2^n+1)(2^n+2)} < 6
\end{equation}
Hence, using Markov's inequality, $\Pr_C[B(C) > 6/\eta] \leq \eta$. Consequently, under the above assumption, at least 95\% of Clifford skeletons obey $B(C) \leq 120$. 

\end{document}